\RequirePackage{fix-cm}
\documentclass[twocolumn]{svjour3}          % twocolumn
\smartqed  % flush right qed marks, e.g. at end of proof
\usepackage[utf8]{inputenc}
\usepackage{natbib}
\usepackage{hyperref}
\usepackage{graphicx}%
\usepackage{multirow}%
\usepackage{amsmath,amssymb,amsfonts}%
\usepackage{mathrsfs}%
\usepackage{xcolor}%
\usepackage{subfig}
\usepackage[english]{babel}

\newcommand{\law}{\mathop{\xrightarrow[]{\mathcal{L}}}}
\DeclareMathOperator*{\argmax}{argmax}
\graphicspath{{Figures/}}
\DeclareGraphicsExtensions{.pdf, .jpg, .jpeg, .png, .gif,.eps}

\begin{document}

\title{$H$-likelihood inference for the generalized latent space model}
%\title{Insert your title here%\thanks{Grants or other notes



\author{Lucas Prates \and Catherine Matias \and Florencia Leonardi}

\institute{Lucas Prates \at
              Instituto de Matemática, Estatística e Ciência da Computação, Universidade de São Paulo \\ 
              %R. do Matão 1010,
              São Paulo, 
              %\postcode{05508-090}, \state{
              SP, Brazil\\
              \email{lprates@usp.br}           
           \and
           Catherine Matias \at
              Sorbonne Université, Université de Paris Cité, Centre National de la Recherche
Scientifique\\
 Laboratoire de Probabilités, \\Statistique    et    Modélisation (LPSM)\\  Paris, France\\
               \email{catherine.matias@math.cnrs.fr}           
           \and
           Florencia Leonardi \at 
           Instituto de Matemática, Estatística e Ciência da Computação, Universidade de São Paulo \\ 
              %R. do Matão 1010,
              São Paulo, 
              %\postcode{05508-090}, \state{
              SP, Brazil\\
              \email{florencia@usp.br} 
    }

\date{Received: date / Accepted: date}

\maketitle 


\begin{abstract}
    We study $h$-likelihood inference to jointly estimate parameters and latent variables for a class of generalizations of the latent space model when observing a random graph with covariates. The class accounts for different similarity functions in the latent space and distributions for the response. We discuss asymptotic results for the maximum $h$-likelihood estimators, establishing   they hold for an analog of the random intercept model for graphs, and exploring their adequacy through  simulation studies for other models from the class. We construct asymptotic confidence intervals and further show they can be efficiently computed when using the Euclidean norm as similarity measure in  the latent space. Moreover, we  propose a modification of the model that generates sparse graphs while preserving the log-odds ratio interpretation. An R package is available and comparisons are made with Latentnet on synthetic datasets. We apply our method to analyze real networks of different types and structures: a binary citation network and a tree species interaction network with discrete weighted edges.
    %, and a full trading network with continuous weighted edges.
 % \and XXXX}
\end{abstract}

\section{Introduction}\label{sec1}
\label{sec: introduction}

    Complex network systems remain challenging to statistical inference and analysis. Statistical models designed to analyze such systems need to be properly specified in order to capture interdependency and correctly quantify uncertainty. 

    The field of statistical network analysis has seen rapid advances as exemplified by the many variations of  stochastic block models \citep[SBMs, see for e.g.][]{lee2019review}, and the popularity of exponential random graph models~\citep{robins2007introduction} in the social science applied research. One prominent model in the literature is the latent space model (LSM), also known as latent position model \citep{hoff2002latent}. Its key idea is to combine the traditional framework of logistic models %generalized linear models  \citep[GLM,][]{nelder1972generalized} 
    with a latent geometrical space in which the nodes of the graph are embedded. This allows for the model to capture network properties such as transitivity, reciprocity, homophily/heterophily, and edge dependency, while maintaining the utilities of the logistic framework. It was primarily created and used to analyze social networks and also found applications in biological 
    and economical networks~\citep{hoff2002latent, handcock2007model, hoff2007modeling,
    ward2013gravity}.

    Even though the conditional likelihood function of the LSM is tractable, difficulties in analytical and computational integration of the latent variable renders the marginal likelihood intractable, and hence classical analysis is difficult or computationally intensive. We show here that it is still possible to conduct classical analysis without integration by using $h$-likelihood theory.

    $H$-likelihood was introduced  in \cite{lee1996hierarchical} and further investigated  in \cite{lee2025hlike} as a general theory of inference when continuous latent variables are considered. Instead of integrating them out and performing inference on the marginal model, the theory proposes the joint optimization of the parameters and latent variables in the complete likelihood. Since the joint optimization is known to provide biased or useless estimators in certain examples, %\citep{%bayarri1992, lee2025hlike}, 
    the theory investigates in which cases the estimators are reasonable and tries to provide a sound justification for the joint optimization under the lens of the likelihood and extended likelihood principles. The $h$-likelihood concept has evolved over the last two decades and is still being investigated \citep{
    meng2009decoding, lee2025hlike}.
    It has been applied to different frameworks such as generalized linear models with random effects \citep[GLM,][]{lee2006double}, factor analysis for ordinal data \citep{jin2018h}, and frailty models \citep{ha2003estimating}.
    
    Our main contribution  is to perform and discuss  $h$-likelihood inference for a generalized  latent space model (GLSM). The generalization we propose is direct combination of the GLM with the LSM, to allow the distribution of target variable to belong to a  general family class. The idea to extend the LSM has been proposed by other authors to accommodate network issues with counting and continuous data \citep{hoff2005bilinear, sewell2016latent}. However it was only explored for models specific to their applications. Our goal is to accommodate all those models in a single family for which we propose a unified method of estimation and asymptotic results using $h$-likelihood inference.

    Relying on the $h$-likelihood theory, we  conjecture  the asymptotic normality  of the estimator for the GLSM, and  prove that the result holds for the normal model with node random effects. We show that  confidence intervals can be efficiently computed when using the Euclidean norm as a similarity function in the latent space. We also discuss sparsity as  traditional LSM generate dense graphs and propose a modification to generate sparser graphs that preserves the log-odds ratio interpretation.

    Along with the theoretical results, we provide an R package called \textit{hlikeglsm} for fitting, diagnosing and summarizing the results of the $h$-likelihood inference. Our approach is compared to \textit{Latentnet} \citep{latentnet2024} in the Bernoulli case, the current state-of-art package to fit the LSM using Bayesian inference. Several simulation studies were performed to check the consistency and asymptotic distribution of the proposed estimators.
    
    Finally, we applied our method to real networks from  different fields and structures to exemplify the general use of GLSM. First, we fitted a Bernoulli GLSM to the Cora citation network
    to investigate for homophily. %\cite{ciotti2016homophily}. 
    Then, we applied a Poisson GLSM to a dense network of tree species in France that share common parasites and compared the results to a SBM approach. 
    Finally, an application of a Gaussian GLSM to a full trading network is given in the supplementary material (Section 5).

\section{$H$-likelihood inference for the GLSM}

\label{sec: hlike_glsm}

\subsection{Generalized latent space model}

\label{subsec: glsm_definition}
%%%%%%%%
    Consider a node set $V = [n]$ and focus, without loss of generality, on binary or weighted undirected graphs without self-edges. Thus,  let  $\mathbf{Y} = (Y_{ij})_{1 \leq i < j \leq n}$ be the edge response variables of interest with $Y_{ij}\in \mathbb{R}$  and $\mathbf{x} = (\mathbf{x}_{ij})_{1 \leq i < j \leq n}$ be vectors in $\mathbb{R}^{p+1}$ representing fixed edge covariates. Let $\mathbf{Z} = (\mathbf{Z}_{i})_{i=1}^n$ be latent vectors in $\mathbb{R}^d$ where  $\mathbf{Z}_i$ is a latent vector of the $i$-th node. 

\begin{definition}[GLSM]
    \label{def: GLSM}
    Assume the latent vectors $(\mathbf{Z}_i)_{1\le i \le n}$ are i.i.d. with density $f_\gamma$ in an open set $\mathcal{Z} \subset \mathbb{R}^d$ and $\gamma \in \Gamma \subset \mathbb{R}^q$. Conditional on $\mathbf{Z}$, the observed responses $(Y_{ij})_{1 \leq i < j \leq n}$ are independent with conditional distribution  $Y_{ij} \sim f_{\beta,\phi}(\cdot|\mathbf{x}_{ij}, \mathbf{Z}_i, \mathbf{Z}_j)$ in the exponential family 
%     %%%
% \begin{equation*}
% %\label{eq: GLSM_dist}
%         f_{\beta,\phi}(y_{ij}|\mathbf{x}_{ij}, \mathbf{z}_i, \mathbf{z}_j)  = \exp\left(\frac{y_{ij}\theta_{ij}-b(\theta_{ij})}{a(\phi)} + c(y_{ij}, \phi)\right),
% \end{equation*}
% %%%
%     for some real-valued functions $a$, $b$ and $c$, canonical parameter $\theta_{ij}\in \mathbb{R}$, dispersion parameter $\phi$, and 
and mean modeling equation
%%%%%
\begin{equation}
    \mathbb{E}[Y_{ij}|\mathbf{x}_{ij}, \mathbf{Z}_i, \mathbf{Z}_j] = g(\mathbf{x}_{ij}^\intercal \beta + \alpha(\mathbf{Z}_i, \mathbf{Z}_j)),
    \label{def: GLSM_mean_equation}
\end{equation}
where $g: \mathbb{R} \mapsto \mathbb{R}$ and the   similarity measure $\alpha: \mathbb{R}^d\times\mathbb{R}^d \mapsto \mathbb{R}$ are fixed and known, and $ (\beta,\phi) \in \mathbb{R}^{p+1}\times \mathbb{R}$ is a parameter vector.
Then, $(\mathbf{Y}, \mathbf{Z})$ is said to follow a GLSM. 
\end{definition}

    Here we use the convention that both $\beta$ and $\mathbf{x}_{ij}$ are indexed starting at zero, that means $\beta = (\beta_0, \beta_1,\ldots,\beta_p)$ and $\mathbf{x}_{ij} = (x_{ij0}, x_{ij1}, \ldots, x_{ijp})$. We further assume that $x_{ij0} = 1$ for $1\leq i < j \leq n$, so that $\beta_0$ plays the role of an intercept.

    On one hand, $f_{\beta,\phi}$ is a parametric distribution in the exponential family    
    whose canonical parameter is (implicitly) connected to the conditional expectation of $\mathbf{Y}$ through Equation~\eqref{def: GLSM_mean_equation}.
    %, and $a(\phi)$ is a term related to the variance of $\mathbf{Y}$ either known or unknown. 
    As usual,  $\beta$ is a regression parameter  modeling the effect of the covariates, where $\beta_0$ is an intercept and $g$ is the inverse of a link function. Note that the parameters of the distribution of $\mathbf{Y}$, which are $\beta$ and possibly $\phi$, are separated from those of the distribution of $\mathbf{Z}$, which is $\gamma\,\in\,\mathbb{R}^q$.
    
    On the other hand,  the function $\alpha$ and latent distribution $f_\gamma$ dictate the effect of the latent variables on the linear predictor.
    Traditionally, $\alpha$ is treated as a (dis-)similarity using geometry based functions. The most common examples are the Euclidean ($L^2)$ similarity $\alpha(\mathbf{Z}_i, \mathbf{Z}_j) = -||\mathbf{Z}_i^\intercal - \mathbf{Z}_j||_2^2$ and the inner product similarity $\alpha(\mathbf{Z}_i, \mathbf{Z}_j) = \mathbf{Z}_i^\intercal  \mathbf{Z}_j$. We take a broader view for $\alpha$, allowing it to model the interaction between the latent variables and their effect on the linear predictor without necessarily measuring how similar the latent coordinates are. This allows us to treat the random effects as part of the latent space geometry taking the combined interaction function $\alpha(\mathbf{Z}_i, \mathbf{Z}_j) = Z_{i,0} + Z_{j,0} + \tilde{\alpha}(\mathbf{Z}_{i,1:d}, \mathbf{Z}_{j,1:d})$, where $\mathbf{Z}_i = (Z_{i,0}, \ldots, Z_{i,d})   \in   \mathbb{R}^{d+1}$ and $\tilde{\alpha}$ is either of the similarities mentioned before.

    We now give four examples of different GLSM already used in the literature to analyze networks.

\begin{example}[Original LSM]
\label{example: original_lsm}
    The original LSM \citep{hoff2002latent} considers that $Y_{ij}|\mathbf{x}_{ij},\mathbf{Z}_i,\mathbf{Z}_j$ are Bernoulli random variables such that
\begin{equation*}
    %p_{ij} = 
    \mathbb{P}(Y_{ij}=1|\mathbf{x}_{ij}, \mathbf{Z}_i, \mathbf{Z}_j) = g(\mathbf{x}_{ij}^\intercal \beta + \alpha(\mathbf{Z}_i, \mathbf{Z}_j)),
\end{equation*}
%%%%%
    where $g$  is the logistic function. 
    Letting $I_{2\times2}$ denote the $2\times 2$ identity matrix, the model assumes $Z_i \sim \mathcal{N}_2(\mathbf{0}_2, \sigma_{Z}^2I_{2\times2})$ with parameter $\gamma = \sigma_Z^2$.  Both the Euclidean and inner product interactions, with or without random effects, have been used within this framework across the literature.  
    This is the standard case where $\mathbf{Y}$ represents the edges of a binary graph, and hence can model a diverse range of graphs such as friendship networks \citep{hoff2002latent, handcock2007model}, protein-protein interaction networks \citep{hoff2007modeling}, and many others.
\end{example}

\begin{example} [Poisson GLSM]
\label{example: poisson_normal_GLSM}
    Consider $Y_{ij}|\mathbf{x}_{ij},\mathbf{Z}_i,\mathbf{Z}_j \sim \text{Poisson}(\lambda_{ij})$ such that
\begin{equation*}
    \mathbb{E}[Y_{ij}|\mathbf{x}_{ij}, \mathbf{Z}_i, \mathbf{Z}_j] = \lambda_{ij} = \exp\left(\mathbf{x}_{ij}^\intercal \beta + \alpha(\mathbf{Z}_i, \mathbf{Z}_j)\right).
\end{equation*}
%%%%%
    Here $g = \exp$ is the inverse of the canonical link for the Poisson, $\mathbf{Z}_i \sim \mathcal{N}_d(\mathbf{0}_d, \sigma_{Z}^2 I_{d \times d})$ with $\gamma = \sigma_Z^2$. 
    This model is appropriate in modeling  a count response $\mathbf{Y}$ instead of the raw binary edges. 
    %Poisson models such as these have been used to model 
    It was used to analyse the number of bike rides between stations and number of interactions between participants in a conference~\citep{rastelli2023continuous}, or number of phone calls~\citep{sewell2016latent}.
%\qed
\end{example}

\begin{example}[Normal GLSM with random effects]
\label{example: normal_normal_node_effect}
Let $d=1$ and consider two positive constants $\sigma_\epsilon, \sigma_Z$. Take $\mathbf{Z}_i \sim \mathcal{N}(0, \sigma_Z^2)$ and  $Y_{ij}|\mathbf{x}_{ij},\mathbf{Z}_i,\mathbf{Z}_j \sim \mathcal{N}(\eta_{ij}, \sigma_\epsilon^2)$ with 
\begin{equation*}
    \mathbb{E}[Y_{ij}|\mathbf{x}_{ij}, \mathbf{Z}_i, \mathbf{Z}_j] = \eta_{ij} = \mathbf{x}_{ij}^\intercal \beta + \mathbf{Z}_i + \mathbf{Z}_j.
\end{equation*}
    The link function $g$ is the identity, and the interaction function is just the node random effects ($\tilde \alpha=0$). 
    This model can be seen as an analog of the random-intercept mixed model for networks. Note that the graph is complete, so our interest resides in modeling the  effects of covariates in $\mathbf{Y}$ while accounting for network dependencies. Similar models have been used to analyze international trade between countries \citep{westveld2011mixed}.
    
\end{example}

\begin{example}[Normal GLSM with combined interaction]
\label{example: normal_combined_effect}
%%%
     Let $d=3$, consider a positive constant $\sigma_\epsilon$, and let $\gamma = \Sigma_Z$ be a positive definite matrix in $\mathbb{R}^{3\times3}$. Take $\mathbf{Z}_i = (Z_{i,0}, Z_{i,1}, Z_{i,2}) \sim \mathcal{N}_3(\mathbf{0}_3, \Sigma_Z)$ (where $\mathbf{0}_r$ is the  null vector of dimension $r$) and  $Y_{ij}|\mathbf{x}_{ij},\mathbf{Z}_i,\mathbf{Z}_j \sim \mathcal{N}(\eta_{ij}, \sigma_\epsilon^2)$ such that
\begin{equation*}
    \mathbb{E}[Y_{ij}|\mathbf{x}_{ij}, \mathbf{Z}_i, \mathbf{Z}_j] = \eta_{ij} = \mathbf{x}_{ij}^\intercal \beta + Z_{i,0} + Z_{j,0} + \mathbf{Z}_{i,1:2}^\intercal \mathbf{Z}_{j,1:2}.
\end{equation*}
    The link function $g$ is the identity, and the interaction function is the combined interaction. 
%%%%
    Again, the graph here is complete. 
    %Models such as this have been used to analyze 
    It was used for international trade between countries \citep{ward2013gravity} and number of political interactions between countries \citep{hoff2005bilinear}.

\end{example}

\subsection{GLSM $h$-likelihood inference}

    From now on, we assume that $g: \mathbb{R} \mapsto \mathbb{R}$ and $\alpha: \mathbb{R}^d\times\mathbb{R}^d \mapsto \mathbb{R}$  are twice continuously differentiable functions, that are fixed and known. We introduce some additional regularity assumptions w.r.t. the parameters $(\beta,\mathbf{z})$.

    \begin{enumerate}
    \item[(H1)]\phantomsection\label{hyp: h1}  For any fixed $%\mathbf{y},
    (\mathbf{z}, \mathbf{x})$,  
    the map $\beta \mapsto f_{\beta,\phi}(\mathbf{y}|\mathbf{z}, \mathbf{x})$ is regular enough so that  
    the conditional score and information matrix, namely
    %%%%%%%
    \begin{align*}
    S_c(\beta; \mathbf{Y}, \mathbf{z}, \mathbf{x}) &= \nabla_{\beta}\log(f_{\beta,\phi}(\mathbf{Y}|\mathbf{z},\mathbf{x})), \\
    I_c(\beta; \mathbf{Y}, \mathbf{z}, \mathbf{x}) &= -\nabla_{\beta}^2\log(f_{\beta,\phi}(\mathbf{Y}|\mathbf{z},\mathbf{x}))
    \end{align*}
    satisfy 
    \begin{align*}
    &\mathbb{E}[S_c(\beta; \mathbf{Y}, \mathbf{z}, \mathbf{x})|\mathbf{Z}= \mathbf{z} ] = \mathbf{0}_{p+1},\\ 
    &\mathbb{E}[S_c(\beta; \mathbf{Y}, \mathbf{z}, \mathbf{x})^\intercal S_c(\beta; \mathbf{Y}, \mathbf{z}, \mathbf{x}) \\
    & \quad -I_c(\beta; \mathbf{Y}, \mathbf{z,x} )| \mathbf{Z}=\mathbf{z}] 
    = \mathbf{0}_{(p+1)\times (p+1)},
    \end{align*}
    where $\mathbf{0}_{r\times s}$   
is the  null matrix of dimension $r\times s$. 
    %%%%%%%
    \item[(H2)]\phantomsection\label{hyp: h2} For all $\mathbf{z}^*\in \partial(\mathcal{Z}^n)$ (the boundary of $\mathcal{Z}^n$), the predictive density $f_{\beta,\gamma,\phi}$ of $\mathbf{Z}$ given the observations $\mathbf{Y}$ and the fixed covariates $\mathbf{x}$ satisfies $\underset{\mathbf{z}\rightarrow \mathbf{z}^*}{\lim}f_{\beta,\gamma,\phi}(\mathbf{z}|\mathbf{y}, \mathbf{x}
    ) = 0$ and $\underset{\mathbf{z}\rightarrow \mathbf{z}^*}{\lim}\nabla_{\mathbf{z}} f_{\beta,\gamma, \phi}(\mathbf{z}|\mathbf{y}, \mathbf{x}
    )=0$, and the support $\mathcal{Z}$ does not depend on the parameters. 
    %%%%%
    \item[(H3)]\phantomsection\label{hyp: h3} $\mathcal{Z}^n = \mathbb{R}^{nd}$ and $f_\gamma(\cdot
    %|\mathbf{x}
    )$ is differentiable in $\mathcal{Z}^n$.%, for all fixed $\mathbf{x}$.
\end{enumerate}
%%%%%%%%%%%%%%%%

 In the following, we assume that the conditional density $f_{\beta,\phi}(\mathbf{y}|\mathbf{x}, \mathbf{z})$ 
 satisfies hypothesis~\hyperref[hyp: h1]{(H1)} and either the predictive density $f_{\beta,\gamma}(\mathbf{z}|\mathbf{y}, \mathbf{x})$ satisfies~\hyperref[hyp: h2]{(H2)} or the  latent density $f_\gamma(\mathbf{z)}$ satisfies~\hyperref[hyp: h3]{(H3)}. Note that this is the case for the four examples presented earlier, which satisfy hypotheses~\hyperref[hyp: h1]{(H1)} and~\hyperref[hyp: h3]{(H3)}. Indeed, conditional on $\mathbf{Z}$, we have standard GLM models with offsets, which satisfy standard regularity conditions, and the spherical normal latent distribution is differentiable everywhere.

In this setting, the $h$-likelihood  is the complete log-likelihood given by
\begin{equation*}%\label{eq: hlike_glsm}
h(\beta, \gamma, \mathbf{z}, \phi; \mathbf{y}, \mathbf{x}) 
=\sum_{i=1}^n\log(f_\gamma(\mathbf{z}_i)) 
+ l(\beta,\phi, \mathbf{z}; \mathbf{y}, \mathbf{x}),
\end{equation*}
    where using that $f_{\beta,\phi}$ belongs to the exponential family, we may write 
\begin{equation*}
\begin{split}
    l(\beta, \mathbf{z}, \phi; \mathbf{y}, \mathbf{x}) &= \log(f_{\beta,\phi}(\mathbf{y}|\mathbf{z}, \mathbf{x})) \nonumber \\
    &= \frac{1}{a(\phi)}\Bigg[\sum_{1 \leq i < j \leq n} y_{ij}(\mathbf{x}_{ij}^\intercal \beta + \alpha(\mathbf{z}_i,\mathbf{z}_j)) - \\
    &\qquad\qquad b(\mathbf{x}_{ij}^\intercal \beta + \alpha(\mathbf{z}_i,\mathbf{z}_j)) \Bigg] + C,
    %\label{eq: conditional log-likelihood}
\end{split}
\end{equation*}
    with $C$ a constant with respect to $(\beta, \phi,\mathbf{z})$.
%%%%
The  maximum $h$-likelihood estimator (MHLE) is defined as 
 \[
 (\hat{\beta}_H , \hat{\gamma}_H, \mathbf{\hat{z}}_{H}, \hat{\phi}_{H}) \in  
 \argmax_{(\beta, \gamma,  \mathbf{z},\phi)} h(\beta,\gamma, \mathbf{z}, \phi; \mathbf{y}, \mathbf{x}),
 \]
 where the maximum is taken over $ \mathbb{R}^{p+1} \times \mathbb{R}^q \times\mathcal{Z}^n\times \mathbb{R}$.
%%%
 In particular, it is  a solution to the $h$-score equations
%%%% 
\begin{equation*}
\begin{split}
    &\frac{\partial}{\partial \beta} l(\beta,\mathbf{z}, \phi; \mathbf{y}, \mathbf{x}) = 0, \quad\quad\,\,
    \frac{\partial}{\partial \gamma} \log(f_\gamma(\mathbf{z})) = 0, \\& \frac{\partial}{\partial \mathbf{z}} h(\beta,\gamma, \mathbf{z}, \phi; \mathbf{y}, \mathbf{x}) = 0, \quad \frac{\partial}{\partial \phi} l(\beta, \mathbf{z}, \phi; \mathbf{y}, \mathbf{x}) = 0.
\end{split}
\end{equation*}
for a fixed observation $\mathbf{y}$ and covariate $\mathbf{x}$.
    
    Standard numerical optimization procedures can be applied to iteratively solve each problem separately, while keeping the other optimization variables constant at their current solution. The algorithm can be initialized by providing an initial value $\mathbf{\hat{z}}^{(0)}$. Aside from a random initialization, data-dependent initializations such as spectral methods \citep{von2007tutorial} or multidimensional scaling \citep{torgerson1952multidimensional} outputs are possible. 

    Under the above assumptions, the $h$-information, defined as the expected (negative) Hessian matrix, can be written as a block-matrix 
\begin{equation}
    \begin{split}
\label{eq:h_information}
    \mathcal{I}(\beta,\gamma, \phi) 
    &= \mathbb{E}[-\nabla^2_{\beta,\gamma, \mathbf{z}, \phi}h(\beta,\gamma, \mathbf{Z}, \phi; \mathbf{Y}, \mathbf{x})] \\
    &= \begin{bmatrix}
        \mathcal{I}_{\beta\beta} & \mathbf{0}_{(p+1)\times q} & \mathcal{I}_{\beta z} & 0 \\
        \mathbf{0}_{q\times(p+1)} & \mathcal{I}_{\gamma\gamma}& \mathcal{I}_{\gamma z} & 0 \\
        \mathcal{I}_{z\beta} & \mathcal{I}_{z\gamma} & \mathcal{I}_{zz} & 0\\
        0 & 0 & 0 & \mathcal{I}_{\phi\phi}
    \end{bmatrix}
    \end{split}
\end{equation}
    and our main interest is computing the term $\mathcal{I}^{\beta\beta} = (\mathcal{I}(\beta,\gamma, \phi)^{-1})_{\beta\beta}$ to create confidence intervals for $\beta$. 
%%%

\subsection{Properties of the MHLE in  Example~\ref{example: normal_normal_node_effect}} %
\label{sec:easy_case}
The following theorem asserts that both MHLE for $\beta$ and $\mathbf{z}$ are normally distributed when considering the GLSM from Example~\ref{example: normal_normal_node_effect} with known variances. More importantly, their marginal variances are exactly the inverse of the $h$-information terms.
In the following, $\mathbf{x}^v$ denotes the columnwise concatenation of the  strict half vectorization of the covariate tensor $\mathbf{x}$ (see Section 1 in the supplementary material), namely $\mathbf{x}^v$ is a ${\binom{n}{2}}\times (p+1)$ matrix where each $k$-th column ($1\le k \le p$) stacks sequentially the entries $x^k_{ij}$ with $1\leq i<j\leq n$, noticing the first column is a column os one's.  

    \begin{theorem}
    [Exact normality of MHLE in Example~\ref{example: normal_normal_node_effect}]
        \label{thm: GLSM_asymp_dist_normal_normal}
  %%%%%%  
        Let $\mathbf{Y}, \mathbf{Z}$ follow the GLSM defined in Example~\ref{example: normal_normal_node_effect}. Consider both $\sigma_Z^2$ and $\sigma_{\epsilon}^2$ taken as known constants so that the only parameter to be estimated is $\beta\in \mathbb{R}^{p+1}$. Assume that $\binom{n}{2} \ge p+1$ and $rank(\mathbf{x}^v) = p+1$. Then, the maximum $h$-likelihood estimators  satisfy
    \begin{align*}
        &(\hat{\beta}_H - \beta) \sim \mathcal{N}\left(\mathbf{0}_{p+1}, \mathcal{I}^{\beta\beta}\right), \\
        &\hat{\mathbf{z}}_H \sim \mathcal{N}_n(\mathbf{0}_n, \sigma_Z^2I_{n\times n} - \mathcal{I}^{zz}),
    \end{align*}
    where 
    %$I_{n\times n}$ is the identity matrix with dimension $n$, and  
    $\mathcal{I}^{\beta\beta}$ and $\mathcal{I}^{zz}$ are the $\beta$ and $\mathbf{z}$ components of the inverse of the $h$-information $\mathcal{I}(\beta, \gamma, \phi)$ defined in~\eqref{eq:h_information}, respectively.
    \end{theorem}

    The proof of Theorem~\ref{thm: GLSM_asymp_dist_normal_normal} can be found in Section 1.2 of the supplementary material. 
    
    The above result implies that these estimators are unbiased. Under suitable conditions on the design 
    matrix, we can further show that $\hat{\beta}_H$ is consistent in that case, and that $\hat{\mathbf{z}}_H$ is also entry-wise consistent.

\begin{theorem}[Consistency of MHLE in Example~\ref{example: normal_normal_node_effect}]
\label{thm:MHLE_consistency}

    Under the assumptions of Theorem~\ref{thm: GLSM_asymp_dist_normal_normal}, assume there exists a $(p+1)\times (p+1)$ positive definite matrix $R$ such that 
\begin{equation*}
    \frac{1}{\binom{n}{2}}(\mathbf{x}^v)^\intercal \mathbf{x}^v \mathop{\longrightarrow}_{n \to \infty} R,
\end{equation*}
then 
\begin{equation*}
    \hat{\beta}_H \mathop{\longrightarrow}_{n \to \infty}^{P}\beta.
\end{equation*} 

    Furthermore, let $k\in \mathbb{N}$ and $z^*_k\in \mathbb{R}$ be constants and denote $\hat{z}_k$  the $k$-th coordinate of $\hat{\mathbf{z}}_H$. Assume that there is a sequence of vectors  $(\mathbf{v}_i)_{i\in \mathbb{N}}$ with  $\mathbf{v}_i\in \mathbb{R}^{p+1}$ for all $i\in \mathbb{N}$, and a vector $\mathbf{v} \in\mathbb{R}^{p+1}$, such that, for all $i\in\mathbb{N}$,
\begin{equation*}
 \lim_{n\rightarrow \infty}\frac{1}{n-1} \sum_{\substack{j=1\\j\neq i}}^n \mathbf{x}_{ij} = \mathbf{v}_i,  \mbox{ and} \quad 
    \lim_{n\rightarrow\infty}\frac{1}{n} \sum_{\substack{i=1}}^n \mathbf{v}_{i} = \mathbf{v}.
\end{equation*}
    Then, conditional on the event $\mathbf{Z}_{k} = z^*_k$, we have 
\begin{equation*}
    \hat{z}_k %\overset{P}
    \mathop{\longrightarrow}_{n\to \infty}^P z^*_k.
\end{equation*}
%%

%%%    

\end{theorem}

    The proof is  found in Section 1.3 in the supplementary material. An immediate corollary is that the MHLE for each coordinate of $\mathbf{Z}$ has an asymptotic marginal distribution equal to its original marginal distribution.

\begin{corollary}\label{cor:z_AN}
    Under the hypothesis of Theorems~\ref{thm: GLSM_asymp_dist_normal_normal} and \ref{thm:MHLE_consistency}, denote $\hat{\mathbf{z}}_H = (\hat{z}_i)_{i=1}^n$, then for any fixed $k \in \mathbb{N}$,  $\hat{z}_k \law_{n\rightarrow\infty}$ $ \mathcal{N}(0, \sigma_Z^2)$.
\end{corollary}

\subsection{Asymptotic normality of the MHLE for GLSM}
  We conjecture that under the assumptions stated in Section~\ref{sec: hlike_glsm}, together with model specific assumptions, such as those presented for the design matrix in Theorem~\ref{thm: GLSM_asymp_dist_normal_normal}, the MHLE for $\beta$ is asymptotically normal, with variance equal to the inverse of the $h$-information, i.e. 
    \begin{equation}
         (\mathcal{I}^{\beta\beta})^{-1/2}(\hat{\beta}_{H} - \beta) \law_{n\to \infty} \mathcal{N}_{p+1}\left(\mathbf{0}_{p+1}, I_{(p+1)\times (p+1)}\right), \label{eq: asympt_dist_mhle_glsm}
    \end{equation}
    where $\mathcal{I}^{\beta\beta}$ is the $\beta$-component of the inverse of the $h$-information defined in~\eqref{eq:h_information} and $A^{-1/2}$ is a square root of a definite positive matrix $A$.

    If the result holds, asymptotic classical confidence intervals and hypothesis tests can be constructed for the regression parameter in GLSM. Simulation studies indicate that the result for $\beta$ seems asymptotically valid for others models than Example~\ref{example: normal_normal_node_effect}, 
%the one studied in Section~\ref{sec:easy_case}
such as those presented in Examples~\ref{example: original_lsm}, \ref{example: poisson_normal_GLSM} and \ref{example: normal_combined_effect}.

\subsection{$H$-information computation}
\label{sec:h-info}
The computation of the $h$-information requires computing expectations with respect to $\mathbf{Z}$, either analytically or numerically. Since we aim to avoid this integration altogether, we approximate the $h$-information using its \emph{conditional} counterpart, defined as
\begin{equation}
    \label{eq:cond_h_info}
    \mathcal{I}(\beta, \gamma, \mathbf{z}, \phi) 
%= \mathbb{E}[I(\beta, \gamma, \mathbf{z}, \phi; \mathbf{Y}, \mathbf{x})| \mathbf{Z}=\mathbf{z}  ]
     = \mathbb{E}[ -\nabla^2_{\beta,\gamma, \mathbf{z}, \phi}h(\beta,\gamma, \mathbf{Z}, \phi; \mathbf{Y}, \mathbf{x}) | \mathbf{Z}=\mathbf{z}]
\end{equation}
%%%%
%where $I(\beta, \gamma, \mathbf{Z}, \phi; \mathbf{Y}, \mathbf{x})$ is the observed $h$-information. 
Then, we estimate the $h$-information by plugging the MHLE into the conditional $h$-information to obtain our estimator $\hat{\mathcal{I}}= \mathcal{I}(\hat{\beta}_H, \hat{\gamma}_H, \hat{\mathbf{z}}_H, \hat{\phi}_H)$. Simulations in Section~\ref{sec: simulation_study} indicate that the conditional $h$-information approximates well the asymptotic variance conjectured for the MHLE. This approximation is used in all simulations studies and in the implementation of the R package.

%%%%
From~\eqref{eq:h_information}, standard block-matrix inversion gives 
\begin{equation}\label{eq: h_info_beta_inverse}
    \mathcal{I}^{\beta\beta} =
\left(\mathcal{I}_{\beta\beta}-\left[\mathbf{0}, \mathcal{I}_{\beta z}\right] \begin{bmatrix}
        \mathcal{I}_{\gamma \gamma} & \mathcal{I}_{\gamma z}\\
        \mathcal{I}_{\gamma z} & \mathcal{I}_{zz}
    \end{bmatrix}^{-1} \left[\mathbf{0}, \mathcal{I}_{\beta z}\right]^\intercal \right)^{-1},
\end{equation}
where the above $\mathbf{0}$ is $\mathbf{0}_{(p+1)\times q}$.
Whenever $\mathcal{I}_{\beta z} = \mathbf{0}_{(p+1)\times(nd)}$ we get $\mathcal{I}^{\beta\beta} = (\mathcal{I}_{\beta\beta})^{-1}$, which results in a computation that avoids the inversion of a $(q+nd)\times (q+nd)$ matrix and rather replaces it with inversion of a smaller $(p+1)\times (p+1)$ matrix. 
The next proposition shows that models with similarity being the Euclidean distance satisfy this property under a mild condition. 

\begin{proposition}
    \label{prop: fast_inverse}
    Consider a GLSM with canonical link such that $\alpha(\mathbf{z}_1, \mathbf{z}_2) = - ||\mathbf{z}_1-\mathbf{z}_2||_2^2$. 
    %Assume that $f_\gamma(\mathbf{z}_1)$ satisfies either~\hyperref[hyp: h2]{(H2)} or \hyperref[hyp: h3]{(H3)} and that the $h$-likelihood is taken as in Equation~\eqref{eq: hlike_glsm}. 
    Let $g'$ denote the derivative of $g$. If, for all $\beta, \mathbf{x}_{12}\in \mathbb{R}^{p+1}$, we have
\begin{equation*}
    \mathbb{E}\left[ \Big \|g'\Big(\mathbf{x}_{12}^\intercal \beta - \|\mathbf{Z}_1- \mathbf{Z}_2 \|_2^2\Big) \mathbf{Z}_1 \Big \|_2 %\big| \mathbf{X}_{12} = \mathbf{x}_{12}
    \right] < +\infty,
\end{equation*}
    then $\mathcal{I}_{\beta z} = \mathbf{0}_{(p+1)\times(nd)}$.
\end{proposition}

    The proof of this result stands in Section 2 of the supplementary material.

\subsection{Model diagnostics}
\label{sec: diagnostic_anlaysis}

    Performing model diagnostics is challenging for the GL\-SM as it requires checking i) the structural part $\mathbf{x}\beta$; ii) the distribution of $\mathbf{Y}$; iii) the distribution of $\mathbf{Z}$; iv) the interaction function $\alpha$; and possibly v) the dimension $d$ of the latent space. We  investigate how the Dunn-Smyth randomized quantile residuals \citep{dunn1996randomized} may aid in the process.

    Let $F = F(\cdot|\beta,\phi,\mathbf{x}_{ij}, \mathbf{z}_i, \mathbf{z}_j)$ be the cummulative distribution function (cdf) of $Y_{ij}| $ $ \mathbf{x}_{ij}, $ $\mathbf{Z}_i=\mathbf{z}_i, \mathbf{Z}_j=\mathbf{z}_j$. If $F$ is continuous, taking $\Phi$ as being the cdf of the standard normal, we obtain that  $\Phi^{-1}$ $(F(Y_{ij} |$  $\beta,\phi,\mathbf{x}_{ij}, \mathbf{z}_i, \mathbf{z}_j))$ has standard normal distribution. If $\hat{\beta}_H$, $\hat{\phi}_H$ and $\hat{\mathbf{z}}_H$ are consistent, then we expect the residuals
\begin{equation*}
    r_{ij} = \Phi^{-1}(F(Y_{ij}|\hat{\beta}_H, \hat{\phi}_H, \mathbf{x}_{ij}, \hat{\mathbf{z}}_i, \hat{\mathbf{z}}_j)),
\end{equation*}
    to have a distribution close to the standard normal. If $F$ is not continuous, then we can set the residuals as
\begin{equation*}
    r_{ij} = \Phi^{-1}(F(u_{ij}|\hat{\beta}_H,\mathbf{x}_{ij}, \hat{\mathbf{z}}_i, \hat{\mathbf{z}}_j)),
\end{equation*}
    where $u_{ij}\sim \text{Unif}(a_{ij}, b_{ij})$, with $a_{ij} = \lim_{y\uparrow y_{ij}}F(y|\hat{\beta}_H,$ $\hat{\phi}_H, \mathbf{x}_{ij}, \hat{\mathbf{z}}_i, \hat{\mathbf{z}}_j)$ and $b_{ij} = F(y_{ij}|\hat{\beta}_H, \hat{\phi}_H\mathbf{x}_{ij}, \hat{\mathbf{z}}_i, \hat{\mathbf{z}}_j)$. Again, the residuals should approximately have standard normal distribution.

    Whenever the model is incorrectly specified, we expect stronger deviations from the standard normal for the randomized quantile residuals. Therefore, a QQ-plot of the residuals against the theoretical quantiles of the normal distribution is useful as a diagnostic tool. When the model is correctly specified or is adequate, the residuals should be somewhat close to the theoretical QQ-line, and inside of the Monte Carlo confidence bands, obtained through parametric bootstrap (relying on $M=200$ new samples). 
    
\begin{figure}[t]
    \centering
    \includegraphics[width=\linewidth]{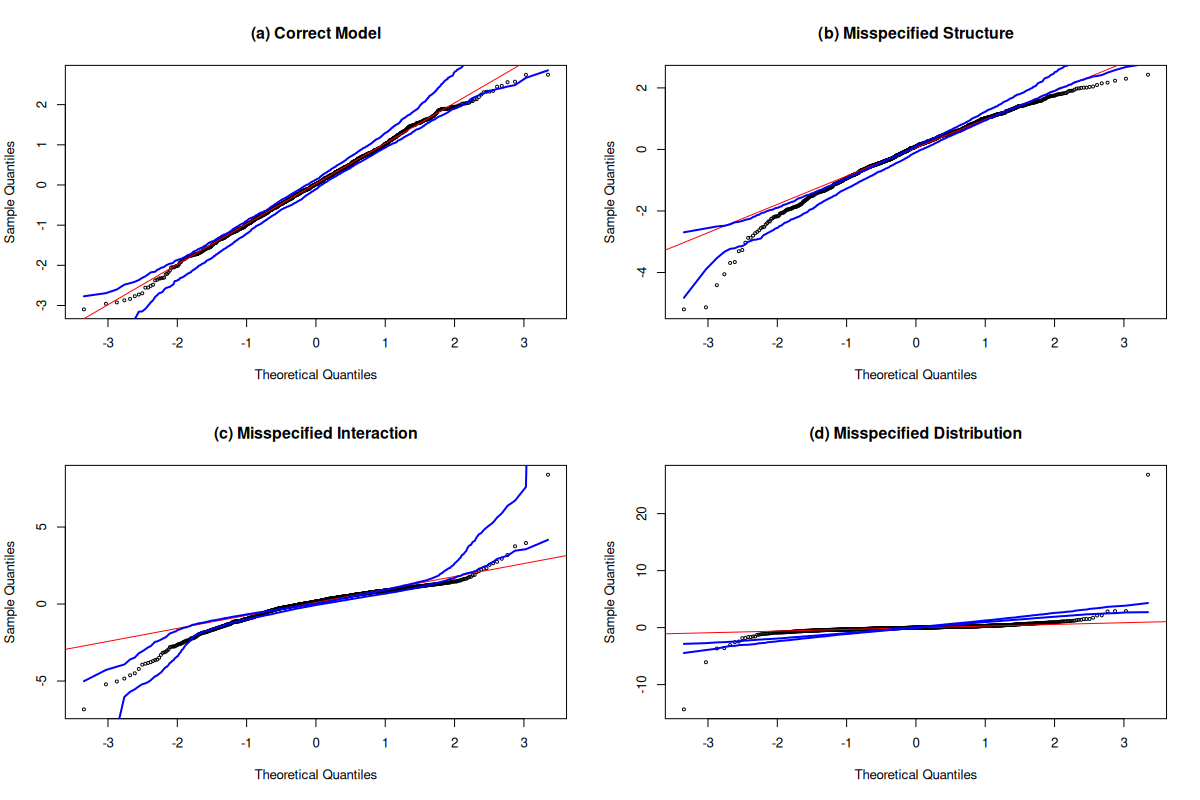}
    \caption{Randomized quantile residuals of $\mathbf{Y}$ for four different scenarios. The red line shows the theoretical line and blue lines indicate the Monte Carlo 95\% confidence bands.}
    \label{fig:model_diagnostics_four_examples}
\end{figure}

    Figure~\ref{fig:model_diagnostics_four_examples} shows examples of the behavior of these residuals in four different scenarios: Scenario (a) shows a correctly specified normal GLSM where $
    \eta_{ij} = \mathbb{E}[Y_{ij}|$ $ \mathbf{x}_{ij}, \mathbf{Z}_i, \mathbf{Z}_j] = \beta_0 + \beta_1x_{ij,1} + \beta_2x_{ij,1}^2 - ||\mathbf{Z}_1 - \mathbf{Z}_2||_2^2$. Scenario (b) uses the same model for generating the data as in (a), but misspecifies the structure for the statistical analysis by not adding the quadratic term $\beta_2x_{ij,1}^2$. Scenario (c) also uses the same model as in (a), but misspecifies the interaction by using the inner product similarity. Finally, scenario (d) considers a GLSM where $Y_{ij}$ has a translated Student-$t$ distribution  $(Y_{ij}-\eta_{ij})| \mathbf{x}_{ij}, \mathbf{Z}_i, \mathbf{Z}_j \sim t_{5}$, but it misspecifies the distribution considering a normal GLSM.
    %(a) when the model is correctly specified; (b) when the model structure is incorrectly specified; (c) when the interaction function is chosen incorrectly; (d) when the conditional distribution of $Y_{ij}$ is incorrectly specified. In all misspecified cases, the residuals seem to be significantly outside the Monte Carlo confidence bands.

\section{Sparsity and interpretability}
\label{sec: sparsity}

    One recurring property of real networks is sparsity: as the number of nodes $n$ grows, the number of edges $|E(n)|$ grows with an order such that the graph is not dense, namely $|E(n)| = o(n^2)$. On the other hand, most real networks are also not empty, i.e. $\lim_{n\rightarrow\infty}|E(n)| = \infty$. It has been shown, however, that the graphs generated by the standard LSM  (Example~\ref{example: original_lsm}) are either dense or empty \cite[see Proposition 2 in][]{ spencer2017projective}. 

     We seek an approach to generate sparse graphs that preserves the relevant network properties captured by the LSM along with the statistical interpretability of the covariates: a standard way to interpret the effect of the covariates in Example~\ref{example: original_lsm} is through the log-odds ratio. 
    
    Let $k\in [p]$ and fix $\mathbf{x}^{*}_{ij}\in \mathbb{R}^{p+1}$ and $\mathbf{x}^{(k)}_{ij} = \mathbf{x}^{*}_{ij} + e_{k}$, where $e_k$ is the $k$-th vector of the canonical base in $\mathbb{R}^{p+1}$. The log-odds ratio for the $k$-th covariate for the conditional model is
%%%%%
\begin{equation*}
    \log\left(OR_{ij}^{(k)}\right) := \log \left( \frac{\frac{\mathbb{P}\left(Y_{ij} = 1| \mathbf{Z}_i, \mathbf{Z}_j, %\mathbf{X}_{ij} = 
    \mathbf{x}^{(k)}_{ij}\right)}{1 - \mathbb{P}\left(Y_{ij} = 1| \mathbf{Z}_i, \mathbf{Z}_j, %\mathbf{X}_{ij} = 
    \mathbf{x}^{(k)}_{ij}\right)}}{\frac{\mathbb{P}\left(Y_{ij} = 1| \mathbf{Z}_i, \mathbf{Z}_j, %\mathbf{X}_{j} = 
    \mathbf{x}^{*}_{ij}\right)}{1 - \mathbb{P}\left(Y_{ij} = 1| \mathbf{Z}_i, \mathbf{Z}_j, %\mathbf{X}_{ij} = 
    \mathbf{x}^{*}_{ij}\right)}} \right) = \beta_k.
\end{equation*}
%%%%%
    %In the next subsection, w
    We show that we can make the standard LSM sparse while retaining the interpretability for the parameters. 
    %In Section~\ref{sec: application}, we use this modification to analyze a sparse citation network.
    
\subsection{Sparse interpretable Bernoulli GLSM}

    We  propose a sparse modification of the Bernoulli GLSM   (Example~\ref{example: original_lsm})  
    %and compute the exact order of the density of that   model.
    with controlled density order. 

\begin{proposition}
    Consider a modification of the standard GLSM from  Example~\ref{example: original_lsm} where 
\begin{equation*}
    \mathbb{P}(Y_{ij}=1|\mathbf{x}_{ij}, \mathbf{Z}_i, \mathbf{Z}_j) = g(\mathbf{x}_{ij}^\intercal \beta + \alpha(\mathbf{Z}_i, \mathbf{Z}_j) + \omega_n),
\end{equation*}
with $(\omega_n )_{n \ge 1}$ a sequence decreasing to $-\infty$. 
    Let $T_{ij} = \mathbf{X}_{ij}^\intercal \beta + \alpha(\mathbf{Z}_i,\mathbf{Z}_j)$ and assume there exist two constants $t^*\in \mathbb{R}$ and $c > 0$ such that $\mathbb{P}(T_{ij} > t^*) \geq c$ for all $(i,j)\in \mathbb{N}^2, i<j$. Moreover, assume there exists a constant $\tilde{M}$ such that $\mathbb{E}[e^{T_{ij}}] \leq \tilde{M}$ for all $(i,j)\in \mathbb{N}^2, i<j$. Then, 
\begin{equation*}
    \mathbb{E}(|E(n)|)\asymp {\binom{n}{2}}\frac{\exp(\omega_n)}{1 + \exp(\omega_n)} .
\end{equation*}
    \label{prop: density_sparse_lsm}
\end{proposition}

    The proof stands in Section 3 of the supplementary material. Both assumptions are met when $\alpha$ is the Euclidean interaction and $\mathbf{x}$ is either fixed and bounded with respect to $n$, or $\mathbf{X}$ is random and $(\mathbf{X}_{ij})_{1\le i<j\le n}$ are i.i.d., independent from the $\mathbf{Z}_i$'s and such that $\mathbb{E}[e^{\mathbf{X}_{12}^\intercal \beta}] < +\infty$.
    
    It is straightforward to show that the conditional log-odds ratio for the $k$-th covariate in the  sparse model is still $\beta_k$. However, we are also  interested in the marginal log-odds ratio. Let $\mathbf{v}\in \mathbb{R}^{p+1}$ and define
%%%
\begin{align*}
    &A_{ij}(\omega_n, \beta, \mathbf{v}) = \int_{\mathcal{Z}^2}\frac{e^{\alpha(\mathbf{z}_i,\mathbf{z}_j)} f_\gamma(\mathbf{z}_i)f_\gamma(\mathbf{z}_j)}{1+e^{\omega_n + \mathbf{v}^\intercal \beta+\alpha(\mathbf{z}_i,\mathbf{z}_j)}} d\mathbf{z}_id\mathbf{z}_j\\
    &B_{ij}(\omega_n, \beta, \mathbf{v}) = \int_{\mathcal{Z}^2}\frac{f_\gamma(\mathbf{z}_i)f_\gamma(\mathbf{z}_j)}{1+e^{\omega_n + \mathbf{v}^\intercal \beta+\alpha(\mathbf{z}_i,\mathbf{z}_j)}}d\mathbf{z}_id\mathbf{z}_j.
\end{align*}
    The log-odds ratio for the marginal model is given by 
%%%
\begin{equation*}
\begin{split}
    \log&\left(OR_{ij,\text{marg}}^{(k)}\right) 
    = \log \left( \frac{\frac{\mathbb{P}\big(Y_{ij} = 1| %\mathbf{X}_{ij} = 
    \mathbf{x}^{(k)}_{ij}\big)}{1 - \mathbb{P}\big(Y_{ij} = 1| %\mathbf{X}_{ij} = 
    \mathbf{x}^{(k)}_{ij}\big)}}{\frac{\mathbb{P}\big(Y_{ij} = 1| %\mathbf{X}_{ij} = 
    \mathbf{x}^{*}_{ij}\big)}{1 - \mathbb{P}\big(Y_{ij} = 1| %\mathbf{X}_{ij} = 
    \mathbf{x}^{*}_{ij}\big)}} \right) \\
    &= \beta_k +  \log\left(\frac{B_{ij}\big(\omega_n,\beta, \mathbf{x}_{ij}^{*}\big)}{B_{ij}\big(\omega_n,\beta, \mathbf{x}_{ij}^{(k)}\big)} \frac{A_{ij}\big(\omega_n,\beta, \mathbf{x}_{ij}^{(k)}\big)}{A_{ij}\big(\omega_n,\beta, \mathbf{x}_{ij}^{*}\big)}\right).
    \end{split}
    %\label{eq: log_odds_equation}
\end{equation*}

    Although the log term cannot be eliminated, it converges to $0$ in the sparse model under a weak condition over $\mathbf{Z}$, as established in the following proposition.
    
\begin{proposition}\label{prop: log_odds_preservation}
    Consider the sparse modification of a Bernoulli GLSM with logit link function. Assume further that $(\omega_n)_{n\ge 1}$ is strictly decreasing, $\lim_{n\rightarrow\infty}\omega_n= -\infty$, and $\mathbb{E}\left[e^{\alpha(\mathbf{Z}_1, \mathbf{Z}_2)}\right] < +\infty$. Then
%%%%
\begin{equation*}
    \lim_{n\rightarrow \infty} \log\left(OR_{ij,\text{marg}}^{(k)}\right) = \log\left(OR_{ij}^{(k)}\right) = \beta_k,
\end{equation*}
    for every $i, j \in \mathbb{N}, i<j$, and $k\in [p]$.
    
\end{proposition}

    The proof stands in the supplementary material (Section 3). Proposition~\ref{prop: log_odds_preservation} allows us to interpret the log-odds ratio directly for the marginal model when the graph size is sufficiently large. The integrability assumption of the proposition is easily met when using the Euclidean interaction function $\alpha(\mathbf{z}_1, \mathbf{z}_2) = -||\mathbf{z}_1 - \mathbf{z}_2||_2^2$.

\section{Simulations}
\label{sec: simulation_study}
    \subsection{Settings}
    Simulations were performed in order to check the consistency of the MHLE and the coverage of the confidence intervals (CI) prescribed by the  conjecture stated in \eqref{eq: asympt_dist_mhle_glsm}. 
    We present and discuss the results for the models presented in the examples from Section~\ref{sec: hlike_glsm}. For the Bernoulli model (Example~\ref{example: original_lsm}), we compared our results to the ones obtained from Latentnet, the reference package to fit the original LSM \citep{latentnet2008, latentnet2024}. The Poisson (Example~\ref{example: poisson_normal_GLSM}) and Normal (Example~\ref{example: normal_combined_effect}) cases are presented in Section 4 of the supplementary material. An additional simulation study is provided in the supplementary material (Section 4.3) where the distribution of $\mathbf{Z}$ is misspecified, to understand the impacts on the MHLE estimates.

    For each scenario (corresponding to fixed model, number of nodes and parameter), we simulate 50 replicated datasets. First, we propose pointwise estimates of the parameters (and latent variables) obtained from MHLE across those 50 replicates. Then, we compute the estimator $\hat{\mathcal{I}}$ obtained from the plug-in of the former estimate into the conditional $h$-information~\eqref{eq:cond_h_info}. In the particular case where we rely on Euclidean similarity (namely for the Poisson example in the supplementary material),  Proposition~\ref{prop: fast_inverse} enables a fast matrix inversion for computing the estimator $\hat{\mathcal{I}}^{\beta\beta}:=[\hat{\mathcal{I}}^{-1}]_{\beta\beta}$  using simply $ (\hat{\mathcal{I}}_{\beta \beta})^{-1}$, that is, inverting only a small matrix with size $(p+1)\times(p+1)$. Otherwise, we rely on the full matrix inversion $\hat{\mathcal{I}}^{-1}$. We show the estimated variances of the parameters (the diagonal terms of $\hat{\mathcal{I}}^{\beta\beta}$) and compare those boxplots with the empirical variance of the parameters (across the 50 replicates). If the asymptotic variance prescribed by~\eqref{eq: asympt_dist_mhle_glsm} holds, then the boxplots should follow 
    these empirical values closely.
    Finally, using the approximation~\eqref{eq: asympt_dist_mhle_glsm}, we are able to construct confidence intervals for the parameter $\beta$. Thus, we computed observed   coverage (across the 50 replicated dataset) for confidence intervals at $95\%$ level, which are expected to fluctuate around their nominal value whenever the  approximation~\eqref{eq: asympt_dist_mhle_glsm} is valid.  

For the Bernoulli GLSM example, we can compare the MHLE estimates to the Latentnet ones. Latentnet is an R package  that uses Bayesian inference to estimate the parameters and provide credibility intervals for the LSM. Since it was one the first packages to implement the inference for the LSM and it is still   regularly updated, we use it as reference for comparison. For the Latentnet approach and for each of the 50 replicated datasets,  we compute mean posterior estimates  (resp. standard deviation, sd and 95\% credibility intervals obtained from the $2.5\%$ to the $97.5\%$ quantiles)   for the parameters   $\beta, \sigma_Z$ obtained by considering $4{,}000$ samples of their posterior distribution. 
    
\subsection{Bernoulli GLSM results}

    We considered a standard GLSM as in Example~\ref{example: original_lsm} taking $\alpha(\mathbf{z}_1, \mathbf{z}_2) = \mathbf{z}_1^\intercal \mathbf{z}_2$, intercept $\beta_0 = 0.5$, covariates parameters $\beta_{1:4} = 
    %(\beta_1,\beta_2,\beta_3,\beta_4) = 
    (0.0, -1.2, 2.0, 0.4)$, i.i.d. covariates sampled as $X_{i,j} \sim \mathcal{N}_4(\mathbf{0}_4, I_{4\times4})$ for $i<j \in V$, and spherical normal latent variables $\mathbf{Z}_i\sim \mathcal{N}_2(\mathbf{0}_2, \sigma_Z^2I_{2\times2})$, where $\sigma_Z=1.3$. The number of nodes varied from $n=100$ to $1000$ in steps of $100$ keeping the parameters fixed.
    %and we simulated $50$ datasets for each configuration.

\begin{figure}[t]
    \title{Convergence plots for $\beta$}
    \centering
    \includegraphics[width=1\linewidth]{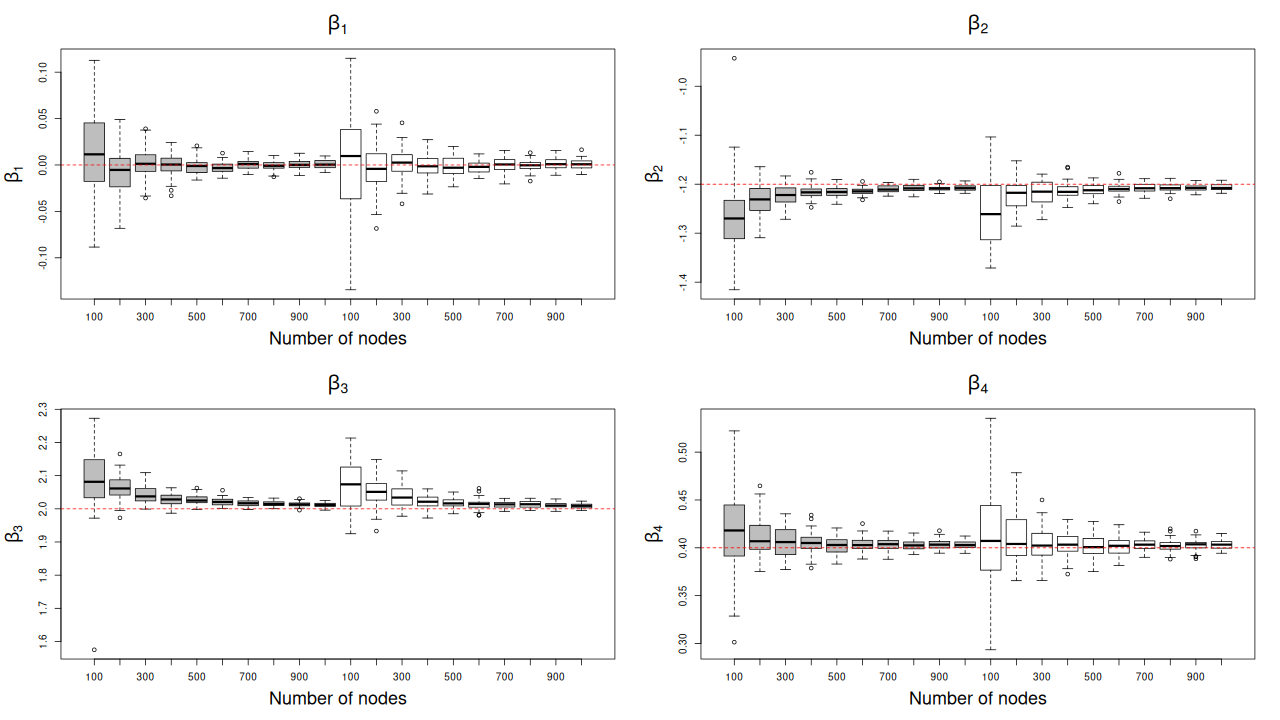}
    \caption{Convergence plots for $\hat{\beta}_{1:4}$ for the MHLE (gray, on the left) and Latentnet (white, on the right) in the Bernoulli GLSM. The estimates were grouped in boxplots for each number of nodes and then compared against the true value $\beta_{1:4} = (0.0, -1.2, 2.0, 0.4)$ (red dashed line).}
    \label{fig: beta_convergence_comparison}
\end{figure}

\begin{figure}[t]
    \title{Convergence plots for $\sigma_Z$ and $\beta_0$}
    \centering
    \includegraphics[width=1\linewidth]{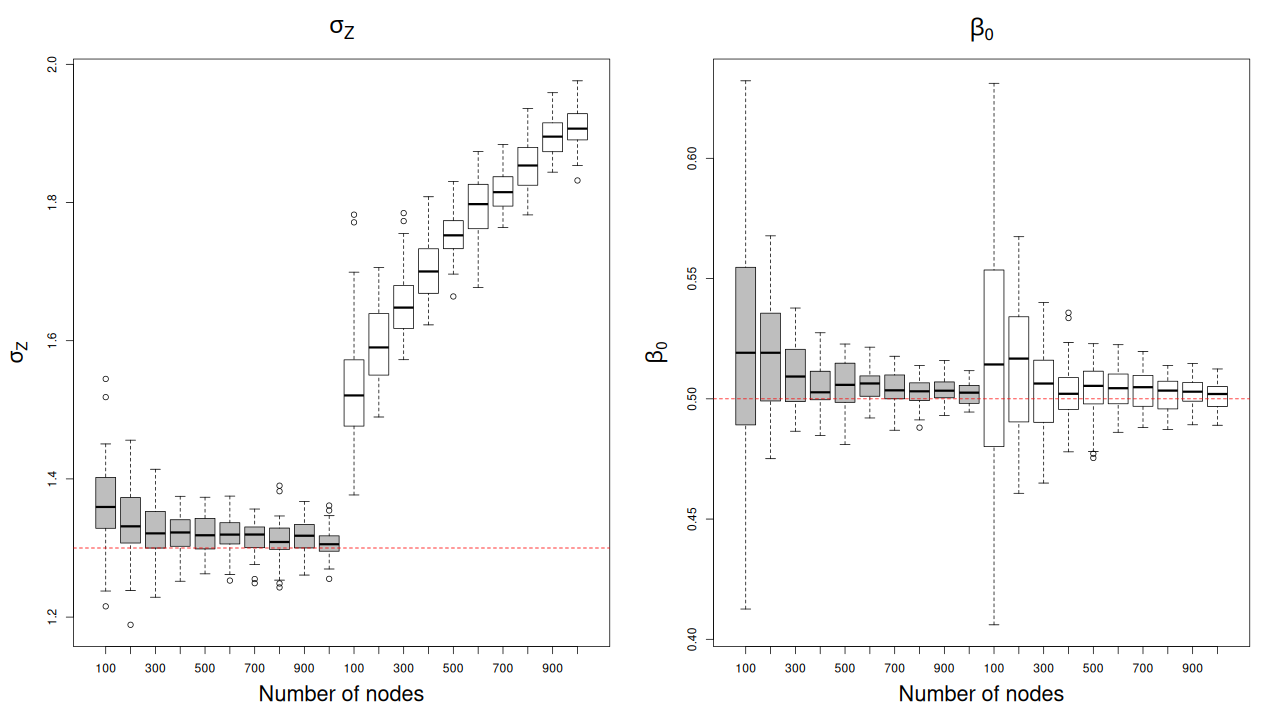}
    \caption{Convergence plots for $\hat{\sigma}$ and $\hat{\beta}_0$ for the MHLE (gray, on the left) and Latentnet (white, on the right) in the Bernoulli GLSM. The estimates were grouped in boxplots for each number of nodes and compared against the true values $\sigma_Z = 1.3$, $\beta_0 = 0.5$ (red dashed line).}
    \label{fig: sigma_mu_convergence_comparison}
\end{figure}

    Figure~\ref{fig: beta_convergence_comparison} shows the estimates of the MHLE and Latentnet for the covariate parameters $\beta_{1:4}$. All plots indicate the convergence of the MHLE and Latentnet estimators as the number of nodes increases. 
    %the boxplots are narrowing around the dashed red lines that indicate the true values of the parameters. 
    It is also noticeable for $\beta_2$ and $\beta_3$ that the estimates seem to be biased for fixed number of nodes (resp. over and under-estimating the true value). %since the estimates seem to converge to the true value asymmetrically, but nevertheless consistent.  
    Figure~\ref{fig: sigma_mu_convergence_comparison} shows that the estimates for the intercept $\beta_0$ is also  consistent for both methods, and it shows that the estimates for $\sigma_Z$ appear to be consistent for the MHLE. Surprisingly, the Latentnet estimates for $\sigma_Z$ deviate from the true value as the number of nodes grows.

\begin{figure}[t]
    \title{Standard errors comparison for $\hat\beta$}
    \centering
    \includegraphics[width=1\linewidth]{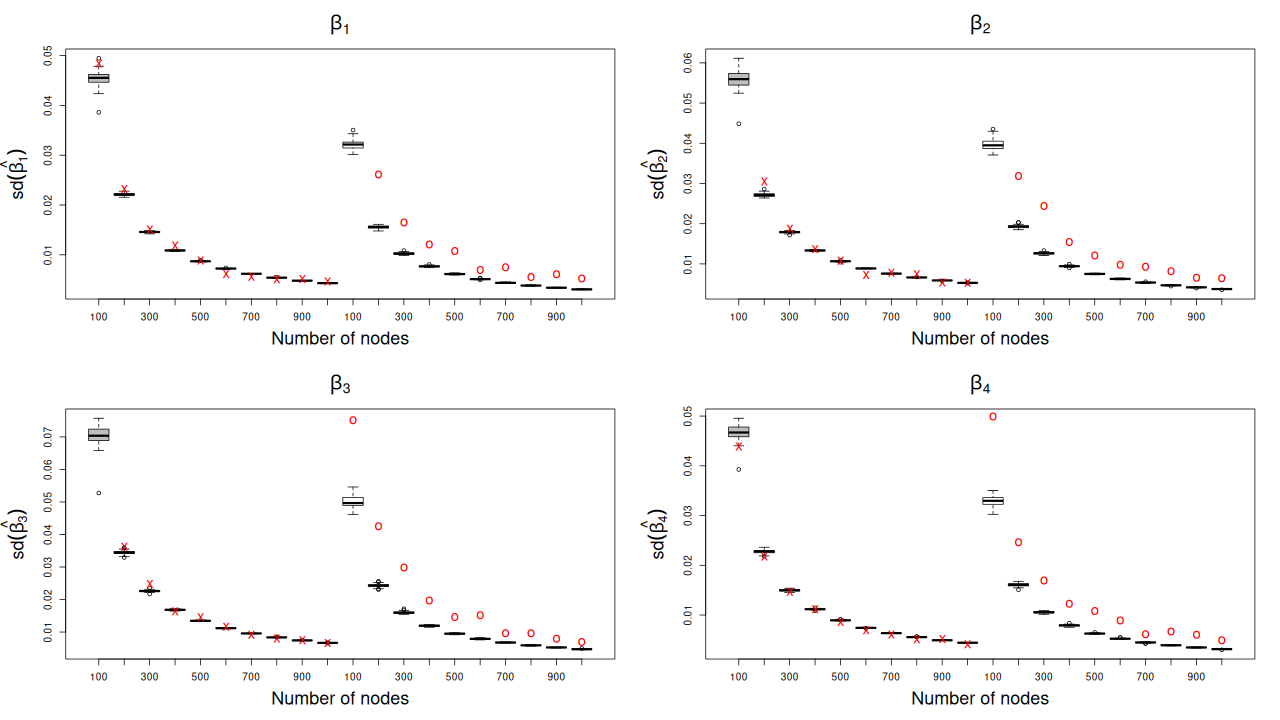}
    \caption{
    For each fixed number of nodes $n$, boxplots show the estimators of the standard deviation of $\hat \beta$, obtained through $\hat{\mathcal{I}}^{\beta\beta}$ for MHLE (gray on the left) and through the empirical sd of the 4000 samples of the 
    posterior distribution for Latentnet (white, on the right). Markers indicate the empirical sd computed across the 50 replicates (red crosses for MHLE and red circles for Latentnet).}
    \label{fig: beta_sd_comparison}
\end{figure}

    Figure~\ref{fig: beta_sd_comparison} depicts the comparison of the conditional $h$-information estimates and the single value of empirical standard deviation of $\hat{\beta}_H$ across the 50 replicates. As for MHLE, the variance estimates converge to the empirical value, indicating that the asymptotic variance of the estimates is close to the diagonal values in $\mathcal{I}^{\beta\beta}$.
%%%%%%%%%%
    %Figure~\ref{fig: beta_sd_comparison} also compares standard errors of the posterior mean estimator $\hat \beta$ in the Latentnet,  obtained from the posterior density (through the $4{,}000$ samples created for each fixed replicated dataset) to the single value empirical sd computed across the 50 replicated datasets.  
    As for Latentnet, notice that the  boxplots are almost always below the empirical values, 
    %red ``O'' markers, 
    meaning that the Latentnet posterior distribution underestimates the standard deviation of its corresponding estimator $\hat{\beta}$.

\begin{figure}[t]
    \title{CI coverage for $\boldsymbol{\beta}$}
    \centering
    \includegraphics[width=1\linewidth]{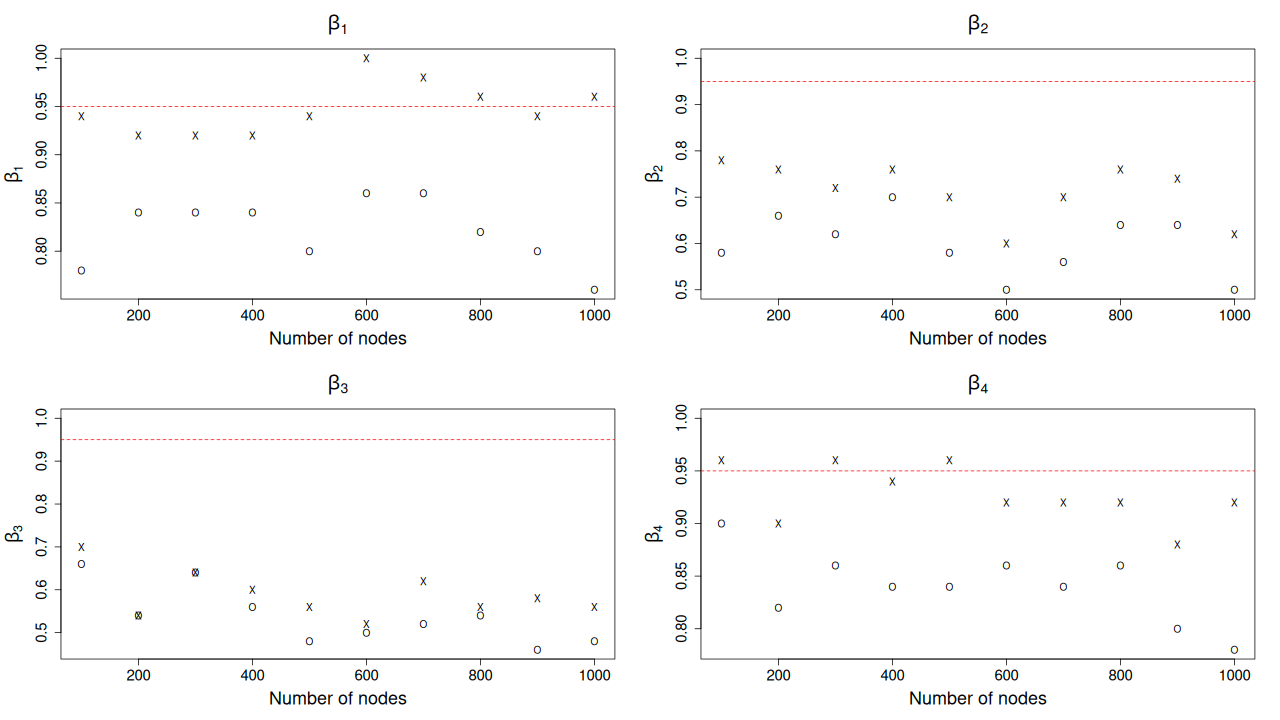}
    \caption{Coverage of confidence/credibility interval for $\beta$ per number of nodes. The dashed red line displays the reference level of $95\%$. The cross and circle markers show the coverage of the MHLE and Latentnet, respectively.}
    \label{fig: beta_ci_comparison}
\end{figure}
    
    Finally, Figure~\ref{fig: beta_ci_comparison} shows the confidence/credibility interval coverage for the MHLE and Latentnet. Asymptotic confidence intervals for the MHLE were created considering the 95\% confidence intervals from the asymptotic distribution of \eqref{eq: asympt_dist_mhle_glsm} combined with the former approximation $(\hat{\mathcal{I}}_{\beta \beta})^{-1}$ for the limiting covariance $\mathcal{I}^{\beta \beta}$. 
    The coverage for the MHLE seems adequate for $\beta_1$ and $\beta_4$ since we expect at least a $0.06$ fluctuation around the reference level considering a normal approximation from the $50$ samples. The coverage is lower for $\beta_2$ and $\beta_3$, most likely since the estimates seem to be biased for each number of nodes, as displayed in Figure~\ref{fig: beta_convergence_comparison}. It is noticeable that the coverage of the Latentnet is always inferior to that of the MHLE, and even for $\beta_1$ and $\beta_4$ the coverage is way below the nominal value, as expected from the underestimation of the standard deviation shown in Figure~\ref{fig: beta_sd_comparison}.

\section{Applications}
\label{sec: application}

\subsection{Citation Network}

    The Cora dataset consists of a citation network between 2{,}708 scientific publications in machine learning \citep{sen2008collective}. 
    %, mccallum2000automating}. 
    A directed edge exists between two articles if the first cites the second. Each publication is classified according to seven subjects, and is associated to a bag-of-words vector for 1{,}433 unique tokens, where each entry is either 0 or 1 indicating if the token is absent or present, respectively. % Figure~\ref{fig: cora_network_glsm} gives us a glance of the network, and the estimated density of $0.0014$ suggests that it is sparse.

% \begin{figure}[t]
%     \centering
%     \includegraphics[width=0.9\linewidth]{Figures/applications/cora_graph.png}
%     \caption{Cora citation network using the force directed layout. Node positions are merely for visualization and are not related to the latent variables. }
%     \label{fig: cora_network_glsm}
% \end{figure}
    
%The dataset is frequently used as a standard benchmark to compare the accuracy of graph neural networks \citep{dwivedi2023benchmarking}, but it can also be used to study homophily. Studies of citation networks revealed that homophily plays an important role in the formation of edges \citeP{ciotti2016homophily}. 

We study homophily by extracting two covariates: subject and content similarity between articles. The first covariate, $S_{ij}$, is an indicator that the $i$-th and $j$-th articles have the same classification subject among the seven classes provided, while the second, $J_{ij}$, is the Jaccard similarity between their bag-of-words \citep{jaccard1901etude}. Let $B_i$ and $B_j$ be the set of words present in the bag-of-words of articles $i$ and $j$, respectively. The Jaccard similarity is defined as a ratio between the cardinalities of the intersection over the union 
%\begin{equation*}
%    J_{ij} = \frac{|B_i \cap B_j|}{|B_i \cup B_j|}.
%\end{equation*}
$J_{ij} =|B_i \cap B_j|/|B_i \cup B_j|$. 
    Intuitively, $J_{ij}$ measures the proportion of common words across the total number of words present in both articles. The similarity ranges in $[0, 1]$, being $0$ if there are no common words, and $1$ if the same words are present in both.

We fitted Bernoulli GLSMs with normal latent variables in dimension $d$ and five  different interactions (1) 
Euclidean similarity with $d=2$; (2) inner product similarity  with $d=2$; (3) node random effects  with $d=1$; 
(4) node random effects with Euclidean similarity  with $d=3$; (5) node random 
effects with inner product similarity  with $d=3$. Then, we chose the model which had the 
most appropriate randomized quantile residuals (by visual inspection). Both 
models (3) and (5) had good residuals, and we selected model (3) since it is a simpler model. The mean modeling equation was given by
\begin{align*}
    &\mathbb{P}(Y_{ij}=1| \mathbf{x}_{ij}, \mathbf{Z}_i, \mathbf{Z}_j) \\
    & \quad = \mbox{logit}^{-1}(\beta_0 + \beta_1\mbox{S}_{ij} + \beta_2\mbox{J}_{ij} + \mathbf{Z}_i + \mathbf{Z}_j). 
\end{align*}

Table~\ref{tab: comparison_of_results_cora} shows that the covariates have positive and significant effects, as expected from the discussion of \cite{ciotti2016homophily}, meaning that homophily seems to be one of the relevant phenomena for the presence of edges in the Cora network.

\begin{table}[ht]
\centering
    \caption{
    $H$-likelihood estimates, standard errors, and confidence intervals for the Cora citation network.}
    \label{tab: comparison_of_results_cora}
    \begin{tabular}{| *{4}{c|} }
        \hline
       &   Estimate  &   Sd  &   $95\%$ CI\\
        \hline
    (Intercept)   &  -6.956  &   0.029  &   (-7.013, -6.900)\\
    Same Subject &   0.153    &    0.036   &    (0.082,  0.224) \\
    Jaccard Similarity   &   1.298    &   0.451   &   (0.414,  2.183)  \\  
    $\hat{\sigma}_{Z}$   &    0.498   &   -    &   -  \\     
    \hline
        
    \end{tabular}
\end{table}

\begin{figure}[t]
    \centering
    \includegraphics[width=0.9\linewidth]{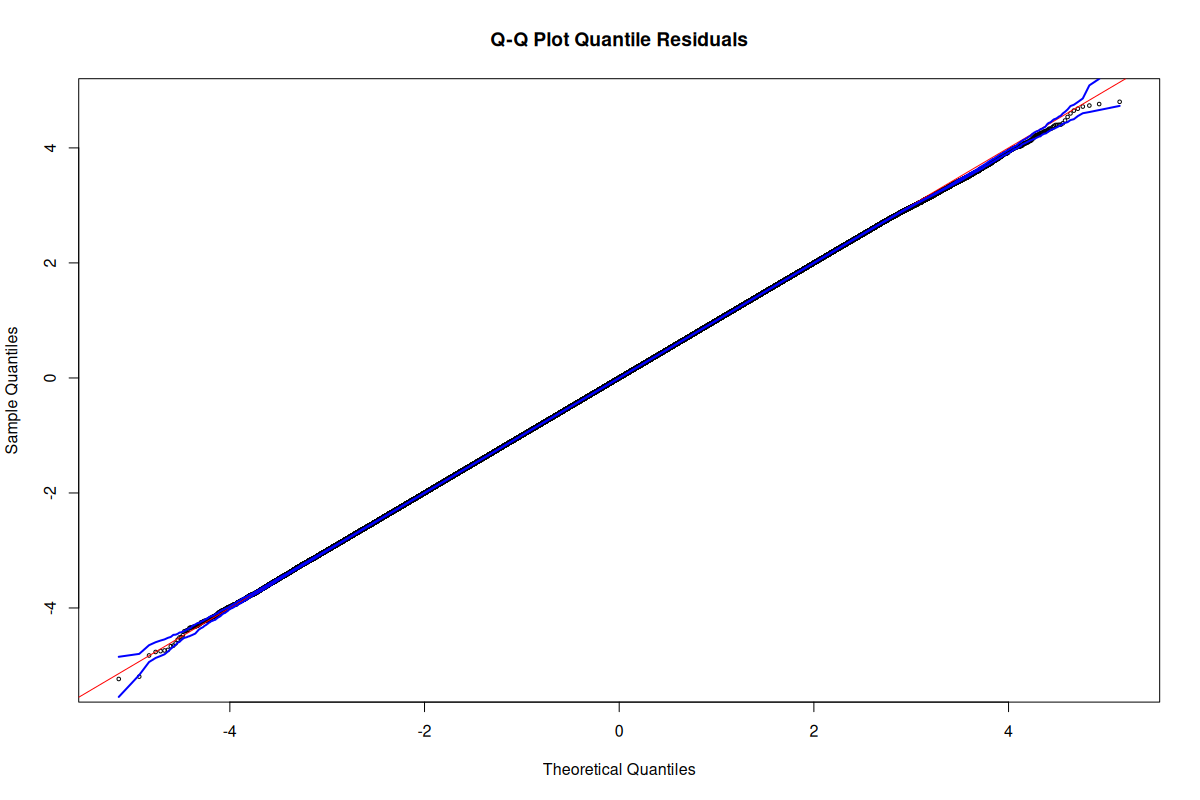}
    \caption{Residuals diagnostics for the selected GLSM in the Cora dataset. The panel shows the QQ- plot for the standardized residuals; the red line shows the theoretical line, while the blue lines show the Monte Carlo 95\% confidence bands ($200$ bootstrap samples).}
    \label{fig: cora_diagnostics}
\end{figure}

    Figure~\ref{fig: cora_diagnostics} shows the diagnostic plots for the model. The QQ-residuals plot display a good behavior, with no suspects for a strong violation of the hypothesis. 
    % The second image shows a heatmap for the density of the residuals versus fitted values. Most values are strongly concentrated near the fitted value of zero and with good symmetric residuals. Few points can be found for higher values of $\hat{\mathbf{Y}}$, with highest fitted value being $0.55$, which is reasonable due to the sparsity of the network. Still, the residuals still look symmetric around zero.

\subsection{Tree-Fungus network}

    The Tree-Fungus network is a compilation of records of tree diseases caused by parasite fungi in French forests \citep{vacher2008architecture}. The original dataset consists of a bipartite network linking species of parasitic fungi (a total of $157$ species of parasites) to tree species (a total of $51$ tree species) which they infect. To further study the host/parasite interaction, the authors collected additional information on fungal species phylogeny and life-history strategy, as well as tree species phylogenetic data and geographical distribution.

\begin{figure}[t]
    \centering
    \includegraphics[width=0.9\linewidth]{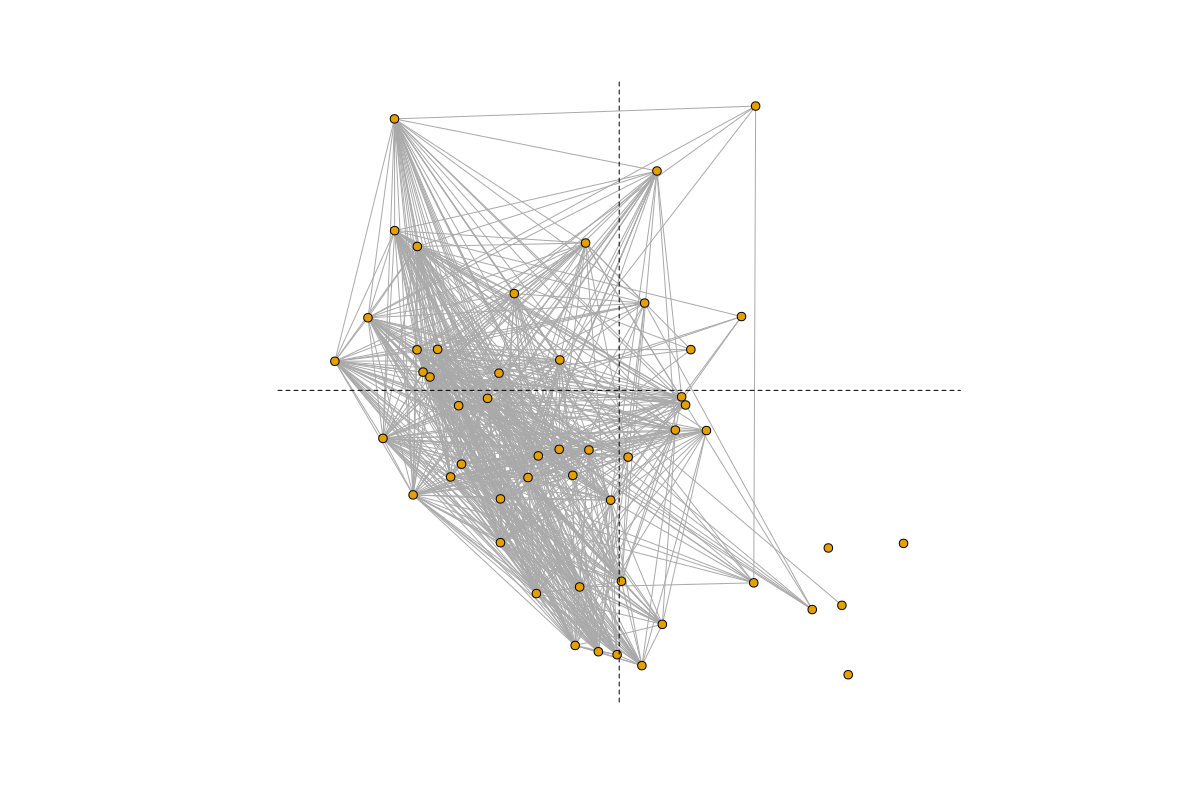}
    \caption{Tree-tree parasite sharing network using the estimated latent positions as layout. Each node represents a tree species, and an edge represents that the two species share at least one parasite. The dashed lines show the X-Y axis. The unweighted version of the network is shown for visual clarity.}
    \label{fig: vacher_network_data}
\end{figure}

    One question of interest is if phylogenetic and environmental traits of tree species can explain similarities in their observed set of parasitic fungi \citep{mariadassou2010uncovering}. To answer such a question, an undirected weighted network of the $51$ tree species can be constructed where an edge between species exist if they share at least one common parasitic fungi and the weight is the number of shared parasitic species. Figure~\ref{fig: vacher_network_data} displays the network obtained.  
    %(with a layout given by the latent positions estimated through {\cath $h$-likelihood OR Latentnet???)}. 
    The traits are introduced as network covariates: taxonomic distance $T_{ij}$ between the $i$ and $j$-th species, the log-genetic distance $G_{ij}$, and the geographical distance $D_{ij}$. Both taxonomic distance and genetic distances are phylogenetic traits and of common use in ecological analysis. The geographical distance is the Jaccard distance computed over the geographical distribution \citep{mariadassou2010uncovering}. 

    We investigate the association between the traits and the observed edges by fitting a Poisson GLSM with  spherical normal latent variables in dimension $d$ and common variance $\sigma_Z^2$. %following a spherical bivariate normal distribution $\mathbf{Z}_i\sim\mathcal{N}_2(\mathbf{0}_2, \sigma_Z^2I_{2\times2})$. 
    We fitted five different Poisson GLSMs with different interactions: (1) Euclidean similarity with $d=2$; (2) inner product similarity  with $d=2$; (3) node random effects with $d=3$; (4) node random effects with Euclidean similarity  with $d=3$; (5) node random effects with inner product similarity  with $d=3$. Then, we chose the model which had the most appropriate randomized quantile residuals (by visual inspection). The residuals for each case can be found in Section 6 of the supplementary material. The chosen model had canonical log link and inner product similarity. 
    %and latent variables following a spherical bivariate normal distribution $\mathbf{Z}_i\sim\mathcal{N}_2(\mathbf{0}_2, \sigma_Z^2I_{2\times2})$. 
    The mean modeling equation was given by
%%%%%
\begin{align*}
 &\mathbb{E}[Y_{ij}| \mathbf{X}_{ij}, \mathbf{Z}_i, \mathbf{Z}_j] \\
& \quad =\exp(\beta_0 + \beta_1\mbox{G}_{ij} + \beta_2\mbox{T}_{ij} + \beta_3\mbox{D}_{ij} + \mathbf{Z}_i^\intercal\mathbf{Z}_j).
\end{align*}

\begin{table*}[t]
\centering
  \caption{%\textit{hlikeglsm} 
  $H$-likelihood estimates, standard errors, and confidence intervals for the tree species network.}
  \label{tab: comparison_of_results_vacher}
%\centering
    \begin{tabular}{| *{4}{c|} }
        \hline
       &   Estimate  &   Sd  &   $95\%$ CI\\
        \hline
    (Intercept)   &   2.833  &   0.116  &   (2.606 , 3.061)\\
    Genetic Distance   &   2.4e-06    &    3.63e-06   &    (--4.71e-06 ,  9.52e-06) \\
    Taxonomic Distance   &   -1.468   &   0.121    &   (-1.704 , -1.232)  \\
    Geographical Distance   &  -0.436     &   0.017    &   (-0.468 , -0.403)    \\    
    $\hat{\sigma}_Z$   &    0.651   &   -    &   -  \\        
        \hline
    \end{tabular}
\end{table*}

    Table~\ref{tab: comparison_of_results_vacher} shows the results for the estimated effects of  log-genetic distance, taxonomic distance, and geographical distance. The significant negative effect of taxonomic and geographical distances is consistent with previous findings in the literature \citep{krasnov2004relationships, brandle2006composition, stephens2019parasite} on parasite sharing in trees and other host types such as mammals. The non-significant effect for the log-genetic distance, however, is not consistent with previous findings and with theory. The estimated latent positions are used as layout in Figure~\ref{fig: vacher_network_data}.

\begin{figure}[t]
    \centering
    \includegraphics[width=0.9\linewidth]{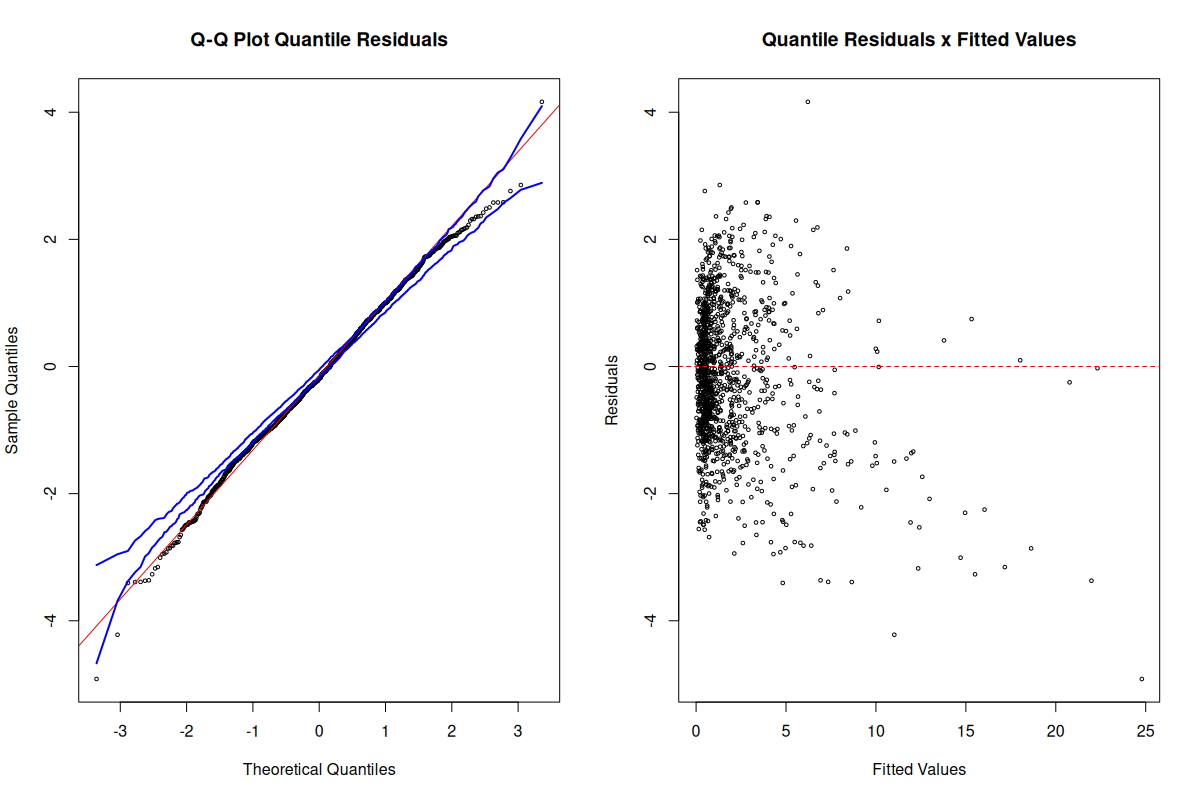}
    \caption{Residuals diagnostics for the selected GLSM in the tree-fungus dataset. First panel shows a QQ-plot for the standardized residuals; the red line shows the theoretical line, while the blue lines show the Monte Carlo 95\% confidence bands ($200$ bootstrap samples). %First panel shows the QQ-residuals. 
    Second panel shows the QQ-residuals plotted against the fitted values $\mathbf{\hat{Y}}$.}
    \label{fig: vacher_diagnostics}
\end{figure}

    Figure~\ref{fig: vacher_diagnostics} shows the diagnostic panel for the model. The QQ-residuals on the first panel show that some of the residuals on lower quantiles fall off the Monte Carlo band (obtained from parametric bootstrap with 200 samples), but overall they do not indicate that the model hypothesis are strongly violated.  
    %as the misspecified models discussed in Figure~\ref{fig:model_diagnostics_four_examples}. 
    The second panel shows the QQ-residuals plotted against the fitted values $\hat{\mathbf{Y}}$. We observe a few larger negative residuals for large fitted values, possibly indicating an overestimation for higher values, but overall the plot displays a good quantile residuals vs fitted values, indicating no strong violation.

\section{Conclusion}\label{sec13}

We have presented an $h$-likelihood inferential framework for a generalized family of the Latent Space Model. We have proved the exact behavior of the maximum $h$-likelihood estimator for a specific member of the family where the expressions for the estimators are explicit, namely the normal model, and we conjecture that the $h$-likelihood estimators might be asymptotically normally distributed, with limiting variance equal to the inverse of the $h$-information matrix, also  for other members in the family under equivalent assumptions, a result seemingly supported by the simulation study.

Along with the theoretical analysis, we provided an efficient way to compute the $h$-information when using the Euclidean-similarity, discussed how randomized quantile residuals are useful for model diagnostics in our case, and provided a theoretical analysis of a sparse and interpretable LSM when the logistic link is used, giving an exact order of the density while preserving the log-odds ratio interpretation. 

Our method was implemented in an R package that allows fitting, diagnosing, and summarizing the proposed models. The software was compared to Latentnet, the reference for fitting LSMs, and our results showed that the $h$-likelihood estimators had better coverage than the Latentnet credibility intervals. Moreover, we showed how our method can be applied to networks with different types of distributions for the edge response variable, where our analysis overall agreed with previous literature discussions.

The work also raises questions for the future. The proofs of Theorems~\ref{thm: GLSM_asymp_dist_normal_normal},\ref{thm:MHLE_consistency} and Corollary~\ref{cor:z_AN} are very specific to the random-intercept mixed model analog for networks. More general assumptions and proof strategies are required to possibly prove the result for a larger part of the model family.

It is also important to incorporate sparsity in models which are not necessarily binary. Several networks with counting or continuous edge response variables are also sparse, and an adaptation of the family to naturally incorporate that structure is required. 

Another challenging task is to propose more efficient ways to perform inference for the $h$-likelihood. The proposed methodology is $O(n^2)$ in time and space complexity since the $h$-likelihood iterates through all edges, which is cumbersome for large graphs.

\section*{Supplementary information} 
The package source code is available at \url{https://github.com/Lucas-Prates/hlikeglsm}.

A supplementary material is available containing the proofs of the theorems stated in the text, along with complementary simulation studies, the analysis of a weighted trade dataset and real data model diagnostics.

\section*{Acknowledgements}

Lucas Prates was supported with a scholarship from the Coordination for the Improvement of Higher Education Personnel (CAPES) and the National Council for Scientific and Technological Development (CNPq) from Brazil. He was hosted both by FAPESP's Research, Innovation and Dissemination Center for Neuromathematics (RIDC NeuroMat, grant 2013/07699-0) and by the Laboratoire de Probabilités, Statistique et Modélisation (LPSM, UMR, 8001). FL is partially supported by a CNPq’s research fellowship, grant 305688/2025-1. The research activities were partially financed by the FAPESP projects 2023/13453-5 and 2025/27064-6, CNPq projects 441884/2023-7 and 408590/2024-6, and the CAPES-MathAmsud agreement 88887.179478.

% \section*{Declarations}
% {\color{red} Check if we need to make declarations}
% Some journals require declarations to be submitted in a standardized format. Please check the Instructions for Authors of the journal to which you are submitting to see if you need to complete this section. If yes, your manuscript must contain the following sections under the heading `Declarations':

% \begin{itemize}
% \item Conflict of interest/Competing interests (check journal-specific guidelines for which heading to use)
% \item Ethics approval and consent to participate
% \item Consent for publication
% \item Materials availability
% \end{itemize}

% \noindent
% If any of the sections are not relevant to your manuscript, please include the heading and write `Not applicable' for that section. 

% \bigskip

% Springer journals and proceedings: \url{https://www.springer.com/gp/editorial-policies}

% Nature Portfolio journals: \url{https://www.nature.com/nature-research/editorial-policies}

% \textit{Scientific Reports}: \url{https://www.nature.com/srep/journal-policies/editorial-policies}

% BMC journals: \url{https://www.biomedcentral.com/getpublished/editorial-policies}
% \end{flushleft}

%% BibTeX users please use one of
\bibliographystyle{spbasic}      % basic style, author-year citations

\bibliography{hlike_GLSM}% common bib file

\end{document}

\maketitle

\section{Asymptotic distribution proofs}
\label{app: asymp_and_consistency_proof}
We focus on the proofs of Theorem 1 and Theorem 2. We first introduce a vectorization notation that greatly simplify the proofs and writing of the results.
    
\subsection{Strict half vectorization notation and properties}

    Let $\mathbf{A}=(a_{ij})_{ i,j\in [n]}$ be a $n\times n$ symmetric  matrix
%
% \begin{equation*}
%     \mathbf{A} = \begin{bmatrix}
%         a_{11}  &\ldots &a_{1n}\\
%         \vdots &\quad &\vdots\\
%         a_{n1}  &\ldots &a_{nn}\\
%     \end{bmatrix}.
% \end{equation*}
%
We define the strict half vectorization of $\mathbf{A}$ as the ${\binom{n}{2}}\times1$ vector that stacks the elements to the right  of the main diagonal sequentially
\begin{equation*}
    \mathbf{A}^v := \begin{pmatrix}
        a_{12}\\
        \vdots\\
        a_{1n}\\
        a_{23}\\        
        \vdots\\
        a_{2n}\\
        \vdots\\
        a_{(n-1)n}     
    \end{pmatrix}.
\end{equation*}
    We then extend this notation to three dimensional tensors. Let $\mathbf{T}$ be a $n\times n \times p$ tensor
\begin{equation*}
    \mathbf{T} = \begin{bmatrix}
        \mathbf{t}_{11}  &\ldots &\mathbf{t}_{1n}\\
        \vdots &\quad &\vdots\\
        \mathbf{t}_{n1}  &\ldots &\mathbf{t}_{nn}
    \end{bmatrix},
\end{equation*}
    where $\mathbf{t}_{ij}\in \mathbb{R}^{p}$ and $\mathbf{t}_{ij} = \mathbf{t}_{ji},\forall i,j\in [n]$. With a slight abuse of notation, we define the strict half vectorization of $\mathbf{T}$ as the ${\binom{n}{2}}\times p$ matrix
\begin{equation*}
    \mathbf{T}^v = \begin{pmatrix}
        \mathbf{t}_{12}^\intercal \\
        \vdots\\
        \mathbf{t}_{1n}^\intercal \\
        \mathbf{t}_{23}^\intercal \\        
        \vdots\\
        \mathbf{t}_{2n}^\intercal \\
        \vdots\\
        \mathbf{t}_{(n-1)n}^\intercal        
    \end{pmatrix}.
\end{equation*}
    The bijection $\psi: \{(i,j)\in [n]^2: 1\leq i < j\leq n\}\longrightarrow [{\binom{n}{2}}]$ defined as 
    
\begin{equation*}
    \psi(i, j) = {\binom{n}{2}} - {\binom{n-i+1}{2}} + j-i
\end{equation*}
    maps each pair of indices $(i,j)$ to the corresponding row index $\psi(i,j)$ where the vectorization %$\tilde{v}$ 
    places the element with  position $(i,j)$ on the original matrix (tensor). A matrix that plays a key role in the proofs is $\Psi$ defined as
\begin{equation}
    \Psi_{ri} = \mathbbm{1}\{\exists j\in [n] \mbox{ such that } \psi(i,j) = r \mbox{ or } \psi(j, i) = r\},
\label{eq:matrix_psi}
\end{equation}
%%%%%%
    where $r\in \left[{\binom{n}{2}}\right]$, $i\in [n]$, and $\mathbbm{1}$ is the set indicator function. If we write $\Psi = [\Psi_1, \ldots, \Psi_n]$, then $\Psi_i$ is understood as a ${\binom{n}{2}}$ column vector whose $r$-th entry is an indicator of whether node $i$ is part of the pair that composes the $r$-th line. The next lemma gives some properties of this matrix.

\begin{proposition}
\label{prop: vectorization_basic_properties}
    Let $\Psi$ be the matrix defined in Equation~\eqref{eq:matrix_psi} and $\mathbf{1}_{{r}\times {s}}$ be a $r\times s$ matrix of ones and $I_{n\times n}$ be the identity matrix of dimension $n$. Then
\begin{enumerate}
    \item[(I)] $\forall\, m\in \mathbb{N}$, we have $\Psi\mathbf{1}_{{n}\times m} = 2 \cdot\mathbf{1}_{{\binom{n}{2}}\times m}$ and $\mathbf{1}_{m\times {\binom{n}{2}}} \Psi = (n-1)\cdot \mathbf{1}_{m\times n}$;
    
    \item[(II)] $\Psi\mathbf{1}_{{n}\times {n}}\Psi^\intercal  = 4\cdot\mathbf{1}_{{\binom{n}{2}}\times {\binom{n}{2}}}$;    
    \item[(III)] $\Psi^\intercal  \Psi = (n-2)I_{n\times n} + \mathbf{1}_{n\times n}$;  
    
    \item[(IV)] $\Psi\Psi^\intercal  \mathbf{1}_{{\binom{n}{2}}\times {\binom{n}{2}}} = 2(n-1)\cdot \mathbf{1}_{{\binom{n}{2}}\times {\binom{n}{2}}}$.    
\end{enumerate}
\end{proposition}

\begin{proof}

(I) By definition of $\Psi$, each row has exactly two elements with value $1$, the indices from the pair that map to that row number, and all others are zeroes. Therefore
\begin{equation*}
    \Psi\mathbf{1}_{{n}\times m} = 2 \cdot\mathbf{1}_{{\binom{n}{2}}\times m}.
\end{equation*}
    Similarly, each column has exactly $n-1$ entries valued $1$ and all others are zeroes, so that 

\begin{equation*}
    \mathbf{1}_{m\times {\binom{n}{2}}} \Psi = (n-1)\cdot \mathbf{1}_{m\times n}.
\end{equation*}

    (II) From the first equation in (I), we have
\begin{align*}
    \Psi\mathbf{1}_{{n}\times {n}}\Psi^\intercal  
    &= \left(2\cdot \mathbf{1}_{{\binom{n}{2}}\times n}\right)\Psi^\intercal \\
    &= 2 \left(\Psi\mathbf{1}_{n\times{\binom{n}{2}}}\right)^\intercal \\
    &= 2 \left(2\cdot\mathbf{1}_{{\binom{n}{2}}\times{\binom{n}{2}}}\right)^\intercal \\
    &= 4\cdot\mathbf{1}_{{\binom{n}{2}}\times{\binom{n}{2}}}.
\end{align*}
%%%%

    (III) Note $(\Psi^\intercal \Psi)_{ij} = \Psi_i^\intercal \Psi_j$. This inner product counts how many pairs are shared by nodes $i$ and $j$. If $i = j$, then there are a total of $n-1$ pairs since every node appears $n-1$ times. On the other hand, if $i < j$, then they share only $1$ pair which is $(i, j)$. The same holds if $i > j$. Hence
\begin{equation*}
    \Psi^\intercal  \Psi = (n-2)I_{n\times n} + \mathbf{1}_{n\times n}.
\end{equation*}  

    (IV) From both equations in (I), we have
\begin{align*}
    \Psi\Psi^\intercal  \mathbf{1}_{{\binom{n}{2}}\times {\binom{n}{2}}} 
    &= \Psi \left(\mathbf{1}_{{\binom{n}{2}}\times {\binom{n}{2}}}\Psi\right)^\intercal  \\
    &=\Psi \left((n-1)\cdot\mathbf{1}_{{\binom{n}{2}}\times n}\right)^\intercal \\
    &= (n-1)\cdot \Psi \mathbf{1}_{n \times {\binom{n}{2}}}\\    
    &= 2(n-1)\cdot \mathbf{1}_{{\binom{n}{2}}\times {\binom{n}{2}}}.
\end{align*}
\end{proof}
Another relevant property is the existence and formula for the inversion of matrices that are a combination of the identity, the constant matrix of ones, and $\Psi^\intercal \Psi$.
\begin{proposition}
\label{prop: inverse}
    Let $\kappa_1, \kappa_2, \kappa_3\in \mathbb{R}$ be constants and consider a ${\binom{n}{2}}\times {\binom{n}{2}}$ matrix defined as
\begin{equation*}
    \mathbf{V} = \kappa_1 I_{{\binom{n}{2}}\times {\binom{n}{2}}} + \kappa_2 \mathbf{1}_{{\binom{n}{2}}\times {\binom{n}{2}}} + \kappa_3 \Psi \Psi^\intercal. 
\end{equation*}
    If $\kappa_1 \neq 0$, if $\kappa_1 + {\binom{n}{2}}\kappa_2 + 2(n-1)\kappa_3 \neq 0$, and $\kappa_1 + \kappa_3(n-2)\neq0$, then $\mathbf{V}$ is invertible satisfying
\begin{equation*}
    \mathbf{V}^{-1} = \kappa_1' I_{{\binom{n}{2}}\times {\binom{n}{2}}} + \kappa_2'\mathbf{1}_{{\binom{n}{2}}\times {\binom{n}{2}}} + \kappa_3' \Psi \Psi^\intercal,
\end{equation*}
    where
\begin{align}
\label{eq: solution_inversion}
    &\kappa_1' = \frac{1}{\kappa_1} \nonumber\\
    &\kappa_2' = -\frac{1}{\kappa_1} \left( \frac{\kappa_2 - \frac{1}{\kappa_1}\cdot \frac{\kappa_3}{(\kappa_1+\kappa_3(n-2))}\left(4\kappa_3 + 2(n-1)\kappa_2\right)}{\kappa_1 + {\binom{n}{2}}\kappa_2 + 2(n-1)\kappa_3}\right)\\
    &\kappa_3' = -\frac{1}{\kappa_1}\cdot \frac{\kappa_3}{(\kappa_1+\kappa_3(n-2))}.  \nonumber
\end{align}
\end{proposition}
\begin{proof}
    Define
\begin{equation*}
    U = \kappa_1' I_{{\binom{n}{2}}\times {\binom{n}{2}}} + \kappa_2'\mathbf{1}_{{\binom{n}{2}}\times {\binom{n}{2}}} + \kappa_3' \Psi \Psi^\intercal.
\end{equation*}
    Let us prove that there exists $\kappa_1', \kappa_2', \kappa_3'\in \mathbb{R}$ such that $VU = I_{{\binom{n}{2}}\times {\binom{n}{2}}}$. First, from direct calculations and Proposition~\ref{prop: vectorization_basic_properties}, the following holds
\begin{align*}
    &\mathbf{1}_{{\binom{n}{2}}\times {\binom{n}{2}}}\mathbf{1}_{{\binom{n}{2}}\times {\binom{n}{2}}} = {\binom{n}{2}} \mathbf{1}_{{\binom{n}{2}}\times {\binom{n}{2}}}\\
    &\mathbf{1}_{{\binom{n}{2}}\times {\binom{n}{2}}}\Psi\Psi^\intercal  = \Psi\Psi^\intercal  \mathbf{1}_{{\binom{n}{2}}\times {\binom{n}{2}}} = 2(n-1)\cdot \mathbf{1}_{{\binom{n}{2}}\times {\binom{n}{2}}}\\
    &\Psi\Psi^\intercal \Psi\Psi^\intercal  = \Psi\left[(n-2)I_{n\times n} + \mathbf{1}_{n\times n}\right]\Psi^\intercal  = (n-2)\Psi\Psi^\intercal  + 4\cdot \mathbf{1}_{{\binom{n}{2}}\times {\binom{n}{2}}}.
\end{align*}
    Hence, taking the product and grouping the terms, we have
\begin{align*}
    VU = &\left(\kappa_1\kappa_1'\right)I_{{\binom{n}{2}}\times {\binom{n}{2}}}\\ 
    & + \left(\kappa_1\kappa_2' + \kappa_1'\kappa_2 + {\binom{n}{2}}\kappa_2\kappa_2' + 2(n-1)(\kappa_2'\kappa_3 + \kappa_2\kappa_3') + 4\kappa_3\kappa_3'\right)\mathbf{1}_{{\binom{n}{2}}\times {\binom{n}{2}}}\\ 
    & + \left(\kappa_1\kappa_3'+\kappa_1'\kappa_3 + (n-2)\kappa_3\kappa_3'\right)\Psi\Psi^\intercal .
\end{align*}
    Equating $VU = I_{{\binom{n}{2}}\times {\binom{n}{2}}}$, we get three algebraic equations for $\kappa_1',\kappa_2',\kappa_3'$ in terms of $\kappa_1,\kappa_2,\kappa_3$ and $n$,
\begin{align*}
    &\kappa_1\kappa_1' = 1,\\
    &\kappa_1\kappa_2' + \kappa_1'\kappa_2 + {\binom{n}{2}}\kappa_2\kappa_2' + 2(n-1)(\kappa_2'\kappa_3 + \kappa_2\kappa_3') + 4\kappa_3\kappa_3'=0 ,\\
    &\kappa_1\kappa_3'+\kappa_1'\kappa_3 + (n-2)\kappa_3\kappa_3'=0.
\end{align*}
    Assuming $\kappa_1 \neq 0$, $\kappa_1 + {\binom{n}{2}}\kappa_2 + 2(n-1)\kappa_3 \neq 0$, and $\kappa_1 + \kappa_3(n-2)\neq0$, these equations have a unique solution given by Equations~\eqref{eq: solution_inversion}.

\end{proof}

    Finally, the following proposition greatly aids in the vectorization of some expressions.

\begin{proposition}
    \label{prop: vectorization_data_properties}
    
    Let $\Psi$ be the matrix defined in Equation~\eqref{eq:matrix_psi}, $\mathbf{v}$ be a vector in $\mathbb{R}^n$, and $\mathbf{A}^v, \mathbf{T}^v$ be the vectorizations of a $n\times n$ symmetric matrix $\mathbf{A}$ and a $n\times n\times p$ tensor $\mathbf{T} = (\mathbf{t}_{ij})_{i,j\in [n]}$ such that $\mathbf{t}_{ij} = \mathbf{t}_{ji}, \mathbf{t}_{ij}\in \mathbb{R}^p,  \forall i,j\in [n]$, respectively. Then

    \begin{enumerate}
    \item[(I)] $(\mathbf{A}^v)^\intercal \Psi_i  = \overset{n}{\underset{\substack{j=1\\j\neq i}}{\sum}} a_{ij}$;
    \item[(II)] $(\mathbf{T}^v)^\intercal \Psi_i  = \overset{n}{\underset{\substack{j=1\\j\neq i}}{\sum}} \mathbf{t}_{ij}$;    
    \item[(II)] If $r\in [{\binom{n}{2}}]$ and $1\leq i < j \leq n$ are such that $\psi(i, j) = r$, then $(\Psi \mathbf{v})_{r} = v_i+v_j$.
    \end{enumerate}
    
\end{proposition}

\begin{proof}
    (I)    From the definition of $\Psi$, we get
\begin{align*}
    (\mathbf{A}^v)^\intercal \Psi_i  
    &= \sum_{r=1}^{\binom{n}{2}} a^v_{r} \mathbbm{1}_{\{\exists j\in [n] \mbox{ such that } \psi(i,j) = r \mbox{ or } \psi(j, i) = r\}} \\ 
    &= \sum_{1\leq k < j \leq n} a_{kj} \mathbbm{1}_{\{k,j\}}(i) \\     
    &= \sum_{\substack{j=1\\j\neq i}}^n a_{ij}.
\end{align*}

    (II) The proof is almost identical to that of (I) only replacing the scalars $a_{kj}$ by the vectors $\mathbf{t}_{kj}$.

    (III) We have
\begin{align*}
    (\Psi \mathbf{v})_{r} 
    &= \sum_{i'=1}^n\mathbbm{1}_{\{\exists j'\in [n] \mbox{ such that } \psi(i', j') = r \mbox{ or } \psi(j', i') = r\}}v_{i'}\\
    &= \sum_{i'=1}^n \mathbbm{1}_{\{i,j\}}(i') v_{i'} \\
    &= v_i + v_j.
\end{align*}
\end{proof}

\subsection{Proof of the main theorem}

    We prove Theorem 1 from the main document through a series of lemmas. We define the following quantities to simplify expressions
%%%%
\begin{align*}
    \bar{y}_{j\cdot} &= \frac{1}{n-1} \sum_{\substack{i=1\\i\neq j}}^n y_{ij};
    &\bar{y}_{\cdot\cdot} = \frac{1}{{\binom{n}{2}}} \sum_{\substack{1\leq i < j \leq n}}^n y_{ij};\\
    \bar{\mathbf{x}}_{j\cdot} &= \frac{1}{n-1} \sum_{\substack{i=1\\i\neq j}}^n \mathbf{x}_{ij}; 
    &\bar{\mathbf{x}}_{\cdot\cdot} = \frac{1}{{\binom{n}{2}}} \sum_{\substack{1\leq i < j \leq n}} \mathbf{x}_{ij}.
\end{align*}
    We begin by obtaining the expression of the MHLE for the latent variables.

\begin{lemma}
\label{lemma: z_eq_proof}
    Under the hypotheses of Theorem 1, %~\ref{thm: GLSM_asymp_dist_normal_normal_extended}, 
    the $h$-likelihood estimator for $z_s$, for $s \in [n]$, is
\begin{equation*}
    \hat{z}_s = (n-1)\tau_n^{-1}(\bar{y}_{s\cdot} - \mathbf{\bar{x}}_{s\cdot}^\intercal \hat{\beta}) - 2{\binom{n}{2}}\tau_n^{-1}\left(\tau_n + n\right)^{-1}(\bar{y}_{\cdot\cdot} - {\bar{\mathbf{x}}_{\cdot\cdot}}^\intercal \hat{\beta}).
\end{equation*}
    Moreover, the estimator $\hat{\mathbf{z}}_H = (\hat{z}_1, \ldots, \hat{z}_n)$ can be written as
\begin{equation*}
    \hat{\mathbf{z}}_H = \left(\tau_n^{-1}I_{n\times n}-\tau_n^{-1}(\tau_n+n)^{-1}\mathbf{1}_{n\times n}\right)\Psi^\intercal (\mathbf{Y}^v - \mathbf{x}^v\hat{\beta}_H).
\end{equation*}
\end{lemma}

\begin{proof}

    The MHLEs $\hat{\beta}_H$ and $\hat{\mathbf{z}}_H$ are the solution to the $h$-score equations
\begin{align*}
    &\frac{\partial}{\partial \beta}h(\beta, \mathbf{z}; \mathbf{Y},\mathbf{x})\Bigg|_{\beta = \hat{\beta}_H, \mathbf{z} = \hat{\mathbf{z}}_H} = \mathbf{0}_{p+1}, \\
    &\frac{\partial}{\partial \mathbf{z}}h(\beta, \mathbf{z}; \mathbf{Y},\mathbf{x})\Bigg|_{\beta = \hat{\beta}_H,\mathbf{z} = \hat{\mathbf{z}}_H} = \mathbf{0}_{n}.
\end{align*}
    Up to a constant term $c$ that does not depend on $\beta$ and $\mathbf{z}$, the $h$-likelihood is given by
\begin{equation*}
    h(\beta, \mathbf{z}; \mathbf{Y},\mathbf{x}) = -\frac{1}{2\sigma_{\epsilon}^2}\left[\sum_{1\leq i < j \leq n} (y_{ij} - \mathbf{x}_{ij}^\intercal \beta-z_i-z_j)^2\right] - \frac{1}{2\sigma_Z^2} \sum_{i=1}^n z_i^2 +c.
\end{equation*}
    Differentiating at $z_s$, for $s \in [n]$, gives us
\begin{equation*}
    \frac{d}{dz_s} h(\beta, \mathbf{z}; \mathbf{Y},\mathbf{x}) = \frac{1}{\sigma_{\epsilon}^2}\left[\sum_{\substack{j=1\\j\neq s}}^n (y_{sj} - \mathbf{x}_{sj}^\intercal \beta-z_s-z_j)\right] - \frac{1}{\sigma_Z^2} z_s.
\end{equation*}
    Equating to zero for all $s\in [n]$ and after some algebraic manipulations, we get
\begin{equation}
    \left(\frac{n-2}{\sigma_{\epsilon}^2}+\frac{1}{\sigma_Z^2}\right)\hat{z}_s = \frac{1}{\sigma_{\epsilon}^2}\left[\sum_{\substack{j=1\\j\neq s}}^n (y_{sj} - \mathbf{x}_{sj}^\intercal \hat{\beta}_H)\right] - \frac{1}{\sigma_{\epsilon}^2}\sum_{\substack{j=1}}^n \hat{z}_j.
    \label{eq: temp_equation_z_s}
\end{equation}
    Let $M = \sum_{i=1}^n \hat{z}_i$ and take $\tau_n=(n-2) + \frac{\sigma_{\epsilon}^2}{\sigma_{Z}^2}$. Summing over $s\in [n]$
\begin{equation*}
    \tau_n M = \left[\sum_{i=1}^n\sum_{\substack{j=1\\j\neq i}}^n (y_{ij} - \mathbf{x}_{ij}^\intercal \hat{\beta}_H)\right] - nM,
\end{equation*}
    which gives 
\[
    M 
    = 2\left(\tau_n + n\right)^{-1} \left[\sum_{1\leq i < j \leq n} (y_{ij} - \mathbf{x}_{ij}^\intercal \hat{\beta}_H)\right]= 2{\binom{n}{2}}\left(\tau_n + n\right)^{-1}(\bar{y}_{\cdot\cdot} - {\bar{\mathbf{x}}_{\cdot\cdot}}^\intercal \hat{\beta}_H).
\]
    Substituting the value of $M$ back in Equation~\eqref{eq: temp_equation_z_s} and isolating $\hat{z}_s$, we obtain
\begin{equation*}
    \hat{z}_s = (n-1)\tau_n^{-1}(\bar{y}_{s\cdot} - \mathbf{\bar{x}}_{s\cdot}^\intercal \hat{\beta}_H) - 2{\binom{n}{2}}\tau_n^{-1}\left(\tau_n + n\right)^{-1}(\bar{y}_{\cdot\cdot} - {\bar{\mathbf{x}}_{\cdot\cdot}}^\intercal \hat{\beta}_H).
\end{equation*}
    To obtain the vector expression for $\hat{\mathbf{z}}_H$, first observe that, 
\begin{equation}
    \hat{\mathbf{z}}_H = \tau_n^{-1} (n-1)[(\bar{y}_{1\cdot}, \ldots, \bar{y}_{n\cdot})^\intercal   - (\bar{\mathbf{x}}_{1\cdot}, \ldots, \bar{\mathbf{x}}_{n\cdot})^\intercal  \hat{\beta}_H] - \tau_n^{-1}(\tau_n+n)^{-1}2{\binom{n}{2}} (\bar{y}_{\cdot\cdot}  - \bar{\mathbf{x}}_{\cdot\cdot}^\intercal  \hat{\beta}_H)\mathbf{1}_{n\times1}.
    \label{eq: z_supporting_vectorial_equation}
\end{equation}
    By Proposition~\ref{prop: vectorization_data_properties}, we have
\begin{align*}
%\begin{equation*}
%   \begin{split}
    (n-1)\bar{y}_{s\cdot} &= \sum_{\substack{j=1\\j\neq s}}^n y_{sj} = \Psi^\intercal _s \mathbf{Y}^v ; 
    \qquad &(n-1)\bar{\mathbf{x}}_{s\cdot} = \sum_{\substack{j=1\\j\neq s}}^n \mathbf{x}_{sj} = \Psi^\intercal _s \mathbf{x}^v ; \\
    2{\binom{n}{2}}\bar{y}_{\cdot\cdot} &= \sum_{j=1}^n \bar{y}_{j\cdot} = \mathbf{1}_{1\times n}\Psi^\intercal _s \mathbf{Y}^v ; 
    \qquad &2{\binom{n}{2}}\bar{\mathbf{x}}_{\cdot\cdot} = \sum_{\substack{j=1}}^n \mathbf{x}_{j\cdot} = \mathbf{1}_{1\times n}\Psi^\intercal _s \mathbf{x}^v ;
%   \end{split} 
%\end{equation*}
\end{align*}
%%%%%%
    so that
\begin{align*}
    &(n-1)(\bar{y}_{1\cdot}, \ldots, \bar{y}_{n\cdot})^\intercal  = \Psi^\intercal  \mathbf{Y}^v\\
    &(n-1)(\bar{\mathbf{x}}_{1\cdot}, \ldots, \bar{\mathbf{x}}_{n\cdot})^\intercal  = \Psi^\intercal  \mathbf{x}^v.
\end{align*}
    Replacing the expressions in Equation~\eqref{eq: z_supporting_vectorial_equation} and observing that $\mathbf{1}_{n\times1}\mathbf{1}_{1\times n} = \mathbf{1}_{n\times n}$, we have
\begin{equation*}
    \hat{\mathbf{z}}_H = \left(\tau_n^{-1}I_{n\times n}-\tau_n^{-1}(\tau_n+n)^{-1}\mathbf{1}_{n\times n}\right)\Psi^\intercal (\mathbf{Y}^v - \mathbf{x}^v\hat{\beta}_H),
\end{equation*}
    which proves the result.

\end{proof}

Now we obtain the expression for $\hat{\beta}_H$.

\begin{lemma}
\label{lemma: beta_expression_mhle}

     Under the hypotheses of Theorem 1, %~\ref{thm: GLSM_asymp_dist_normal_normal_extended}, 
     the $h$-likelihood estimator for $\beta$ is

\begin{equation*}
    \hat{\beta}_H = [(\mathbf{x}^v)^\intercal  \mathbf{W}\mathbf{x}^v]^{-1}(\mathbf{x}^v)^\intercal \mathbf{W}\mathbf{Y}^v.
\end{equation*}

\end{lemma}

\begin{proof}
    The derivative of the $h$-likelihood with respect to $\beta$ is
\begin{equation*}
    \frac{\partial}{\partial\beta}h(\beta, \mathbf{z}; \mathbf{Y},\mathbf{x}) = \frac{1}{\sigma_{\epsilon}^2}\left[\sum_{1\leq i < j \leq n} \mathbf{x}_{ij}(y_{ij} - \mathbf{x}_{ij}^\intercal \beta-z_i-z_j)\right].
\end{equation*}
    From property (II) of Proposition~\ref{prop: vectorization_data_properties}, we have that
\begin{equation*}
    (z_i+z_j)_{1\leq i < j \leq n} = \Psi \mathbf{z},
\end{equation*}
    so that the $h$-score for $\beta$ can be written as
\begin{equation*}
    \frac{\partial}{\partial\beta}h(\beta, \mathbf{z}; \mathbf{Y},\mathbf{x}) = \frac{1}{\sigma_{\epsilon}^2}(\mathbf{x}^v)^\intercal \left(\mathbf{Y}^v - \mathbf{x}^v\beta - \Psi\mathbf{z}\right).
\end{equation*}
    The $h$-score equation is then

\begin{equation*}
    \frac{1}{\sigma_{\epsilon}^2}(\mathbf{x}^v)^\intercal \left(\mathbf{Y}^v - \mathbf{x}^v\hat{\beta}_H - \Psi\hat{\mathbf{z}}_H\right) = \mathbf{0}_{p+1}.
\end{equation*}
    Using the expression of $\hat{\mathbf{z}}_H$ from  Lemma~\ref{lemma: z_eq_proof} and property (II) of Proposition~\ref{prop: vectorization_basic_properties}, we have
\begin{align*}
    \mathbf{0}_{p+1} 
    &= (\mathbf{x}^v)^\intercal \left(\mathbf{Y}^v - \mathbf{x}^v\hat{\beta}_H - \Psi\hat{\mathbf{z}}_H\right)\\
    &= (\mathbf{x}^v)^\intercal \left(\mathbf{Y}^v - \mathbf{x}^v\hat{\beta}_H - \Psi\left(\tau_n^{-1}I_{n\times n}-\tau_n^{-1}(\tau+n)^{-1}\mathbf{1}_{n\times n}\right)\Psi^\intercal \left(\mathbf{Y}^v - \mathbf{x}^v\hat{\beta}_H\right)\right)\\
    &= (\mathbf{x}^v)^\intercal \left(\mathbf{Y}^v - \mathbf{x}^v\hat{\beta}_H - \left(\tau_n^{-1}\Psi\Psi^\intercal -4\tau_n^{-1}(\tau+n)^{-1}\mathbf{1}_{{\binom{n}{2}} \times {\binom{n}{2}}}\right)\left(\mathbf{Y}^v - \mathbf{x}^v\hat{\beta}_H\right)\right)\\
    &= (\mathbf{x}^v)^\intercal \mathbf{W}\mathbf{Y}^v-(\mathbf{x}^v)^\intercal \mathbf{W}\mathbf{x}^v\hat{\beta}_H,
\end{align*}
%%%%
    where
\begin{equation*}
    \mathbf{W} = I_{{\binom{n}{2}} \times {\binom{n}{2}}} + 4\tau_{n}^{-1}(\tau_{n} + n)^{-1}\cdot\mathbf{1}_{{\binom{n}{2}} \times {\binom{n}{2}}} - \tau_n^{-1}\Psi\Psi^\intercal.
\end{equation*}
%
% \begin{equation*}
%     \mathbf{W} = I_{{\binom{n}{2}} \times {\binom{n}{2}}} + 4\tau_{n}^{-1}(\tau_{n} + n)^{-1}\cdot\mathbf{1}_{{\binom{n}{2}} \times {\binom{n}{2}}} - \tau_n^{-1}\Psi\Psi^\intercal .
% \end{equation*}
%
    By Proposition~\ref{prop: inverse}, it follows that $\mathbf{W}$ is invertible. Since $\mathbf{x}^v$ is full-rank, we have that $(\mathbf{x}^v)^\intercal \mathbf{W}\mathbf{x}^v$ is also invertible. Isolating $\hat{\beta}_H$, we get
\begin{equation*}
    \hat{\beta}_H = [(\mathbf{x}^v)^\intercal  \mathbf{W}\mathbf{x}^v]^{-1}(\mathbf{x}^v)^\intercal \mathbf{W}\mathbf{Y}^v,
\end{equation*}
%%%%%
    which proves the result.
    
\end{proof}

Now we compute the exact distribution of $\hat{\beta}_H$.

\begin{lemma}
\label{lemma: beta_distribution}
     Under the hypotheses of Theorem 1, %~\ref{thm: GLSM_asymp_dist_normal_normal_extended}, 
     the MHLE for $\beta$ satisfies
\begin{equation*}
    (\hat{\beta}_H - \beta) \sim \mathcal{N}_{p+1}\left(\mathbf{0}_{p+1}, \sigma_\epsilon^2 [(\mathbf{x}^v)^\intercal  \mathbf{W}\mathbf{x}^v]^{-1}\right).
\end{equation*}

\end{lemma}

\begin{proof}
    
    Let $\mathbf{E} = (e_{ij})_{1\leq i < j \leq n}$ be i.i.d. random errors with distribution $e_{ij}\sim \mathcal{N}(0, \sigma_{\epsilon}^2)$ that are also independent from $\mathbf{Z}$. Then, the model can be written as
\begin{equation*}
    Y_{ij} = \mathbf{x}_{ij}^\intercal \beta + Z_i + Z_j + e_{ij}.
\end{equation*}
%%%%%
    By vectorizing $\mathbf{E}$ into $\mathbf{E}^v$, we can rewrite
\begin{equation*}
    \mathbf{Y}^v = \mathbf{x}^v\beta + \Psi\mathbf{Z} + \mathbf{E}^v.
\end{equation*}
    Since $\mathbf{E}^v$ are i.i.d. normal random vectors and $\mathbf{Z}$ are as well, it follows that $\mathbf{Y}^v$ also has normal distribution. Its mean is given by
\begin{align*}
    \mathbb{E}[\mathbf{Y}^v] 
    &= \mathbb{E}[\mathbf{x}^v\beta + \Psi\mathbf{Z} + \mathbf{E}^v]\\
%    &= \mathbb{E}[\mathbf{x}^v\beta] + \mathbb{E}[\Psi\mathbf{Z}] + \mathbb{E}[\mathbf{E}^v]\\
    &= \mathbf{x}^v\beta,
\end{align*}
%%%%%
    and its variance
\begin{align*}
    \mbox{Var}\left(\mathbf{Y}^v\right) 
    &= \mbox{Var}\left(\mathbf{x}^v\beta + \Psi\mathbf{Z} + \mathbf{E}^v\right)\\
    &= \mbox{Var}\left(\Psi\mathbf{Z} + \mathbf{E}^v\right)\\
    &= \mbox{Var}\left(\Psi\mathbf{Z}\right) + \mbox{Var}\left(\mathbf{E}^v\right)\\
    &= \Psi\mbox{Var}(\mathbf{Z})\Psi^\intercal + \sigma_{\epsilon}^2 I_{{\binom{n}{2}} \times {\binom{n}{2}}}\\
    &= \sigma_Z^2\Psi\Psi^\intercal + \sigma_{\epsilon}^2 I_{{\binom{n}{2}} \times {\binom{n}{2}}}.   
\end{align*}
    Since $\mathbf{x}$ is fixed, Lemma~\ref{lemma: beta_expression_mhle} shows that $\hat{\beta}_H$ is a linear transformation of $\mathbf{Y}^v$, hence $\hat{\beta}_H$ also has a normal distribution with mean
\begin{align*}
    \mathbb{E}[\hat{\beta}_H]
    &= \mathbb{E}[((\mathbf{x}^v)^\intercal  \mathbf{W}\mathbf{x}^v)^{-1}(\mathbf{x}^v)^\intercal \mathbf{W}\mathbf{Y}^v]\\
    &= ((\mathbf{x}^v)^\intercal  \mathbf{W}\mathbf{x}^v)^{-1}(\mathbf{x}^v)^\intercal \mathbf{W}\mathbb{E}[\mathbf{Y}^v]\\    
    &= ((\mathbf{x}^v)^\intercal  \mathbf{W}\mathbf{x}^v)^{-1}(\mathbf{x}^v)^\intercal \mathbf{W}\mathbf{x}^v\beta\\
    &= \beta,
\end{align*}
%%%%
    and variance
\begin{align*}
    \mbox{Var}\left(\hat{\beta}_H\right) 
    &= \mbox{Var}\left([(\mathbf{x}^v)^\intercal  \mathbf{W}\mathbf{x}^v]^{-1}(\mathbf{x}^v)^\intercal \mathbf{W}\mathbf{Y}^v\right)\\
    &=[(\mathbf{x}^v)^\intercal  \mathbf{W}\mathbf{x}^v]^{-1}(\mathbf{x}^v)^\intercal \mathbf{W} \mbox{Var}\left(\mathbf{Y}^v\right)\mathbf{W}\mathbf{x}^v [(\mathbf{x}^v)^\intercal  \mathbf{W}\mathbf{x}^v]^{-1}.
\end{align*}
    Notice that Proposition~\ref{prop: inverse} can be applied to $\mbox{Var}\left(\mathbf{Y}^v\right)$ taking $\kappa_1 = \sigma_{\epsilon}^2$, $\kappa_2 = 0$, and $\kappa_3=\sigma_Z^2$, and because the conditions $\sigma_{\epsilon}^2 + \sigma_{Z}^2(n-2) \neq 0$ and $\sigma_{\epsilon}^2 + 2\sigma_{Z}^2(n-1) \neq 0$ always hold for $n\geq2$.
    
    Substituting the terms in Equation~\eqref{eq: solution_inversion} and considering $\tau_n = (n-2) + \frac{\sigma_{\epsilon}^2}{\sigma_{Z}^2}$, we get
\begin{align*}
    \mbox{Var}\left(\mathbf{Y}^v\right)^{-1} 
    &= \frac{1}{\sigma_{\epsilon}^2} I_{{\binom{n}{2}}\times {\binom{n}{2}}} + \frac{1}{\sigma_{\epsilon}^2}\tau_n^{-1}(\tau_n+n)^{-1}1_{{\binom{n}{2}}\times {\binom{n}{2}}} - \frac{1}{\sigma_{\epsilon}^2}4\tau_n^{-1} \Psi^\intercal \Psi\\
    &= \frac{1}{\sigma_{\epsilon^2}}\mathbf{W}.
\end{align*}
    It is straightforward that $\mbox{Var}\left(\mathbf{Y}^v\right)\mathbf{W} = \sigma_{\epsilon}^2 I_{{\binom{n}{2}} \times {\binom{n}{2}}}$, so
\begin{align*}
    \mbox{Var}\left(\hat{\beta}_H\right) 
    &=[(\mathbf{x}^v)^\intercal  \mathbf{W}\mathbf{x}^v]^{-1}(\mathbf{x}^v)^\intercal \mathbf{W}\mbox{Var}\left(\mathbf{Y}^v\right)\mathbf{W}\mathbf{x}^v[(\mathbf{x}^v)^\intercal  \mathbf{W}\mathbf{x}^v]^{-1}\\
    &=\sigma_{\epsilon}^2[(\mathbf{x}^v)^\intercal  \mathbf{W}\mathbf{x}^v]^{-1}(\mathbf{x}^v)^\intercal \mathbf{W}\mathbf{x}^v[(\mathbf{x}^v)^\intercal  \mathbf{W}\mathbf{x}^v]^{-1}\\    
    &=\sigma_{\epsilon}^2[(\mathbf{x}^v)^\intercal  \mathbf{W}\mathbf{x}^v]^{-1}.       
\end{align*}
    We conclude that 
\begin{equation*}
    (\hat{\beta}_H - \beta) \sim \mathcal{N}_{p+1}\left(\mathbf{0}_{p+1}, \sigma_\epsilon^2 [(\mathbf{x}^v)^\intercal  \mathbf{W}\mathbf{x}^v]^{-1}\right),
\end{equation*}
%%%%
    which proves the result.
    
\end{proof}

Finally, the last lemma shows that the inverse of the $h$-information matches exactly the variance of $\hat{\beta}_H$.

\begin{lemma}
\label{lemma:h_information}
     Under the hypotheses of Theorem 1, %~\ref{thm: GLSM_asymp_dist_normal_normal_extended}, 
     the $h$-information is
\begin{equation*}
    \mathcal{I}(\beta) = \frac{1}{\sigma_{\epsilon}^2}
    \begin{bmatrix}
        (\mathbf{x}^v)^\intercal \mathbf{x}^v  & (\mathbf{x}^v)^\intercal \Psi\\
        \Psi^\intercal \mathbf{x}^v & B
    \end{bmatrix},
\end{equation*}
%%%%%
    where
\begin{equation*}
    B = \tau_n I_{n\times n} + \mathbf{1}_{n\times n}.
\end{equation*}
Moreover,
\begin{equation*}
    \mathcal{I}^{\beta\beta} = \sigma_\epsilon^2 ((\mathbf{x}^v)^\intercal  \mathbf{W}\mathbf{x}^v)^{-1}.
\end{equation*}
\end{lemma}

\begin{proof}

    Recall the $h$-likelihood is (up to a constant)
\begin{equation*}
    h(\beta, \mathbf{z}; \mathbf{Y},\mathbf{x}) \propto -\frac{1}{2\sigma_{\epsilon}^2}\left[\sum_{1\leq i < j \leq n} (y_{ij} - \mathbf{x}_{ij}^\intercal \beta-z_i-z_j)^2\right] - \frac{1}{2\sigma_Z^2} \sum_{i=1}^n z_i^2.
\end{equation*}
    Taking the derivative twice in $\beta$, we have
\begin{align*}
    \frac{\partial^2}%{\partial\beta\partial\beta^\intercal } 
    {\partial \beta \partial\beta^\intercal}
    h(\beta, \mathbf{z}; \mathbf{Y},\mathbf{x}) 
    &= -\frac{1}{\sigma_{\epsilon}^2}\sum_{1 \leq i < j \leq n} \mathbf{x}_{ij}\mathbf{x}_{ij}^\intercal \\
    &= -\frac{1}{\sigma_{\epsilon}^2} (\mathbf{x}^v)^\intercal  \mathbf{x}^v.
\end{align*}
    The cross-derivative of $\beta$ and $z_s$ is
\begin{align*}
    \frac{\partial^2}{\partial\beta\partial z_s^\intercal } h(\beta, \mathbf{z}; \mathbf{Y},\mathbf{x}) 
    &= -\frac{1}{\sigma_{\epsilon}^2}\sum_{\substack{j = 1\\ j\neq s}}^n \mathbf{x}_{sj}\\
    &= -\frac{1}{\sigma_{\epsilon}^2} (\mathbf{x}^v)^\intercal  \Psi_s.
\end{align*}
    Taking the derivative twice in $z_s$, we have
\begin{align*}
    \frac{\partial^2}{\partial z_s\partial z_s^\intercal } h(\beta, \mathbf{z}; \mathbf{Y},\mathbf{x}) 
    &= -\left(\frac{1}{\sigma_{\epsilon}^2}\sum_{\substack{j = 1\\ j\neq s}}^n 1\right) -\frac{1}{\sigma_Z^2}\\
    &= -\left(\frac{n-1}{\sigma_{\epsilon}^2} +\frac{1}{\sigma_Z^2}\right).
\end{align*}
    The cross-derivative of $z_s$ and $z_r$ is
\begin{align*}
    \frac{\partial^2}{\partial z_s\partial z_r^\intercal } h(\beta, \mathbf{z}; \mathbf{Y},\mathbf{x}) 
    &= -\frac{1}{\sigma_{\epsilon}^2}.
\end{align*}
    Note that none of the derivatives depend on $\mathbf{Z}$ or $\mathbf{Y}$. Hence, the $h$-information is
\begin{equation*}
    \mathcal{I}(\beta) = \frac{1}{\sigma_{\epsilon}^2}
    \begin{bmatrix}
        (\mathbf{x}^v)^\intercal \mathbf{x}^v  & (\mathbf{x}^v)^\intercal \Psi\\
        \Psi^\intercal \mathbf{x}^v & B
    \end{bmatrix}.
\end{equation*}
    To obtain the value for $\mathcal{I}^{\beta\beta}$ defined as $[\mathcal{I}(\beta)^{-1}]_{\beta\beta}$, we apply the block matrix inverse formula
\begin{equation}
\label{eq: block_inverse_eq}
    \mathcal{I}^{\beta\beta} = \sigma_{\epsilon}^2 \left((\mathbf{x}^v)^\intercal \mathbf{x}^v - (\mathbf{x}^v)^\intercal \Psi B^{-1}\Psi^\intercal \mathbf{x}^v\right)^{-1}.
\end{equation}
    The inverse of $B$ is given by
\begin{equation*}
    B^{-1} = \tau_n^{-1}I_{n\times n} - \tau_n^{-1}(\tau_n+n)^{-1}\mathbf{1}_{n\times n}.
\end{equation*}
    Substituting back in Equation~\eqref{eq: block_inverse_eq}
\begin{align*}
    \mathcal{I}^{\beta\beta} 
    &= \sigma_{\epsilon}^2 \left((\mathbf{x}^v)^\intercal \mathbf{x}^v - (\mathbf{x}^v)^\intercal \Psi B^{-1}\Psi^\intercal \mathbf{x}^v\right)^{-1}\\
    &= \sigma_{\epsilon}^2 \left((\mathbf{x}^v)^\intercal \left(I_{{\binom{n}{2}}\times {\binom{n}{2}}} - \Psi(\tau_n^{-1}I_{n\times n} - \tau_n^{-1}(\tau_n+n)^{-1}\mathbf{1}_{n\times n})\Psi^\intercal \right)\mathbf{x}^v\right)^{-1}\\
    &= \sigma_{\epsilon}^2 \left((\mathbf{x}^v)^\intercal \left(I_{{\binom{n}{2}}\times {\binom{n}{2}}} - \tau_n^{-1}\Psi\Psi^\intercal  + 4\tau_n^{-1}(\tau_n+n)^{-1}\mathbf{1}_{\binom{n}{2}\times {\binom{n}{2}}}\right)\mathbf{x}^v\right)^{-1}\\
    &=\sigma_\epsilon^2 [(\mathbf{x}^v)^\intercal  \mathbf{W}\mathbf{x}^v]^{-1},
\end{align*}
%%%%
    proving the result.

\end{proof}

    %All combined lemmas 
    Combining Lemmas~\ref{lemma: beta_distribution} and~\ref{lemma:h_information}
    proves the assertion concerning $\hat \beta_H$ in Theorem 1. %~\ref{thm: GLSM_asymp_dist_normal_normal_extended} about $\hat{\beta}_H$. 
    We now obtain the results for $\hat{\mathbf{z}}_H$. First, consider the two following matrices
\begin{align*}
    &B = \tau_nI_{n\times n} + \mathbf{1}_{n\times n}, \\
    &Q = \mathbf{x}^v[(\mathbf{x}^v)^\intercal \mathbf{W}\mathbf{x}^v]^{-1}(\mathbf{x}^v)^\intercal .
\end{align*}
    Note that $B$ was already defined in Lemma~\ref{lemma:h_information} as it is part of the $h$-information. We first prove two auxiliary results.

\begin{proposition}
\label{prop:q_b_properties}
    Matrices $B$ and $Q$ satisfy
\begin{enumerate}
    \item[(I)] $Q\mathbf{W}\mathbf{x}^{v} = \mathbf{x}^{v}$;
    \item[(II)]  $Q\mathbf{W}Q = Q$;
    \item[(III)] $\sigma_{\epsilon}^2B^{-1}\Psi^\intercal \mathbf{W}^{-1}\Psi B^{-1} = \sigma_Z^2I_{n\times n} - \sigma_{\epsilon}^2B^{-1}$.
\end{enumerate}
\end{proposition}

\begin{proof}
    Both (I) and (II) follow from straightforward computations from the definitions
\begin{align*}
    &Q\mathbf{W}\mathbf{x}^{v} = \mathbf{x}^v[(\mathbf{x}^v)^\intercal \mathbf{W}\mathbf{x}^v]^{-1}(\mathbf{x}^v)^\intercal \mathbf{W}\mathbf{x}^v=\mathbf{x}^v\\
    &Q\mathbf{W}\mathbf{x}Q = \mathbf{x}^v[(\mathbf{x}^v)^\intercal \mathbf{W}\mathbf{x}^v]^{-1}(\mathbf{x}^v)^\intercal \mathbf{W}\mathbf{x}^v[(\mathbf{x}^v)^\intercal \mathbf{W}\mathbf{x}^v]^{-1}(\mathbf{x}^v)^\intercal =Q
\end{align*}
    On the other hand, (III) requires using observations from Proposition~\ref{prop: vectorization_basic_properties} and Lemma~\ref{lemma: beta_distribution}. Recall that
\begin{equation*}
   \sigma_Z^2\Psi\Psi^\intercal  + \sigma_{\epsilon}I_{\binom{n}{2}\times \binom{n}{2}} = \mbox{Var}(\mathbf{Y}) = \sigma_{\epsilon}^2\mathbf{W}^{-1},
\end{equation*}
    so that, using the properties of $\Psi$, we have
\begin{align*}
   \sigma_{\epsilon}^2\Psi^\intercal \mathbf{W}^{-1}\Psi
   &= \Psi^\intercal \left(\sigma_Z^2\Psi\Psi^\intercal  + \sigma_{\epsilon}I_{\binom{n}{2}\times \binom{n}{2}}\right)\Psi\\
   &= \Psi^\intercal \Psi\left(\sigma_Z^2\Psi^\intercal \Psi + \sigma_\epsilon^2I_{n\times n}\right)\\
   &= \left( (n-2)I_{n\times n} + \mathbf{1}_{n\times n}\right)\sigma_Z^2B\\
   &= \left(B - \frac{\sigma_\epsilon^2}{\sigma_Z^2}I_{n\times n}\right)\sigma_Z^2B\\
   &= \sigma_Z^2B^2 - \sigma_\epsilon^2B.
\end{align*}
    Finally,
\begin{equation*}
    \sigma_{\epsilon}^2B^{-1}\Psi^\intercal \mathbf{W}^{-1}\Psi B^{-1} = B^{-1}\Psi^\intercal \left(\sigma_Z^2B^2 - \sigma_\epsilon^2B\right)\Psi B^{-1} = \sigma_Z^2I_{n\times n} - \sigma_{\epsilon}^2B^{-1}.
\end{equation*}
\end{proof}

    Next, we compute the inverse of the $h$-information term for $\mathbf{Z}$.

\begin{lemma}
    \label{lemma:h_information_z}
    The $z$ component of the inverse of the $h$-information is given by
\begin{equation*}
    \mathcal{I}^{zz} := [\mathcal{I}(\beta)^{-1}]_{zz} = \sigma_{\epsilon}^2\left(B^{-1} + B^{-1}\Psi^\intercal Q\Psi B^{-1}\right)  .
\end{equation*}
\end{lemma}

\begin{proof}
    Recall the expression for the $h$-information obtained in Lemma~\ref{lemma:h_information}
\begin{equation*}
    \mathcal{I}(\beta) = \frac{1}{\sigma_{\epsilon}^2}
    \begin{bmatrix}
        (\mathbf{x}^v)^\intercal \mathbf{x}^v  & (\mathbf{x}^v)^\intercal \Psi\\
        \Psi^\intercal \mathbf{x}^v & B
    \end{bmatrix}.
\end{equation*}
     Applying the block matrix inversion equation, we have
\begin{equation*}
    \mathcal{I}^{zz} = \sigma_{\epsilon}^2\left(B^{-1} + B^{-1}\Psi^\intercal \mathbf{x}^v[(\mathbf{x}^v)^\intercal \mathbf{x}^v - (\mathbf{x}^v)^\intercal \Psi B^{-1}\Psi^\intercal \mathbf{x}^v]^{-1}(\mathbf{x}^v)^\intercal \Psi B^{-1}\right).
\end{equation*}
    But 
\begin{equation*}
    [(\mathbf{x}^v)^\intercal \mathbf{x}^v - (\mathbf{x}^v)^\intercal \Psi B^{-1}\Psi^\intercal \mathbf{x}^v]^{-1} =\sigma_{\epsilon}^{-2}\mathcal{I}^{\beta\beta} = [(\mathbf{x}^v)^\intercal \mathbf{W}\mathbf{x}^v]^{-1},
\end{equation*}
    so that
\begin{align*}
    \mathcal{I}^{zz} 
    &= \sigma_{\epsilon}^2\left(B^{-1} + B^{-1}\Psi^\intercal \mathbf{x}^v[(\mathbf{x}^v)^\intercal \mathbf{W}\mathbf{x}^v]^{-1}(\mathbf{x}^v)^\intercal \Psi B^{-1}\right)\\
    &= \sigma_{\epsilon}^2\left(B^{-1} + B^{-1}\Psi^\intercal Q\Psi B^{-1}\right).
\end{align*}
\end{proof}

    We now obtain the distribution of $\hat{\mathbf{z}}_H$.

\begin{proposition}
    Under the hypotheses of Theorem 1, we have %~\ref{thm: GLSM_asymp_dist_normal_normal_extended}, then

\begin{equation*}
    \hat{\mathbf{z}}_H \sim \mathcal{N}_n(\mathbf{0}_n, \sigma_Z^2I_{n\times n} - \mathcal{I}^{zz}).
\end{equation*}
\end{proposition}

\begin{proof}
    From Lemma~\ref{lemma: z_eq_proof} we have
    %Theorem~\ref{thm: GLSM_asymp_dist_normal_normal_extended}, we know that $\hat{\mathbf{z}}_H$ is given by
%
\begin{equation*}
    \hat{\mathbf{z}}_H = \left(\tau_n^{-1}I_{n\times n}-\tau_n^{-1}(\tau_n+n)^{-1}\mathbf{1}_{n\times n}\right)\Psi^\intercal (\mathbf{Y}^v - \mathbf{x}^v\hat{\beta}_H) = B^{-1}\Psi^\intercal (\mathbf{Y}^v - \mathbf{x}^v\hat{\beta}_H).
\end{equation*}
    Using the expression for $\hat{\beta}_H$ given by Lemma~\ref{lemma: beta_expression_mhle}, %the same theorem, 
    we have
\begin{align*}
    \hat{\mathbf{z}}_H
    &=B^{-1}\Psi^\intercal (\mathbf{Y}^v - \mathbf{x}^v\hat{\beta}_H)\\
    &=B^{-1}\Psi^\intercal (\mathbf{Y}^v - Q\mathbf{W}\mathbf{Y}^v)\\
    &=B^{-1}\Psi^\intercal \left(I_{\binom{n}{2}\times\binom{n}{2}} - Q\mathbf{W}\right)\mathbf{Y}^v.
\end{align*}
    Since $\hat{\mathbf{z}}_H$ is a linear transformation of $\mathbf{Y}^v$, which has multivariate normal distribution, then it also has multivariate normal distribution. Its expectation is given by
\begin{align*}
    \mathbb{E}[\hat{\mathbf{z}}_H]
    &= B^{-1}\Psi^\intercal \left(I_{\binom{n}{2}\times\binom{n}{2}} - Q\mathbf{W}\right)\mathbb{E}[\mathbf{Y}^v]\\
    &=B^{-1}\Psi^\intercal \left(I_{\binom{n}{2}\times\binom{n}{2}} - Q\mathbf{W}\right)\mathbf{x}^v\beta\\
    &=B^{-1}\Psi^\intercal \left(\mathbf{x}^v\beta - Q\mathbf{W}\mathbf{x}^v\beta\right)\\
    &= B^{-1}\Psi^\intercal \left(\mathbf{x}^v\beta - \mathbf{x}^v\beta\right)\\
    &= \mathbf{0}_{n},
\end{align*}
    where the fourth equation follows from Proposition~\ref{prop:q_b_properties}.
    For the variance, we have
\begin{align*}
    \mbox{Var}(\hat{\mathbf{z}}_H)
    &= B^{-1}\Psi^\intercal \left(I_{\binom{n}{2}\times\binom{n}{2}} - Q\mathbf{W}\right)\mbox{Var}(\mathbf{Y}^v)\left(I_{\binom{n}{2}\times\binom{n}{2}} - \mathbf{W}Q\right)\Psi B^{-1} \\
    &= B^{-1}\Psi^\intercal \left(I_{\binom{n}{2}\times\binom{n}{2}} - Q\mathbf{W}\right)(\sigma_{\epsilon}^2\mathbf{W}^{-1})\left(I_{\binom{n}{2}\times\binom{n}{2}} - \mathbf{W}Q\right)\Psi B^{-1} \\
    &= \sigma_{\epsilon}^2 B^{-1}\Psi^\intercal \left(\mathbf{W}^{-1}- Q\right)\Psi B^{-1} \\
    &= \sigma_{\epsilon}^2B^{-1}\Psi^\intercal \mathbf{W}^{-1}\Psi B^{-1} - \sigma_{\epsilon}^2B^{-1}\Psi^\intercal Q\Psi B^{-1}\\
    &= \sigma_Z^2I_{n\times n} - \sigma_{\epsilon}^2B^{-1} -  \sigma_{\epsilon}^2B^{-1}\Psi^\intercal Q\Psi B^{-1}\\
    &=\sigma_Z^2I_{n\times n} - \mathcal{I}^{zz},
\end{align*}
    proving the result.
\end{proof}

\subsection{Consistency proof}

We now prove the consistency result, namely Theorem 2 of the original text.

\begin{proof}[Proof of Theorem 2]
We begin by proving the consistency of $\hat{\beta}_H$. 
    %To prove the consistency of $\hat{\beta}_H$, 
    It is sufficient to show that 
    \[
    \lim_{n\rightarrow\infty}||\mathcal{I}^{\beta\beta}||_2 = \lim_{n\rightarrow\infty}\sigma_{\epsilon}||[(\mathbf{x}^v)^\intercal \mathbf{W}\mathbf{x}^v]^{-1}||_2 =0,
    \]
    where $\|\cdot\|_2$ is the spectral norm. 

    First, we obtained in Lemma~\ref{lemma: beta_distribution} that $\mathbf{W} = \sigma_{\epsilon}^{2} \mbox{Var}(\mathbf{Y})$. Hence, $\mathbf{W}$ is a symmetric positive definite matrix, which implies $(\mathbf{x}^v)^\intercal \mathbf{W}\mathbf{x}^v$ and $[(\mathbf{x}^v)^\intercal \mathbf{W}\mathbf{x}^v]^{-1}$ are also symmetric positive definite.

    Given a symmetric positive definite matrix $M$, let $\lambda_{\max}(M)$ and $\lambda_{\min}(M)$ be its largest and smallest eigenvalues. By definition of the %matrix $L^2$-norm 
    spectral norm and properties of the inverse, we have %$\lambda_{\max}(M^{-1}) = 1/\lambda_{\min}(M)$, as well as $||M||_2 = \sqrt{\lambda_{\max}(M^\intercal M)} = \lambda_{\max}(M)$ and $||M^{-1}||_2 = \sqrt{1/\lambda_{\min}(M^\intercal M)} = 1/\lambda_{\min}(M)$. Therefore
\begin{equation*}
    ||[(\mathbf{x}^v)^\intercal \mathbf{W}\mathbf{x}^v]^{-1}||_2 = \frac{1}{\lambda_{\min}((\mathbf{x}^v)^\intercal \mathbf{W}\mathbf{x}^v)}.
\end{equation*}
    The minimum eigenvalue satisfies $\lambda_{\min}((\mathbf{x}^v)^\intercal \mathbf{W}\mathbf{x}^v) \geq \lambda_{\min}(\mathbf{W})\lambda_{\min}((\mathbf{x}^v)^\intercal \mathbf{x}^v)$, so that
\begin{equation*}
    ||((\mathbf{x}^v)^\intercal \mathbf{W}\mathbf{x}^v)^{-1}||_2 = \frac{1}{\lambda_{\min}((\mathbf{x}^v)^\intercal \mathbf{W}\mathbf{x}^v)} \le \frac{1}{\lambda_{\min}(\mathbf{W})\lambda_{\min}((\mathbf{x}^v)^\intercal \mathbf{x}^v)}.
\end{equation*}
On one hand, since $\lim_{n\rightarrow\infty}\binom{n}{2}^{-1}(\mathbf{x}^v)^\intercal \mathbf{x} = R$, we have that $\lambda_{\min}((\mathbf{x}^v)^\intercal \mathbf{x}) \asymp n^2$. On the other hand, since $\mathbf{W} = \sigma_{\epsilon}^{-2} \mbox{Var}(\mathbf{Y})^{-1}$, then $\lambda_{\min}(\mathbf{W}) = 1/(\sigma_{\epsilon}^2\lambda_{\max}(\mbox{Var}(\mathbf{Y})))$. Notice that
\begin{align*}
    \mbox{Var}(\mathbf{Y})\mathbf{1}_{\binom{n}{2} \times \binom{n}{2}} 
    &= \sigma_{\epsilon}^2\mathbf{1}_{\binom{n}{2} \times \binom{n}{2}} + \sigma_Z^2 \Psi\Psi^\intercal \mathbf{1}_{\binom{n}{2} \times \binom{n}{2}}\\
    &= \sigma_{\epsilon}^2\mathbf{1}_{\binom{n}{2} \times \binom{n}{2}} + 2(n-1)\sigma_Z^2\mathbf{1}_{\binom{n}{2} \times \binom{n}{2}}\\
    &=(\sigma_{\epsilon}^2+2(n-1)\sigma_Z^2)\mathbf{1}_{\binom{n}{2} \times \binom{n}{2}},
\end{align*}
    and that, for any $v\in\mathbb{R}^{\binom{n}{2}}$, we have
\begin{align*}
    v^\intercal \mbox{Var}(\mathbf{Y})v 
    &= \sigma_{\epsilon}^2v^\intercal v + \sigma_Z^2 v^\intercal \Psi\Psi^\intercal v\\
    &= \sigma_{\epsilon}^2||v||_2^2 + \sigma_Z^2||\Psi^\intercal v||_2^2\\
    &\le (\sigma_{\epsilon}^2 + \sigma_Z^2||\Psi^\intercal ||_2^2)||v||_2^2\\
    &\le (\sigma_{\epsilon}^2 + \sigma_Z^2n)||v||_2^2,
\end{align*}
where we used $||\Psi^\intercal ||_2^2= 2(n-1)$.
We conclude that $\lambda_{\max}(\mbox{Var}(\mathbf{Y})) = \sigma_\epsilon^2+2(n-1)\sigma_Z^2\asymp n$, so that $\lambda_{\min}(\mathbf{W}) \asymp n^{-1}$. Finally,
\begin{equation*}
    ||[(\mathbf{x}^v)^\intercal \mathbf{W}\mathbf{x}^v]^{-1}||_2 \le \frac{1}{\lambda_{\min}(\mathbf{W})\lambda_{\min}((\mathbf{x}^v)^\intercal \mathbf{x}^v)} = O(n^{-1}),
\end{equation*}
    which proves the first part of the result, namely the convergence in probability of $\hat\beta_H$.
%\end{proof}

    We now turn to the entry-wise convergence of $\hat{\mathbf{z}}_H$. 
%\begin{proof}
    Recall from the proof of Lemma~\ref{lemma: beta_distribution} that we can write
\begin{equation*}
    Y_{ij} = \mathbf{x}^{T}_{ij}\beta + \mathbf{Z}_i + \mathbf{Z}_j + \epsilon_{ij}.
\end{equation*}
    Define
\begin{align*}
\epsilon_{j\cdot} = \frac{1}{n-1} \sum_{\substack{i=1\\i\neq j}}^n \epsilon_{ij}; \quad \epsilon_{\cdot\cdot} = \frac{1}{\binom{n}{2}} \sum_{1 \le i < j \le n} \epsilon_{ij},
\end{align*}
        which gives
\begin{align*}
    &\bar{Y}_{k\cdot} = \mathbf{\bar{x}}_{k\cdot}^\intercal \beta + \mathbf{Z}_k + \frac{1}{n-1}\sum_{\substack{j=1\\ j\neq k}}^n \mathbf{Z}_j +\bar{\epsilon}_{j\cdot}, \mbox{ and} \\
    &\bar{Y}_{\cdot\cdot} = \mathbf{\bar{x}}_{\cdot\cdot}^\intercal \beta + \frac{1}{n} \mathbf{Z}_k + \frac{1}{n}\sum_{\substack{j=1\\ j\neq k}}^n \mathbf{Z}_j + \bar{\epsilon}_{\cdot\cdot}.
\end{align*}
    The limit hypothesis can be rewritten as
\begin{align*}
    \lim_{n\rightarrow\infty}\mathbf{\bar{x}}_{i\cdot} = \mathbf{v}_i, \forall i\in \mathbb{N}, \mbox{ and}
    \lim_{n\rightarrow\infty}\mathbf{\bar{x}}_{\cdot\cdot}= \mathbf{v}.
\end{align*}
    Conditional on $\mathbf{Z}_k = z^*$, it follows from the Law of Large Numbers that
\begin{align*}
    \bar{Y}_{k\cdot} \overset{P}{\longrightarrow} \mathbf{v}_k^\intercal \beta + z^*_k, \mbox{ and }
    \bar{Y}_{\cdot\cdot} \overset{P}{\longrightarrow} \mathbf{v}^\intercal \beta.
\end{align*}
    Recall also that Lemma~\ref{lemma: z_eq_proof} gave us the expression
\begin{equation*}
    \hat{z}_k = (n-1)\tau_n^{-1}(\bar{y}_{k\cdot} - \mathbf{\bar{x}}_{k\cdot}^\intercal \hat{\beta}) - 2{\binom{n}{2}}\tau_n^{-1}\left(\tau_n + n\right)^{-1}(\bar{y}_{\cdot\cdot} - {\bar{\mathbf{x}}_{\cdot\cdot}}^\intercal \hat{\beta}).
\end{equation*}
    Observing that $(n-1)\tau_n^{-1} \longrightarrow 1$ and ${\binom{n}{2}}\tau_n^{-1}(n+\tau_n)^{-1} \longrightarrow 1$, applying the Continuous Mapping Theorem we get
\begin{align*}
    \hat{z}_k 
    &= (n-1)\tau_n^{-1}(\bar{Y}_{k\cdot} - \mathbf{\bar{x}}_{k\cdot}^\intercal \hat{\beta}) - 2{\binom{n}{2}}\tau_n^{-1}\left(\tau_n + n\right)^{-1}(\bar{Y}_{\cdot\cdot} - {\bar{\mathbf{x}}_{\cdot\cdot}}^\intercal \hat{\beta})\\
    &\mathop{\longrightarrow}^P_{n\rightarrow\infty} (\mathbf{v}_k^\intercal \beta + z^*_k - \mathbf{v}_{k}^\intercal \beta) - 2({\bar{\mathbf{v}}}^\intercal \beta - {\bar{\mathbf{v}}}^\intercal \beta) =z^*_k.
\end{align*}
which concludes the proof. 
\end{proof}

    We now prove Corollary 1.

\begin{proof}[Proof of Corollary 1]
    Recall that, from Theorem 2, the MHLE $\hat{z}_k$ estimator for the $k$-th latent variable is conditionally consistent for its true value $z_k^*$. Therefore, for any $w\,\in\,\mathbb{R}$, we have 
\begin{equation*}
    \lim_{n\rightarrow\infty} \mathbb{P}(\hat{z}_k \le w|Z_k = z_k^*) = \mathbbm{1}_{[z_k^*, \infty)}(w) = \mathbbm{1}_{(-\infty, w]}(z_k^*).
\end{equation*}
By the dominated convergence theorem, we have
\begin{align*}
    \lim_{n\rightarrow\infty} F_{\hat{z}_k}(w) &= \lim_{n\rightarrow\infty}\mathbb{P}(\hat{z}_k \le w) \\
    &= \lim_{n\rightarrow\infty}\int_{-\infty}^{\infty}\mathbb{P}(\hat{z}_k \le w|z_k = z_k^*)f_\gamma(z_k^*)dz_k^* \\
    &= \int_{-\infty}^{\infty}\lim_{n\rightarrow\infty}\mathbb{P}(\hat{z}_k \le w|z_k = z_k^*)f_\gamma(z_k^*)dz_k^* \\
    &= \int_{-\infty}^{w}f_\gamma(z_k^*)dz_k^* \\    
    &= \mathbb{P}(Z_k \le w) \\
    &= F_{Z_k}(w),
\end{align*}
which establishes that the limiting distribution of $\hat z_k$ is the one of $Z_k$, i.e. a $\mathcal{N}(0,\sigma_Z^2)$.
\end{proof}

\section{Fast approximation for the \texorpdfstring{$H$}--information}\label{app: fast_approx}

    %We now prove Proposition 1.

\begin{proof}[Proof of Proposition 1]
    Let $\eta_{ij} := \eta(\mathbf{x}_{ij}, \mathbf{z}_i, \mathbf{z}_j) = \mathbf{x}_{ij}^\intercal \beta - ||\mathbf{z}_i - \mathbf{z}_j||_2^2$. Under the canonical link function, writing $\eta_{ij} = \mathbf{x}_{ij}^\intercal \beta + \alpha(\mathbf{z}_i,\mathbf{z}_j)$,the $h$-likelihood is given by

\begin{equation*}
\begin{split}
    h(\beta, \gamma, \mathbf{z}, \phi; \mathbf{y}, \mathbf{x})
    &= \frac{1}{a(\phi)}\Bigg[\sum_{1 \leq i < j \leq n} y_{ij}\eta_{ij} - b(\eta_{ij}) \Bigg] + \sum_{i=1}^n \log(f_\gamma(\mathbf{z}_i)) + C.
    %\label{eq: conditional log-likelihood}
\end{split}
\end{equation*}
Its derivative wrt $\beta$ is given by
\begin{align*}
    \frac{\partial}{\partial \beta}h(\beta, \gamma, \mathbf{z}, \phi; \mathbf{y}, \mathbf{x}) &= \frac{1}{a(\phi)}\Bigg[\sum_{1 \leq i < j \leq n} y_{ij} - b'(\eta_{ij})\Bigg] \frac{\partial}{\partial \beta}\eta_{ij}\\
    &= \frac{1}{a(\phi)}\Bigg[\sum_{1 \leq i < j \leq n} y_{ij} - b'(\eta_{ij})\Bigg]\mathbf{x}_{ij},
\end{align*}
where $b'$ is the derivative of $b$. From the $h$-score equation, we get that $\mu_{ij} = \mathbb{E}[Y_{ij}] = b'(\eta_{ij})$. However, by construction of the GLSM, $\mu_{ij} = g(\eta_{ij})$, so that
\begin{equation*}
     \frac{\partial}{\partial \beta}h(\beta, \gamma, \mathbf{z}, \phi; \mathbf{y}, \mathbf{x}) = \frac{1}{a(\phi)}\Bigg[\sum_{1 \leq i < j \leq n} y_{ij} - g(\eta_{ij})\Bigg]\mathbf{x}_{ij}.
\end{equation*}
Taking the derivative wrt $\mathbf{z}_i$, we get
\begin{align*}
     \frac{\partial}{\partial \mathbf{z}_i \partial \beta^\intercal }h(\beta, \gamma, \mathbf{z}, \phi; \mathbf{y}, \mathbf{x}) &= -\frac{1}{a(\phi)}\sum_{\substack{j=1\\j\neq i}}^ng'(\eta_{ij})\frac{\partial}{\partial \mathbf{z}_i}\alpha(\mathbf{z}_i, \mathbf{z}_j) \mathbf{x}_{ij}^\intercal \\
     & = \frac{2}{a(\phi)}\sum_{\substack{j=1\\j\neq i}}^ng'(\eta_{ij}) (\mathbf{z}_i - \mathbf{z}_j) \mathbf{x}_{ij}^\intercal .
\end{align*}
    The $h$-information term $\mathcal{I}_{\beta z}$ is defined as $\mathcal{I}_{\beta z} = \mathbb{E}\left[\frac{\partial}{\partial \beta \partial \mathbf{z}_i^\intercal }h(\beta, \gamma, \mathbf{Z}, \phi; \mathbf{Y}, \mathbf{x})\right]$. Hence
\begin{align*}
    \mathcal{I}_{\beta z} &= \frac{2}{a(\phi)}\sum_{\substack{j=1\\j\neq i}}^n\mathbb{E}\left[g'(\eta_{ij}) (\mathbf{Z}_i - \mathbf{Z}_j)\right]\mathbf{x}_{ij}^\intercal \\
    &= \frac{2}{a(\phi)}\sum_{\substack{j=1\\j\neq i}}^n(\mathbb{E}\left[g'(\eta_{ij})\mathbf{Z}_i] - \mathbb{E}[g'(\eta_{ij})\mathbf{Z}_j\right])\mathbf{x}_{ij}^\intercal .
\end{align*}
    Let $\tilde{g}(\mathbf{Z}_i, \mathbf{Z}_j) = g'(\mathbf{x}_{ij}^\intercal \beta - ||\mathbf{Z}_i - \mathbf{Z}_j||_2^2)$. To prove the result, it is sufficient to show that $\mathbb{E}[\tilde{g}(\mathbf{Z}_i, \mathbf{Z}_j)\mathbf{Z}_i] = \mathbb{E}[\tilde{g}(\mathbf{Z}_i, \mathbf{Z}_j)\mathbf{Z}_j]$. Since $(\mathbf{Z}_i)_{i=1}^n$ are i.i.d. and $\tilde{g}$ is symmetric, we have that $\tilde{g}(\mathbf{Z}_i, \mathbf{Z}_j)\mathbf{Z}_i$ has the same distribution as $\tilde{g}(\mathbf{Z}_i, \mathbf{Z}_j)\mathbf{Z}_j$, which concludes the proof.

\end{proof}

\section{Sparsity proofs}
\label{app: sparsity}

    %We begin with a proof of Proposition~\ref{prop: density_sparse_lsm}.

\begin{proof}[Proof of Proposition 2]
    
    Let $q_{ij} = \mathbb{E}[g(\omega_n + T_{ij})]$ where $g(x) = \exp(x)/(1+\exp(x))$. Then
\begin{equation*}
    \mathbb{E}[|E|] = \sum_{1 \leq i < j \leq n} q_{ij}.
\end{equation*}
    From the Markov Inequality, we have
\begin{align*}
    \mathbb{E}[g(\omega_n + T_{ij})] &\geq g(\omega_n + t^*) \mathbb{P}(g(\omega_n + T_{ij}) > g(\omega_n+t^*))\\
    &= g(\omega_n + t^*) \mathbb{P}(T_{ij} > t^*)\\
    &= g(\omega_n) \frac{e^{t^*} (1+e^{\omega_n})}{1+e^{t^*+\omega_n}} \mathbb{P}(T_{ij} > t^*) \\    
    &\geq g(\omega_n) \frac{e^{t^*}}{1+e^{t^*+\omega_1}} c.
\end{align*}
    For the upper bound, we have
\begin{align*}
    q_{ij} 
    & = \int_{-\infty}^{\infty} \frac{e^{t+\omega_n}}{1+e^{t + \omega_n}} f_{T_{ij}}(t) dt \\
    &= g(\omega_n) \left(1+e^{\omega_n}\right) \int_{-\infty}^{\infty} \frac{e^{t}}{1+e^{t + \omega_n}} f_{T_{ij}}(t) dt \\
    &\leq g(\omega_n) \left(1+e^{\omega_1}\right) \int_{-\infty}^{\infty} e^t  f_{T_{ij}}(t) dt \\ 
    &\leq g(\omega_n)\left(1+e^{\omega_1}\right)\tilde{M}.\\
\end{align*}
    Combining both inequalities,
\begin{equation*}
   {\binom{n}{2}}g(\omega_n) \frac{e^{t^*}}{1+e^{t^*+\omega_1}} c \leq \mathbb{E}[|E|] \leq {\binom{n}{2}} g(\omega_n)\left(1+e^{\omega_1}\right)\tilde{M},
\end{equation*}
    so that $\mathbb{E}[|E|] \asymp {\binom{n}{2}}g(\omega_n)$.

\end{proof}

   % We now prove Proposition~\ref{prop: log_odds_preservation}.

\begin{proof}[Proof Proposition 3]
    Let us recall that
    \begin{equation*}
    \log\left(OR_{ij,\text{marg}}^{(k)}\right) 
    = \beta_k +  \log\left(\frac{B_{ij}\big(\omega_n,\beta, \mathbf{x}_{ij}^{*}\big)}{B_{ij}\big(\omega_n,\beta, \mathbf{x}_{ij}^{(k)}\big)} \frac{A_{ij}\big(\omega_n,\beta, \mathbf{x}_{ij}^{(k)}\big)}{A_{ij}\big(\omega_n,\beta, \mathbf{x}_{ij}^{*}\big)}\right), 
\end{equation*}
so that we just need to show that the log term converges to zero. 
    Note that
\begin{align*}
    &\lim_{n\rightarrow\infty} \frac{e^{\alpha(\mathbf{z}_i,\mathbf{z}_j)}}{1 + e^{\omega_n + \mathbf{v}^\intercal \beta+\alpha(\mathbf{z}_i,\mathbf{z}_j)}} = e^{\alpha(\mathbf{z}_i,\mathbf{z}_j)}\\
    &\lim_{n\rightarrow\infty} \frac{1}{1 + e^{\omega_n + \mathbf{v}^\intercal \beta+\alpha(\mathbf{z}_i,\mathbf{z}_j)}} = 1.
\end{align*}
    Both are strictly increasing sequences in $n$ since $\omega_n$ is strictly decreasing. Applying the monotone convergence theorem, we have
\begin{align*}
    &A_{ij}(\omega_n,\beta, \mathbf{v}) = \int_{\mathcal{Z}^2}\frac{e^{\alpha(\mathbf{z}_i,\mathbf{z}_j)}}{1+e^{\omega_n + \mathbf{v}^\intercal \beta+\alpha(\mathbf{z}_i,\mathbf{z}_j)}} f_\gamma(\mathbf{z}_i)f_\gamma(\mathbf{z}_j) d\mathbf{z}_id\mathbf{z}_j \overset{n\rightarrow\infty}{\longrightarrow} \mathbb{E}\left[e^{\alpha(\mathbf{Z}_i, \mathbf{Z}_j)}\right]\\
    &B_{ij}(\omega_n,\beta, \mathbf{v}) = \int_{\mathcal{Z}^2}\frac{1}{1+e^{\omega_n + \mathbf{v}^\intercal \beta+\alpha(\mathbf{z}_i,\mathbf{z}_j)}}f_\gamma(\mathbf{z}_i)f_\gamma(\mathbf{z}_j)d\mathbf{z}_id\mathbf{z}_j \overset{n\rightarrow\infty}{\longrightarrow} 1,
\end{align*}
    so that
\begin{equation*}
    \lim_{n\rightarrow+\infty}\frac{B(\omega_n,\beta, \mathbf{x}_{ij}^{*})}{B(\omega_n,\beta, \mathbf{x}_{ij}^{(k)})} \frac{A(\omega_n,\beta, \mathbf{x}_{ij}^{(k)})}{A(\omega_n,\beta, \mathbf{x}_{ij}^{*})} = 1,
\end{equation*}
    proving the result.
    
\end{proof}

\section{Additional simulation studies}
\label{app:additional_simulations}

\subsection{Poisson GLSM results}

    We considered a model generated by a GLSM as in Example 2 with the $L^2$ similarity $\alpha(\mathbf{z}_1, \mathbf{z}_2) = -||\mathbf{z}_1 - \mathbf{z}_2||_2^2$,  intercept $\beta_0 = -0.3$,  covariate parameters $(\beta_1,\beta_2,\beta_3,\beta_4, \beta_5) = (0.0, -0.4, 0.7, -0.2, $ $0.0)$, i.i.d. random covariates $X_{i,j} \sim \mathcal{N}_5(\mathbf{0}_5, I_{5\times5})$ for $i,j \in V$, spherical normal latent variables $\mathbf{Z}_i\sim \mathcal{N}_2(\mathbf{0}_2, \sigma_Z^2I_{2\times2})$, where $\sigma_Z=0.7$. The number of nodes varied from $100$ to $1000$ in steps of $100$ keeping the parameters fixed and we simulated $50$ replicated datasets for each size.

\begin{figure}[H]
    \title{Convergence plots for $\beta$}
    \centering
    \includegraphics[width=1.0\linewidth]{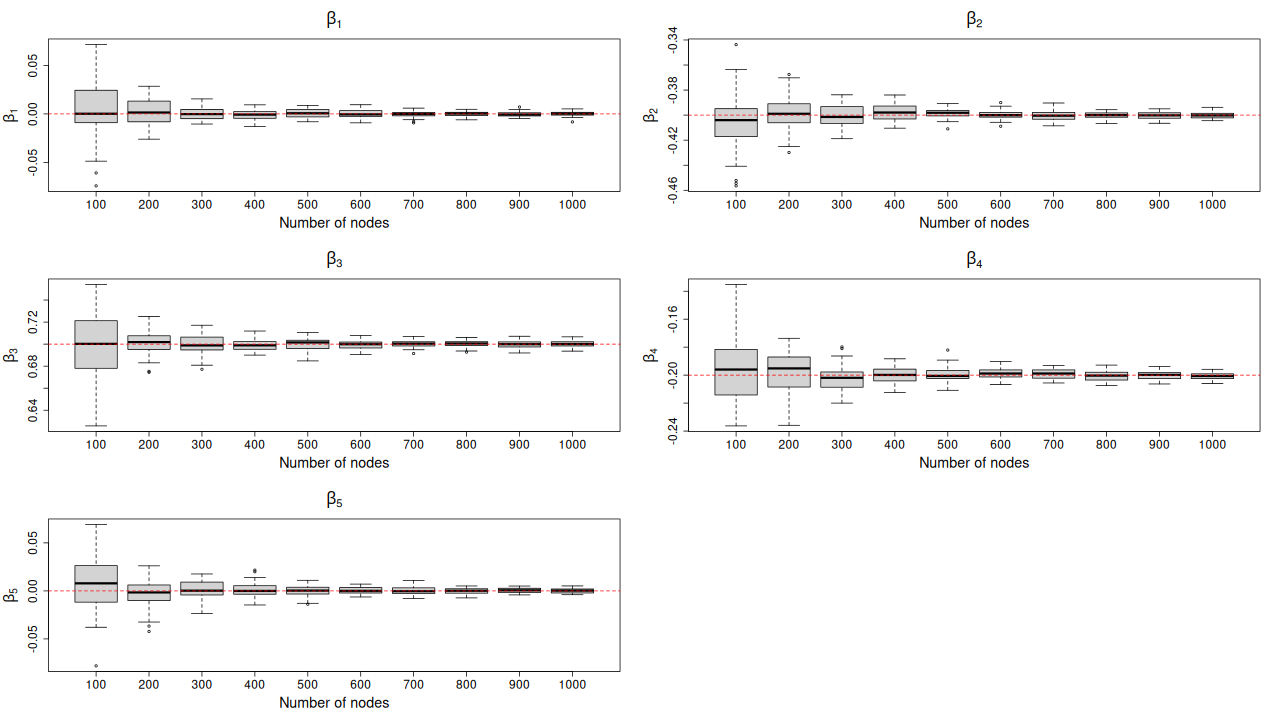}
    \caption{Convergence plots for $\hat{\beta}_{H}$ for the Poisson GLSM. The MHLE estimates were grouped in boxplots for each number of nodes and compared against the true value $\beta_{1:5} = (0.0, -0.4, 0.7, -0.2, 0.0)$ (red dashed line).}
    \label{fig: beta_convergence_poisson}
\end{figure}

\begin{figure}[H]
    \title{Convergence plots for $\sigma_Z$ and $\beta_0$}
    \centering
    \includegraphics[width=1.0\linewidth]{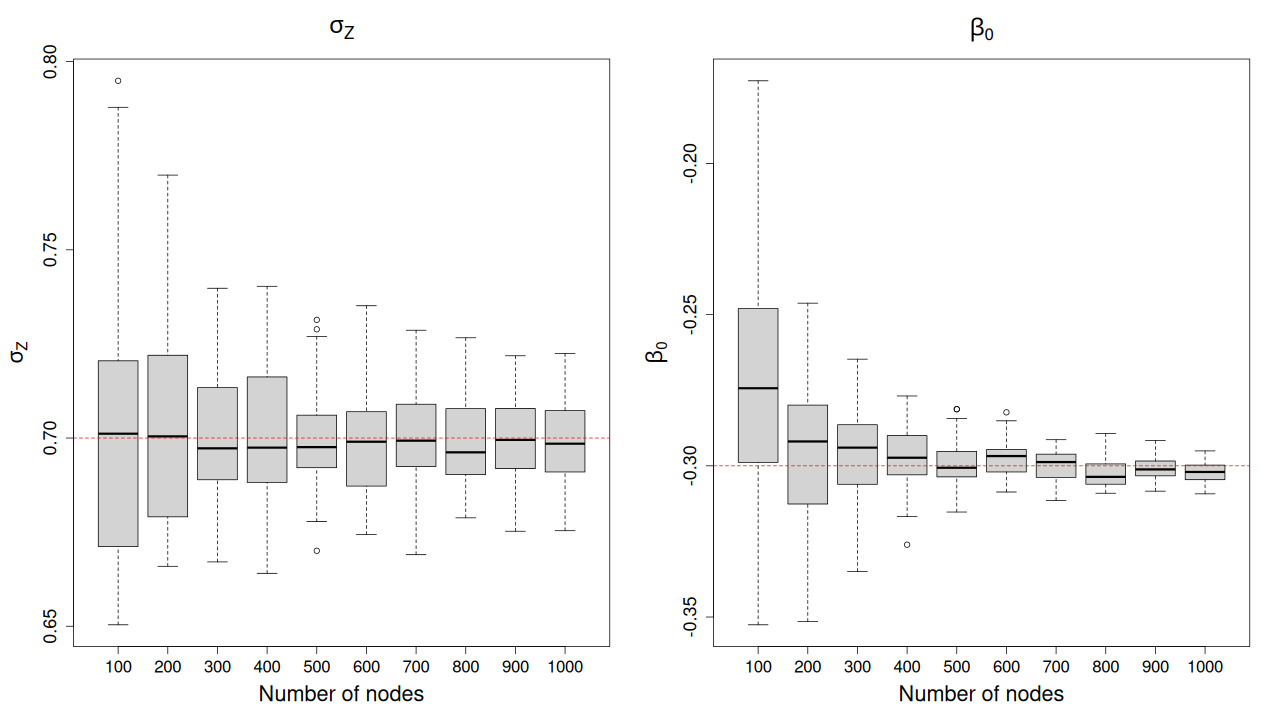}
    \caption{Convergence plots for $\hat{\sigma}_{H}$ and $\hat{\beta}_{0,H}$ for the Poisson GLSM. The MHLE estimates were grouped in boxplots for each number of nodes and compared against the true values $\sigma_Z = 0.7$, $\beta_0 = -0.3$ (red dashed lines).}
    \label{fig: sigma_mu_convergence_poisson}
\end{figure}

    Figures~\ref{fig: beta_convergence_poisson} and ~\ref{fig: sigma_mu_convergence_poisson} show the estimates of the MHLEs grouped by number of nodes and displayed as boxplots. All plots for $\hat{\beta}_H$ indicate consistency of the MHLE as the boxplots are narrowing around the dashed red lines that indicate the true values of the parameters. The plot for $\hat{\sigma}_H$ seems to be slowly narrowing around the true value $0.7$.

\begin{figure}[H]
    \title{Standard errors comparison for $\beta$}
    \centering
    \includegraphics[width=1.0\linewidth]{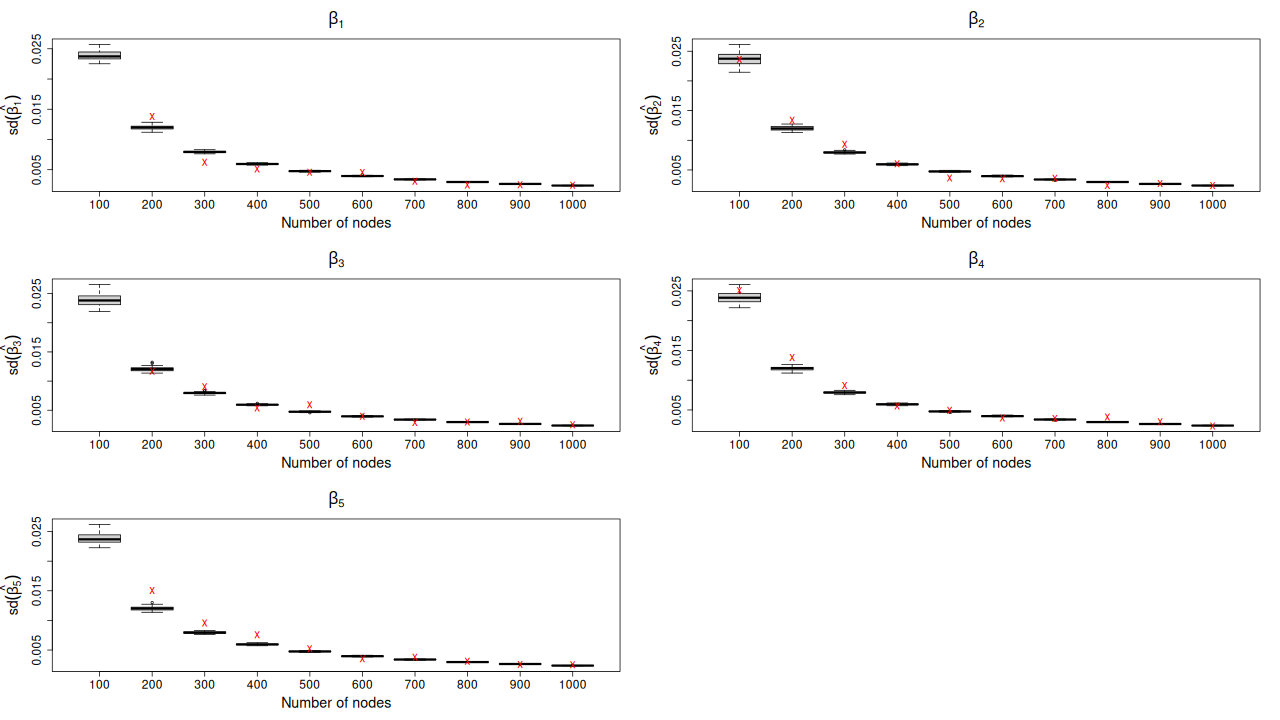}
    \caption{Comparison between $h$-information standard errors and observed standard errors for $\beta$ in the Poisson GLSM. For each fixed number of nodes $n$, 
     boxplots show the estimators of the standard deviation of $\hat \beta$, obtained
through $\hat{\mathcal{I}}^{\beta\beta}$ computed from Proposition 1. Red crosses indicate the empirical sd computed across the 50
replicates.
    }
    \label{fig: beta_sd_poisson}
\end{figure}

\begin{figure}[H]
    \title{CI coverage for $\beta$}
    \centering
    \includegraphics[width=1.0\linewidth]{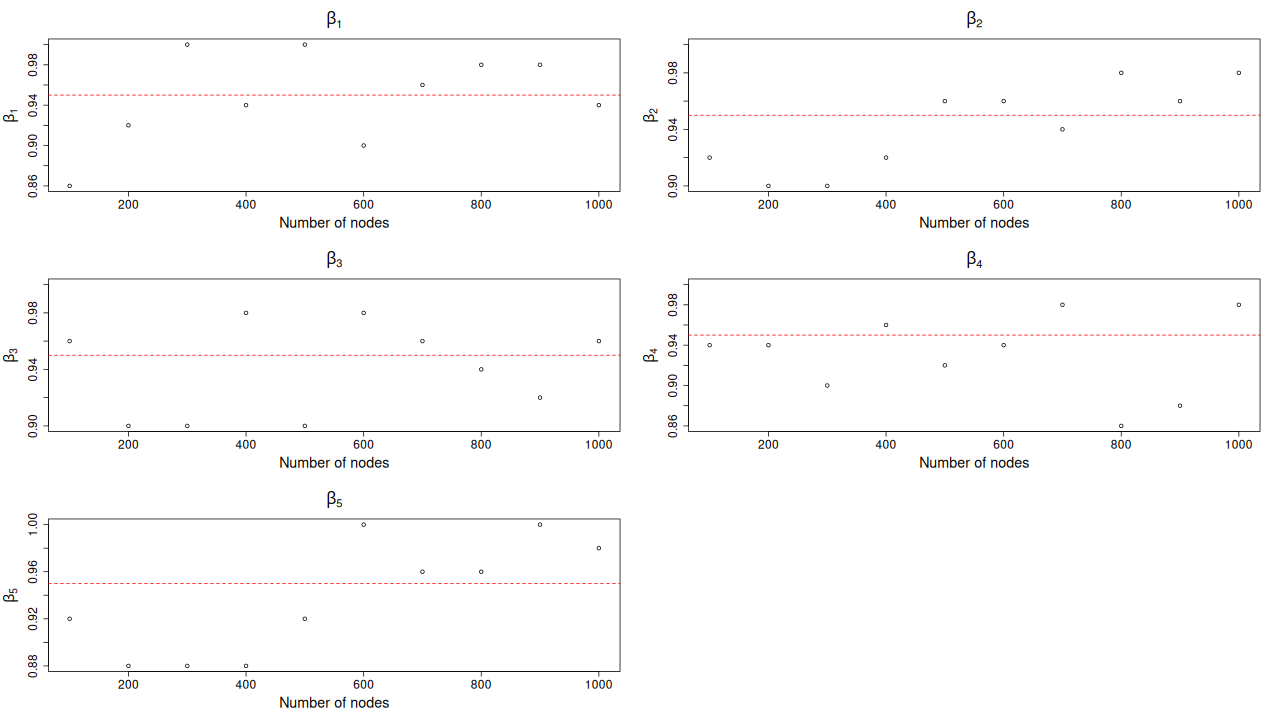}
    \caption{Coverage for confidence interval for $\beta$ per number of nodes for the Poisson GLSM. The dashed red line displays the reference level of $95\%$.}
    \label{fig: beta_ci_poisson}
\end{figure}

    The same comparison analysis  as in Section 5.1 for the Bernoulli GLSM,  between estimated and empirical standard errors was conducted, this time considering the approximation suggested by Proposition 1, since we are now relying on the Euclidean norm. Figure~\ref{fig: beta_sd_poisson} also seems to support the conjecture expressed in Equation~(3), 
    %{eq: asympt_dist_mhle_glsm} 
    since the boxplots created from the estimated standard errors trail closely the empirical standard errors displayed by red crosses. Moreover, Figure~\ref{fig: beta_ci_poisson} shows that the coverage for the asymptotic confidence intervals seems to fluctuate around the nominal value of $95\%$.

\subsection{Normal GLSM results}

    We considered a model generated by a GLSM as in Example 3, taking $\alpha(\mathbf{z}_i, \mathbf{z}_j) = \mathbf{z}_{1,0} + \mathbf{z}_{2,0} + \mathbf{z}_{i,1:2}^\intercal \mathbf{z}_{j,1:2}$, intercept $\beta_0 = -0.3$,  covariate parameters $(\beta_1,\beta_2,\beta_3,\beta_4) = (0.0, 2, -0.6, -0.3)$, i.i.d. random covariates $X_{i,j} \sim \mathcal{N}_4(\mathbf{0}_4, I_{4\times4})$ for $i,j \in V$, spherical normal latent variables $\mathbf{Z}_{i,1:2}\sim \mathcal{N}_2(\mathbf{0}_2, \sigma_Z^2)$, where $\sigma_Z=0.3$, node random effects $\mathbf{Z}_{i,0} \sim \mathcal{N}(0, \sigma_{\mbox{nre}}^2)$, with $\sigma_{\mbox{nre}} = 1.5$, and $\sigma_{\epsilon} = 1.2$. All variances $\sigma_Z^2$, $\sigma_{\mbox{nre}}^2$, and $\sigma_{\epsilon}^2$ were considered unknown and estimated. The number of nodes varied from $100$ to $1000$ in steps of $100$ keeping the parameters fixed and we simulated $50$ replicated datasets for each size.

\begin{figure}[H]
    \title{Convergence plots for $\beta$}
    \centering
    \includegraphics[width=1.0\linewidth]{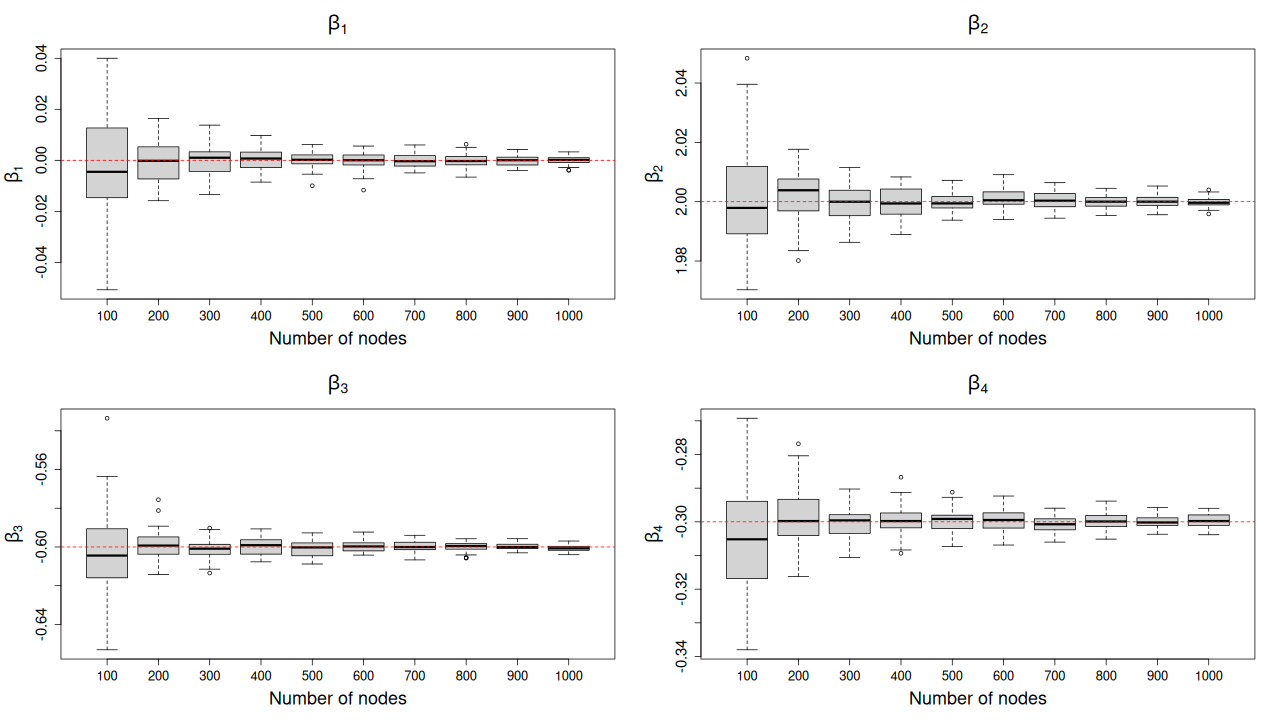}
    \caption{Convergence plots for $\hat{\beta}_{1:4,H}$ for the Normal GLSM. The MHLE estimates were grouped in boxplots for each number of nodes and compared against the true value $\beta_{1:4} = (0.0, 2, -0.6, -0.3)$ (red dashed line).}
    \label{fig: beta_convergence_normal}
\end{figure}

\begin{figure}[H]
    \title{Convergence plots for $\sigma_Z$ and $\beta_0$}
    \centering
    \includegraphics[width=1.0\linewidth]{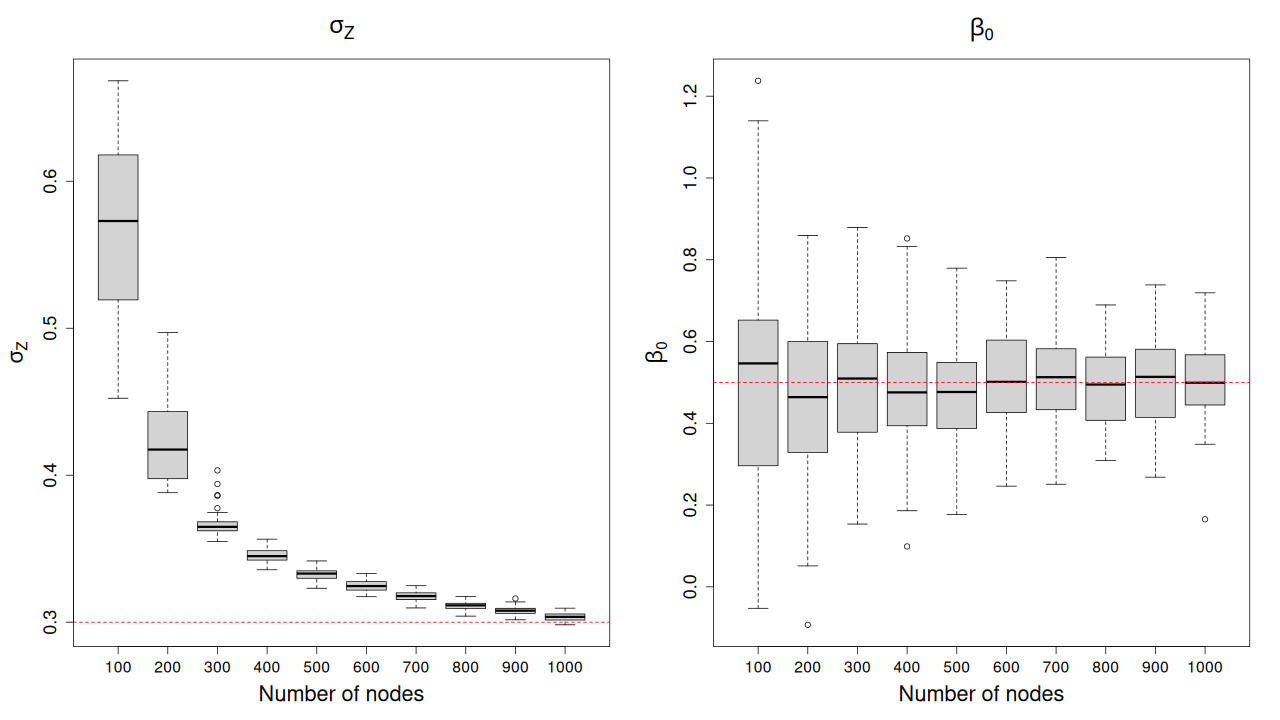}
    \caption{Convergence plots for $\hat{\sigma}_{H}$ and $\hat{\beta_0}$ for the Normal GLSM. The MHLE estimates were grouped in boxplots for each number of nodes and compared against the true value $\sigma_Z = 0.7$, $\beta_0 = -0.3$ (red dashed line).}
    \label{fig: sigma_mu_convergence_normal}
\end{figure}

\begin{figure}[H]
    \title{Convergence plots for $\sigma_{\epsilon}$ and $\sigma_{\mbox{nre}}$}
    \centering
    \includegraphics[width=1.0\linewidth]{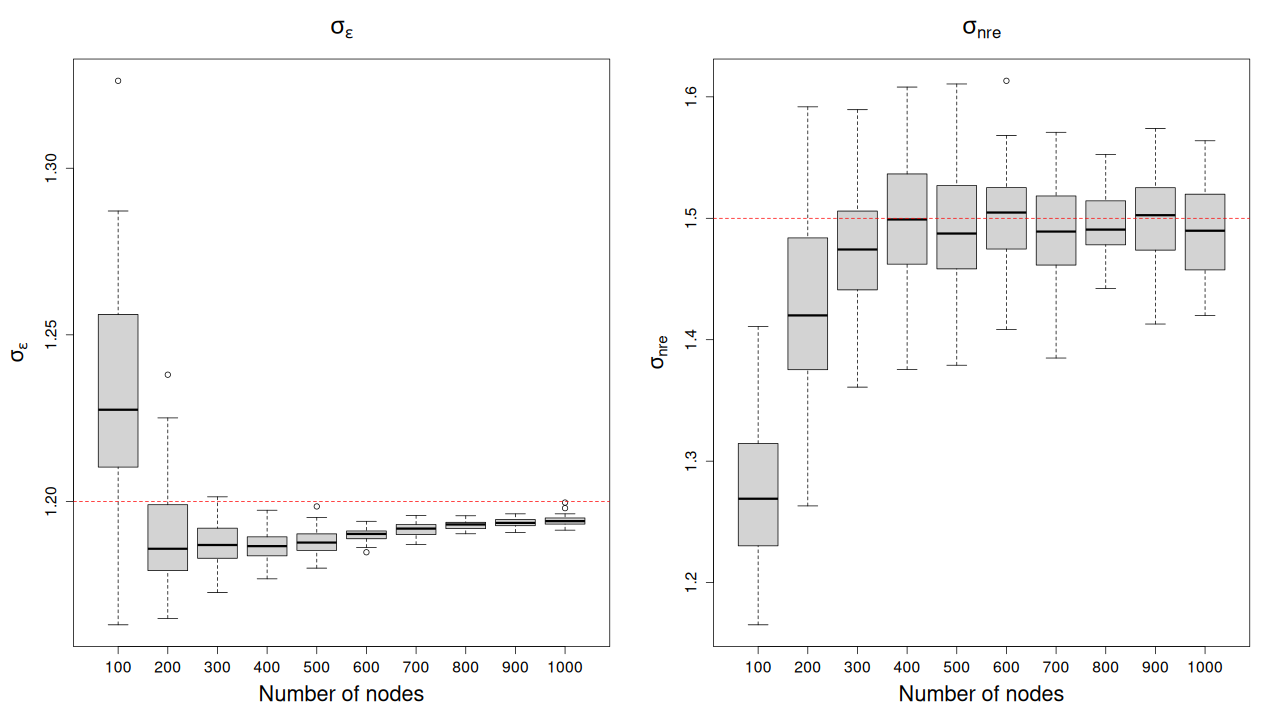}
    \caption{Convergence plots for $\hat{\sigma}_{\epsilon}$ and $\hat{\sigma}_{\mbox{nre}}$ for the Normal GLSM. The MHLE estimates were grouped in boxplots for each number of nodes and compared against the true value $\sigma_{\epsilon} = 1.2$ and $\sigma_{\mbox{nre}} = 1.5$ (red dashed line).}
    \label{fig: y_sd_convergence_normal}
\end{figure}

    Figure~\ref{fig: beta_convergence_normal} indicates consistency of the MHLE. Figures~\ref{fig: sigma_mu_convergence_normal} and \ref{fig: y_sd_convergence_normal} depict a slow convergence for $\hat{\beta_0}$, $\hat{\sigma}_Z$, $\hat{\sigma}_{\epsilon}$ and $\hat{\sigma}_{\mbox{nre}}$  towards the true values.

\begin{figure}[H]
    \title{Standard errors comparison for $\beta$}
    \centering
    \includegraphics[width=1.0\linewidth]{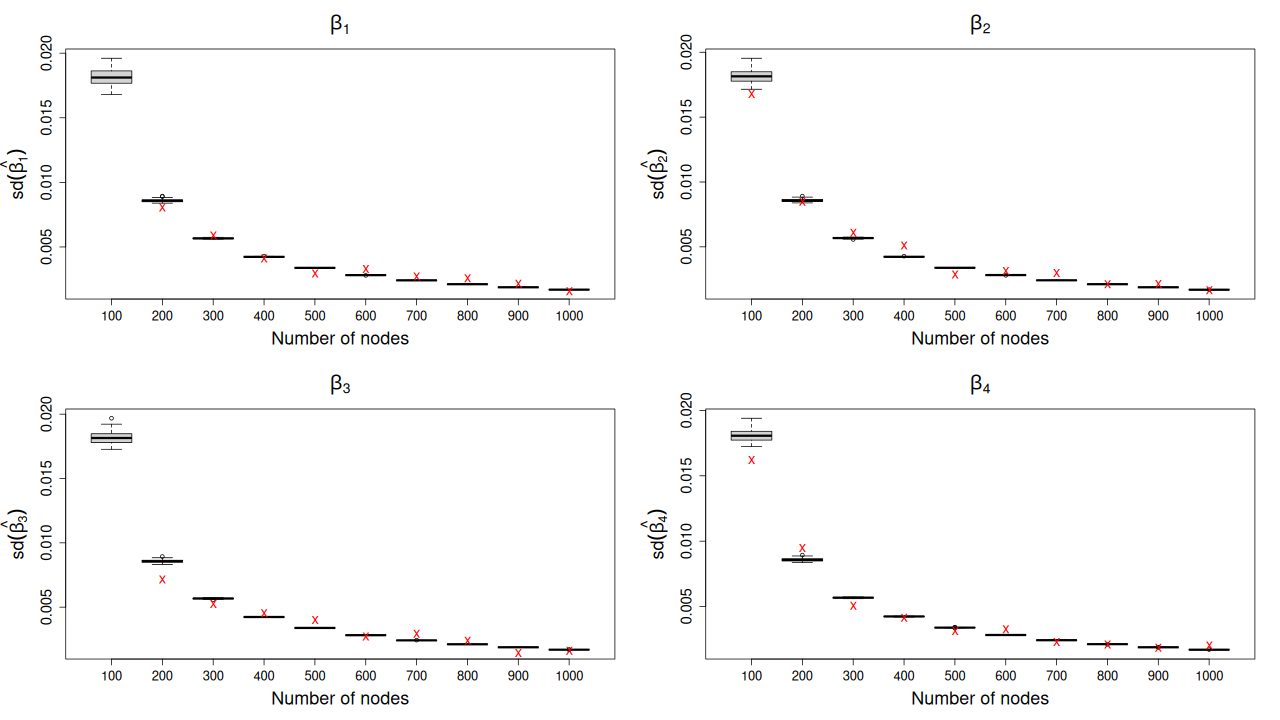}
    \caption{Comparison between $h$-information standard errors and observed standard errors for $\beta$ in the Normal GLSM. For each fixed  number of nodes,  
     boxplots show the estimators of the standard deviation of $\hat \beta$, obtained
through $\hat{\mathcal{I}}^{\beta\beta}$. Red crosses indicate the empirical sd computed across the 50
replicates.
    %we can compute the standard error for $\beta$ for each dataset, which are then used to construct the boxplot. Similarly, each dataset gives us an estimate of $\hat{\beta}_{H}$, which we can take the empirical standard error, shown as red X marks. If the $h$-information approximates the estimators standard error, the boxplots should be around the marks, as the figure indicates.
    }
    \label{fig: beta_sd_normal}
\end{figure}

\begin{figure}[H]
    \title{CI coverage for $\beta$}
    \centering
    \includegraphics[width=1.0\linewidth]{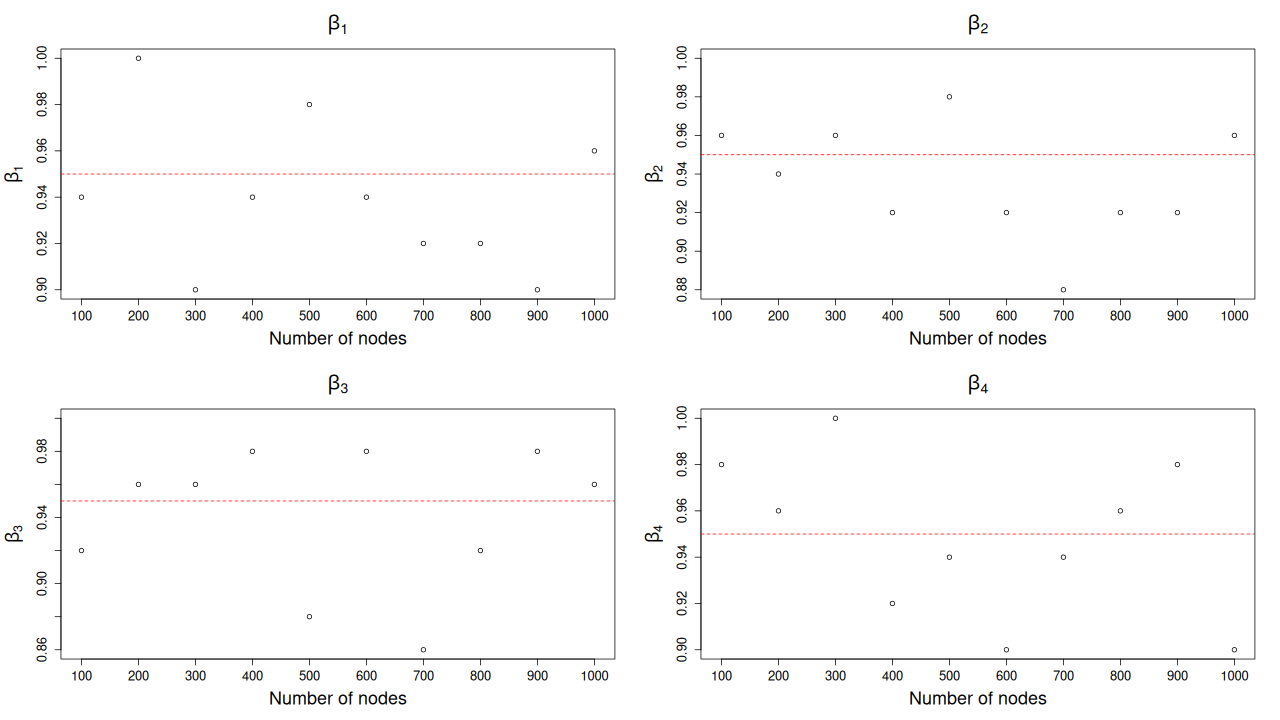}
    \caption{Coverage for confidence interval for $\beta$ per number of nodes for the Normal GLSM. The dashed red line displays the reference level of $95\%$.}
    \label{fig: beta_ci_normal}
\end{figure}

    The  comparison analysis in Figure~\ref{fig: beta_sd_normal}  between estimated and empirical standard errors also supports conjecture from Equation~(3),
    %{eq: asympt_dist_mhle_glsm}, 
    as does Figure~\ref{fig: beta_ci_normal} which shows that the coverage of the asymptotic confidence intervals are close to the nominal value of $95\%$.

\subsection{Misspecified GLSM}

    We also performed a simulation study when the distribution of $\mathbf{Z}$ is incorrectly specified to understand the effects on the MHLE and its asymptotic confidence intervals.

    To generate the data, we considered a Bernoulli GLSM taking $\alpha(\mathbf{z}_i, \mathbf{z}_j) =\mathbf{z}_{i,1:2}^\intercal \mathbf{z}_{j,1:2}$, intercept $\beta_0 = 0.5$,  covariate parameters $(\beta_1,\beta_2,\beta_3,\beta_4) = (0.0, -1.2, 2.0, 0.4)$ and i.i.d. random covariates $X_{i,j} \sim \mathcal{N}_4(\mathbf{0}_4, I_{4\times4})$ for $i,j \in V$. For the covariates, we sampled the latent variables from a Gaussian mixture model (GMM) with two  clusters $\mathbf{Z}_i \sim GMM(\pi_1, \pi_2, \mu_1, \mu_2, \Sigma_1, \Sigma_2)$ where $\pi_1 = \pi_2 = 0.5$, $\mu_1 = -\mu_2 = (1, 0)$, and $\Sigma_1 = \Sigma_2 = 0.4^2I_{2\times 2}$.

    The model fitted, on the other hand, used the correct distribution of $\mathbf{Y}$ and interaction function, but considered that $\mathbf{Z}$ were sampled according to a spherical normal distribution, hence the model is misspecified with respect to the distribution of $\mathbf{Z}$.

\begin{figure}[H]
    \title{Convergence plots for $\beta$}
    \centering
    \includegraphics[width=1.0\linewidth]{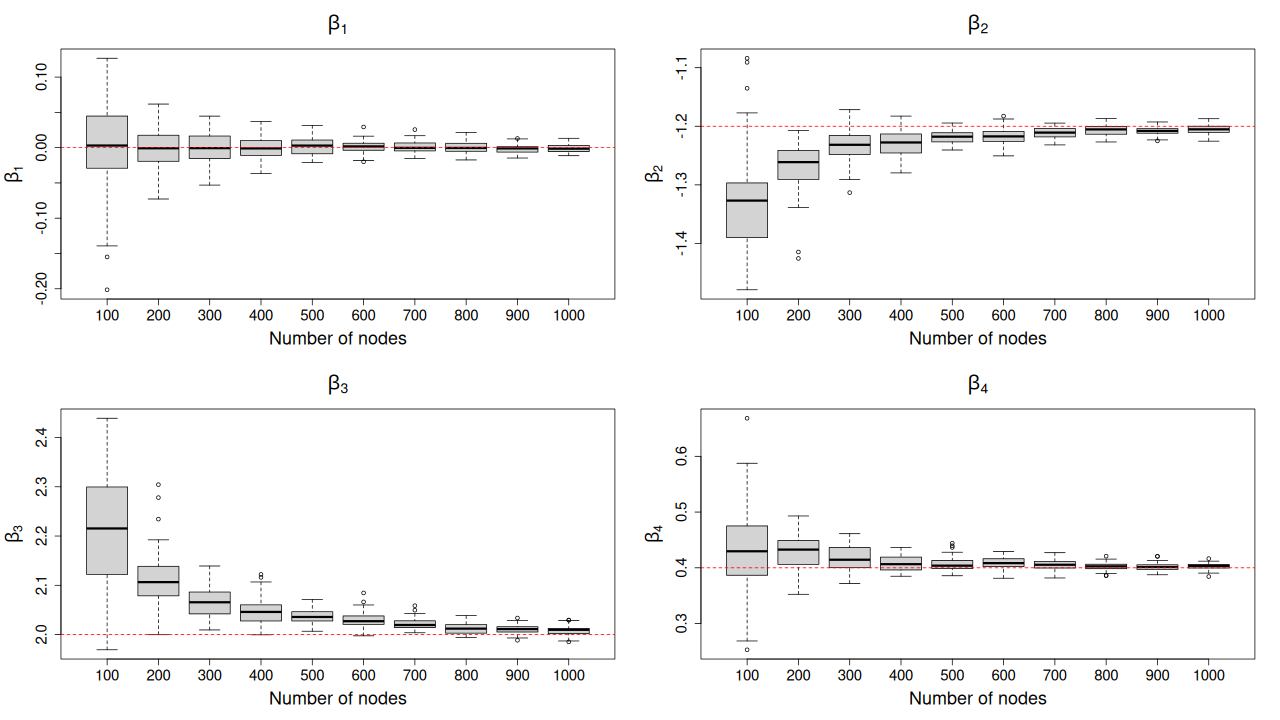}
    \caption{Convergence plots for $\hat{\beta}_{1:4,H}$ for the misspecified GLSM. The MHLE estimates were grouped in boxplots for each number of nodes and compared against the true value $\beta_{1:4} = (0.0, -1.2, 2.0, 0.4)$ (red dashed line).}
    \label{fig: beta_convergence_misspecified}
\end{figure}

\begin{figure}[H]
    \title{Convergence plots for $\sigma_Z$ and $\beta_0$}
    \centering
    \includegraphics[width=1.0\linewidth]{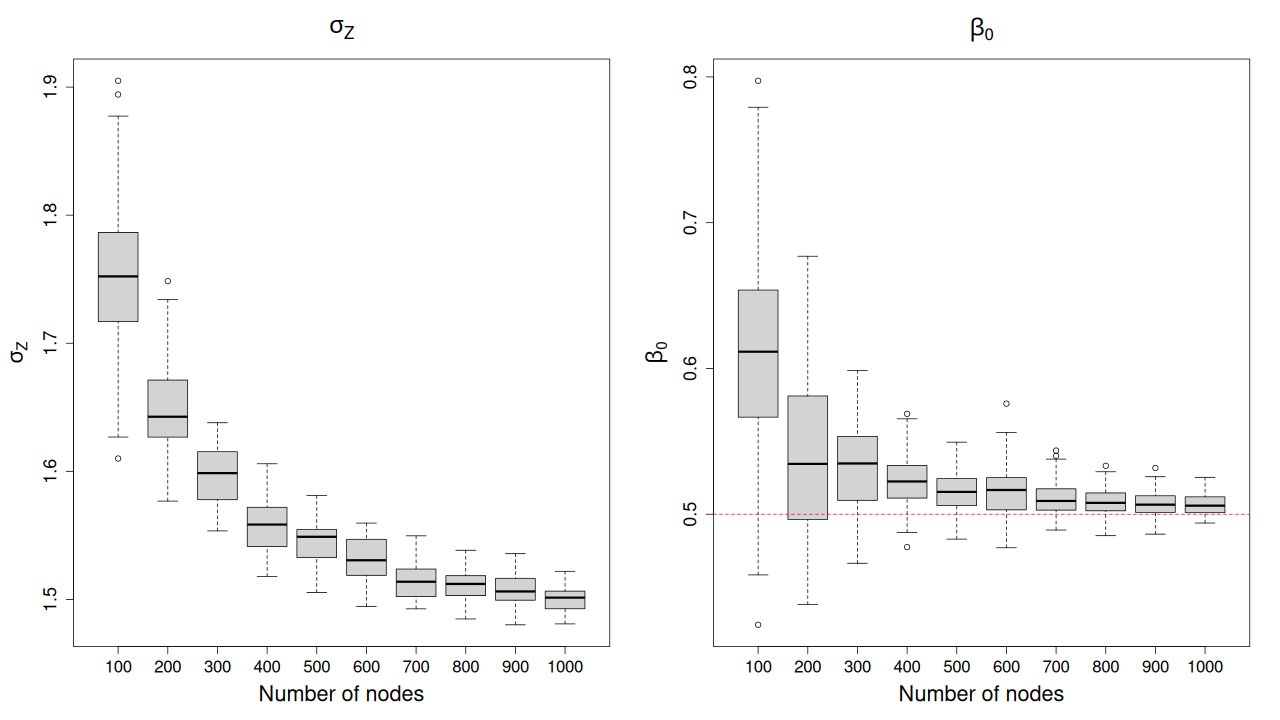}
    \caption{Convergence plots for $\hat{\sigma}_{H}$ and $\hat{\beta}_{0,H}$ for the misspecified GLSM. 
    The red dashed lines indicate the true parameter values.}
    %The MHLE estimates for the intercept were grouped in boxplots for each number of nodes and compared against the true $\beta_0 = 0.5$ (red dashed line). The estimated standard deviation converges to a value much higher than the clusters standard deviation of $0.4$.}
    \label{fig: sigma_mu_convergence_misspecified}
\end{figure}

\begin{figure}[H]
    \title{CI coverage for $\beta$}
    \centering
    \includegraphics[width=1.0\linewidth]{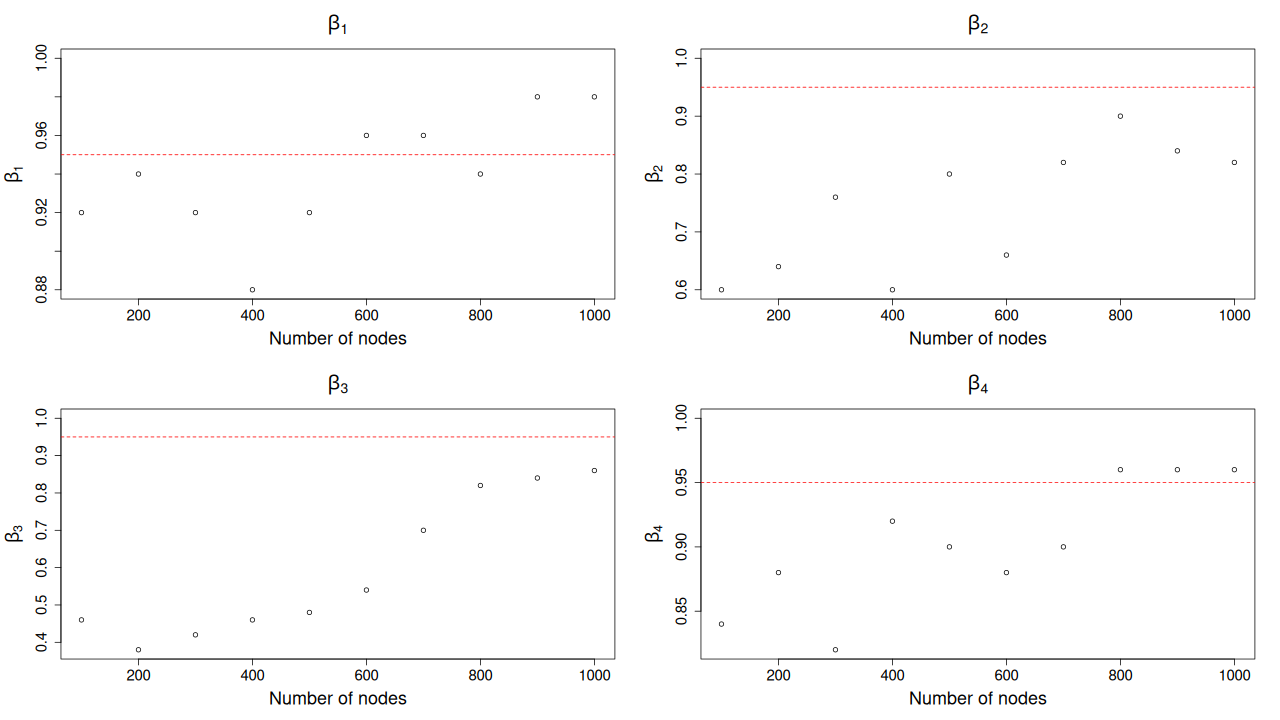}
    \caption{Coverage for confidence interval for $\beta_{1:4}$ per number of nodes for the misspecified GLSM. The dashed red line displays the reference level of $95\%$.}
    \label{fig: beta_ci_misspecified}
\end{figure}

\begin{figure}[H]
    \title{Estimated $\mathbf{Z}$ for misspecified model}
    \centering
    \includegraphics[width=1.0\linewidth]{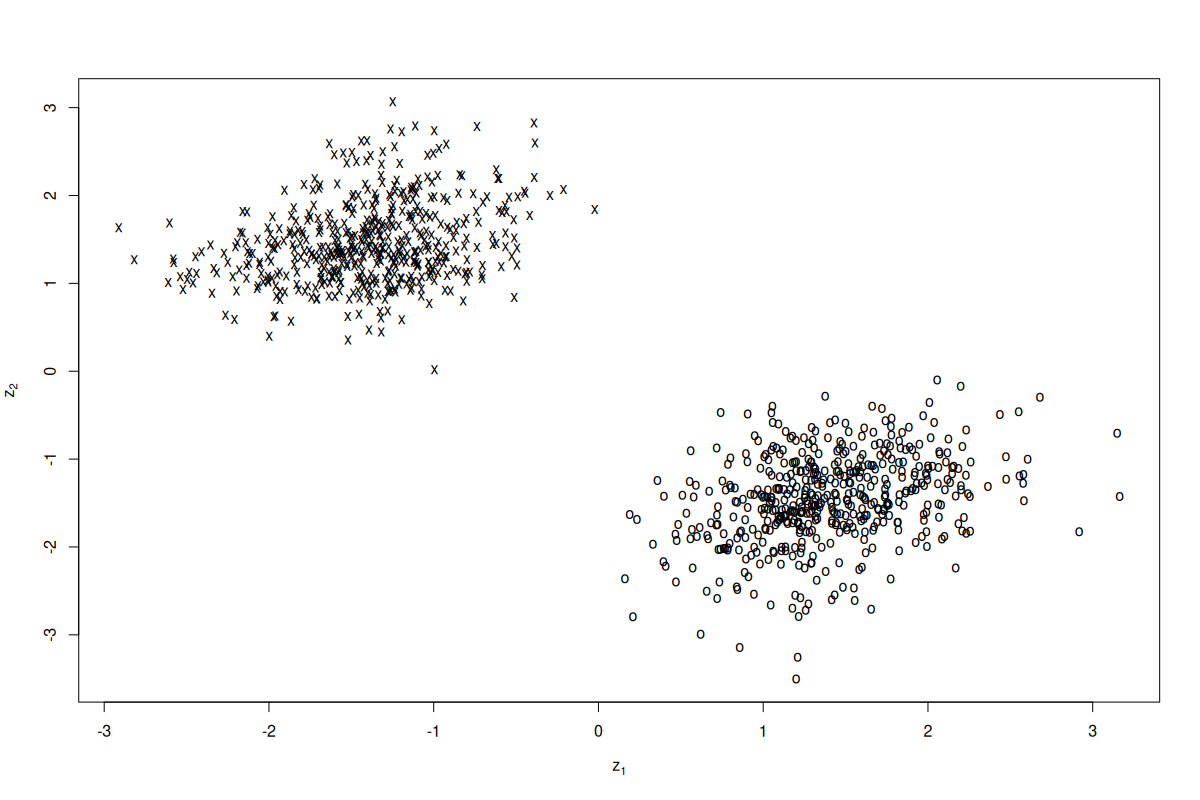}
    \caption{Estimated $\hat{\mathbf{Z}}$ for a single dataset with $1000$ nodes under the misspecified model. The point markers (crosses/circles) show the true clusters from which the latent variables came from.}
    \label{fig:z_misspecified}
\end{figure}

    An overall analysis of Figures~\ref{fig: beta_convergence_misspecified}
    %, \ref{fig: sigma_mu_convergence_misspecified} \ref{fig: beta_sd_misspecified} and 
    to~\ref{fig: beta_ci_misspecified} indicate some robustness of the $h$-likelihood inference for the GLSM to the misspecification of the distribution of $\mathbf{Z}$ since the MHLE appears to be consistent and have asymptotically valid confidence intervals. Note that  Figure~\ref{fig: sigma_mu_convergence_misspecified} shows that $\hat{\sigma}_H$ converges to a value much higher than the true within clusters standard deviation of $0.4$ since it is trying to accommodate two clusters inside one.
    Figure~\ref{fig:z_misspecified} shows the estimated $\hat{\mathbf{Z}}$ for a single dataset with $n=1000$ nodes along with the 
cluster identification shown as the point markers (circles or crosses). Note that it is possible to recover the true clusters from $\hat{\mathbf{Z}}$. 

\begin{figure}[H]
    \title{Standard errors comparison for $\beta$}
    \centering
    \includegraphics[width=1.0\linewidth]{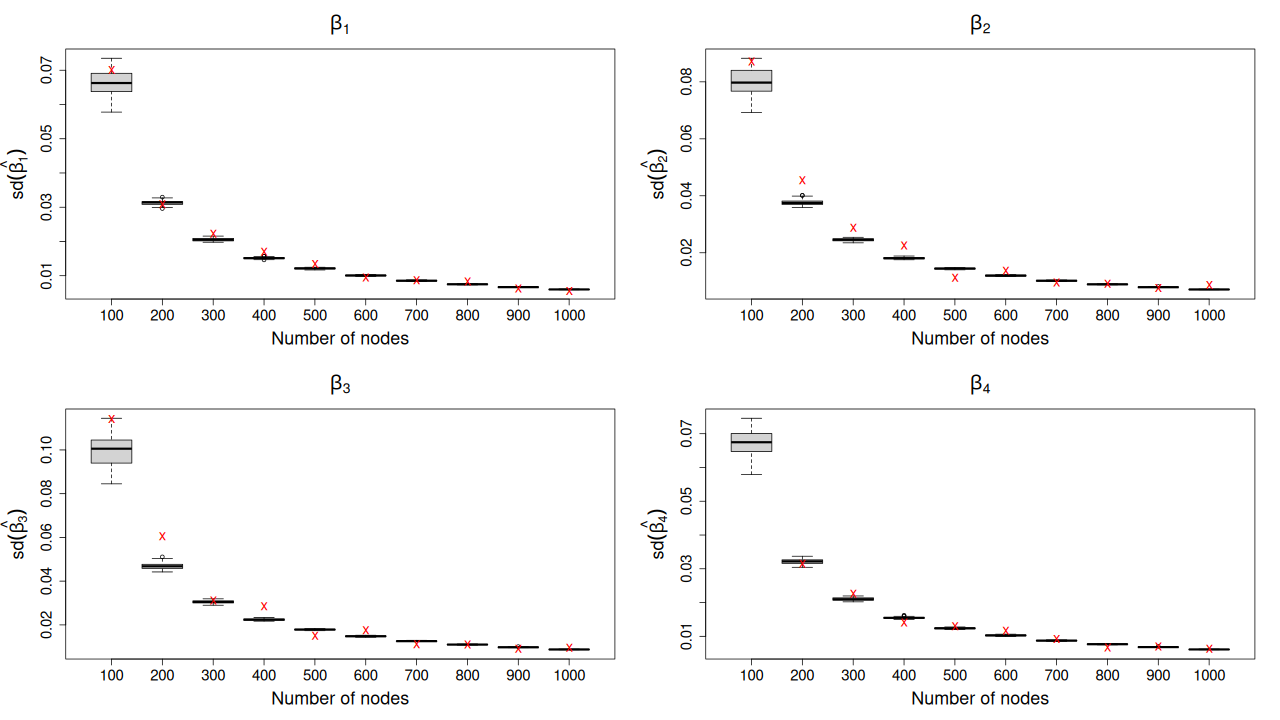}
    \caption{Comparison between $h$-information standard errors and observed standard errors for $\beta$ in the misspecified GLSM. For each fixed  number of nodes, 
    boxplots show the estimators of the standard deviation of $\hat \beta$, obtained
through $\hat {\mathcal{I}}^{\beta\beta}$. Red crosses indicate the empirical sd computed across the 50
replicates.}
    %we can compute the standard error for $\beta$ for each dataset, which are then used to construct the boxplot. Similarly, each dataset gives us an estimate of $\hat{\beta}_{H}$, which we can take the empirical standard error, shown as red X marks. If the $h$-information approximates the estimators standard error, the boxplots should be around the marks, as the figure indicates.}
    \label{fig: beta_sd_misspecified}
\end{figure}

\section{Trade gravity flows}

The import and export of goods between countries provides a nice example of a 
network with  continuous edge variables. 
Economists are interested in understanding what are the driving factors of 
trade between countries to plan for economic policies. A successful empirical 
approach to modeling exports and imports is through the gravity model: the 
exports/imports flow is proportional to the product of the intern gross product 
of the countries divided by their distance \citep{anderson2003gravity}. In such 
models, independency between trades is often considered, and traditional 
explanatory variables are: (1) economic scale (gross domestic product, GDP); 
(2) geographical distance; (3) cultural distance; (4) colonial ties; and (5) 
common border \citep{baxter2006determines}. 
    
The network structure of the data, however, raises the question whether statistical models that incorporate network dependencies might be more suitable \citep{ward2013gravity}. We analyze gross bilateral trade flows on the gravity dataset \citep{head2010erosion} using a GLSM to account for network dependencies. The data consists of the aggregate trade data from 1948 to 2006 between several countries, and we focus on the bilateral trade of Organisation for Economic Co-operation and Development (OECD) economies together with major trading partners (Brazil, China, Indonesia, India, South Africa), giving us a complete network of $41$ countries whose trade records are of higher quality when compared to records of other countries \citep{shaar2019reconciling}.

    The variable of interest is the bilateral trade flow between the countries defined as of the sum of exports and imports between the two countries. The ``gravity'' explanatory covariates used were: (1) the sum of the log-GDPs $S_{ij} = \log(G_i) + \log(G_j)$ with $G_i$ and $G_j$ being the GDPs  of the $i$ and $j$-th countries, respectively; (2) the log of geographical distance $D_{ij}$ between the countries; (3) a binary indicator $L_{ij}$ if they share an common official language (cultural distance); (4) a binary indicator $C_{ij}$ if they share the same official currency; (5) a binary indicator $B_{ij}$ if they share borders; (6) a binary indicator $R_{ij}$ if they have a regional trade agreement (RTA).

    Following classical modeling approaches to the problem \citep{mccallum1995national}, if $T_{ij}$ is the bilateral trade flow between countries $i$ and $j$, we considered a log transformation for the response $Y_{ij} =\log(T_{ij})$, and the modeling equation
\begin{equation*}
\begin{split}
    \mathbb{E}[Y_{ij}| \mathbf{x}_{ij}, \mathbf{Z}_i, &\mathbf{Z}_j] = \beta_0 + \beta_1\mbox{S}_{ij} + \beta_2\log(\mbox{D}_{ij}) + \beta_3\mbox{L}_{ij} \\
    &+ \beta_4\mbox{C}_{ij} + \beta_5\mbox{B}_{ij} + \beta_6 R_{ij} + \alpha(\mathbf{Z}_i, \mathbf{Z}_j).
\end{split}
\end{equation*}

    We fitted five Normal GLSM with bi or tri-dimensional latent variables ($d=3$ when node random effects are considered, $d=2$ otherwise) and different interactions (1) Euclidean similarity; (2) inner product similarity; (3) node random effects; (4) node random effects with Euclidean similarity; (5) node random effects with inner product similarity. Then, we chose the model which had the most appropriate randomized quantile residuals (by visual inspection). The residuals for each case can be found in Section 5 of the supplementary material. The chosen model used the combined interaction with node random effects and inner product $\alpha(\mathbf{z}_i, \mathbf{z}_j) = \mathbf{z}_{i,0} + \mathbf{z}_{j,0} + \mathbf{z}_{i,1:2}^\intercal  \mathbf{z}_{j,1:2}$. The chosen model fitted a normal GLSM where $\mathbf{Y}_{ij}|\mathbf{x}_{ij},\mathbf{Z}_i,\mathbf{Z}_j \sim \mathcal{N}(\eta_{ij}, \sigma_{\epsilon}^2)$ with canonical identity link, and latent variables following the distributions $\mathbf{Z}_{i,0} \sim \mathcal{N}(0, \sigma_{\mbox{nre}}^2)$ for the node random effects and $\mathbf{Z}_{i, 1:2}\sim\mathcal{N}_{2}(\mathbf{0}_2, \sigma_Z^2 I_{2\times 2})$ for the inner product part. 

\begin{table}[ht]
\centering
    \caption{\textit{hlikeglsm} estimates, standard errors, and confidence intervals for the bilateral trade flow network.}
    \label{tab: comparison_of_results_trade}

\scalebox{0.95}{
    \begin{tabular}{| *{4}{c|} }
        \hline
       &   Estimate  &   Sd  &   $95\%$ CI\\
        \hline
    (Intercept)   &   -9.246  &   1.078  &   (-11.359, -7.132)\\
    Sum of GDP logs   &   0.926    &   0.038    &   (0.852,  0.999)  \\
    Log Distance   &  -0.879    &   0.05    &   (-0.976, -0.782)    \\   
    Common Language   &  0.314     &   0.085    &   (0.148,  0.479)    \\   
    Common Currency   &  -0.099     &   0.095    &   (-0.285,  0.86)    \\    
    Common Border   &  0.287     &   0.107    &   (0.078,  0.495)    \\       
    RTA   &  0.279     &   0.102    &   (0.078,  0.479)    \\           
    $\hat{\sigma}_Z$   &    0.605   &   -    &   -  \\        
    $\hat{\sigma}_{\mbox{nre}}$   &    0.335   &   -    &   -  \\        
    $\hat{\sigma}_{\epsilon}$   &    0.494   &   -    &   -  \\            
        \hline
        
    \end{tabular}
    }
    
\end{table}

    Table~\ref{tab: comparison_of_results_trade} shows the results for the estimated effects. The effects for the log GDP sum, log distance, common language, common border, and regional trade agreement are significant and have the sign expected from gravity theory discussions in economic literature \citep{mccallum1995national, baxter2006determines}. On the other hand, common currency had null effects, which might arise from the restriction to OECD countries.

\begin{figure}[t]
    \centering
    \includegraphics[width=0.9\linewidth]{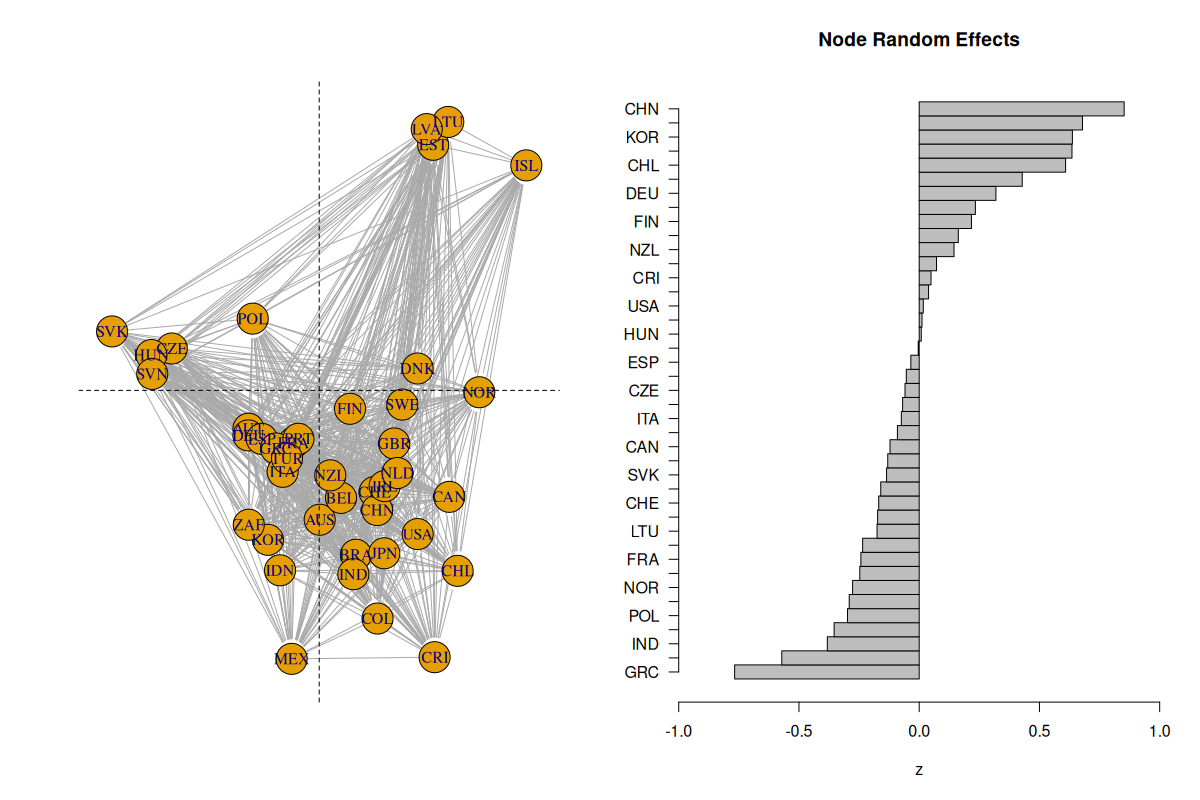}
    \caption{Estimated $\mathbf{z}$ for the GLSM for the bilateral trade flows. The image on the left shows the network using the estimated latent positions as the node layout. The dashed lines show the X-Y axis. The right figure shows the ordered node random effects by their values alongside with the country code.}
    \label{fig: glsm_trade_flow}
\end{figure}

    Figure~\ref{fig: glsm_trade_flow} shows the estimated latent positions and node random effects. Countries whose positions form an angle (from the origin, shown as the red dot) smaller than $\pi/2$ degrees have a higher trade flow compared to those  forming an angle greater than $\pi/2$ when we account the effect of the latent positions. The node random effects indicate countries that have a higher or lower trade flow in general, such as China with the greatest node random effect of $0.83$ and Greece with the lowest of $-0.78$.

% \begin{figure}[t]
%   \centering
%   \begin{minipage}{0.6\textwidth}
%     \includegraphics[width=\linewidth]{Figures/applications/trade_flow_graph.png}
%   \end{minipage}
%   \hfill
%   \begin{minipage}{0.38\textwidth}
%     \includegraphics[width=\linewidth]{Figures/applications/trade_flow_random_effects.png}
%   \end{minipage}
%   \caption{Estimated $\mathbf{z}$ for the GLSM for the bilateral trade flows. The image on the left shows the network using the estimated latent positions as the node layout. The dashed lines show the X-Y axis. The right figure shows the ordered node random effects by their values alongside with the country code.}
%   \label{fig: glsm_trade_flow}
% \end{figure}

\begin{figure}[t]
    \centering
    \includegraphics[width=0.9\linewidth]{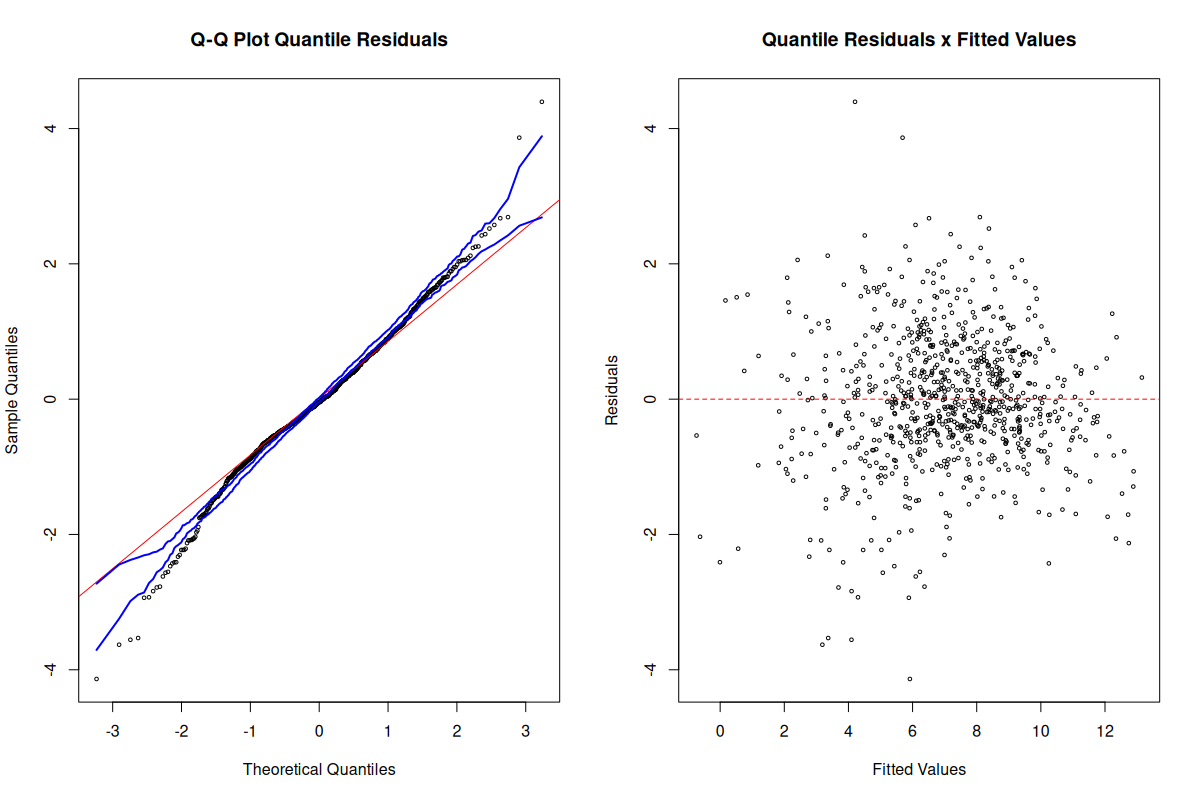}
    \caption{Diagnostics for the selected GLSM in the trade flow application. The red line in qqplots show the theoretical line, while the blue lines show the monte carlo confidence bands. First panel shows the QQ-residuals. Second panel shows the QQ-residuals plotted against the fitted values $\mathbf{\hat{Y}}$.}
    \label{fig: glsm_trade_flow_diagnostics}
\end{figure}

    Figure~\ref{fig: glsm_trade_flow_diagnostics} shows the diagnostics panel for the selected GLSM with combined interaction. The QQ-re\-si\-duals shows that some residuals for the lower tail fall off the monte carlo band, but overall do not indicate that the model hypotheses are strongly violated.  The second panel shows a good distribution for the residuals against the fitted values $\hat{\mathbf{Y}}$, where no strong violations are apparent.

\clearpage

\section{Real datasets model diagnostics}
\subsection{Cora Network diagnostics}
\label{app: application_diagnostics_cora}

\begin{figure}[H]
    \centering
    \includegraphics[width=0.9\linewidth]{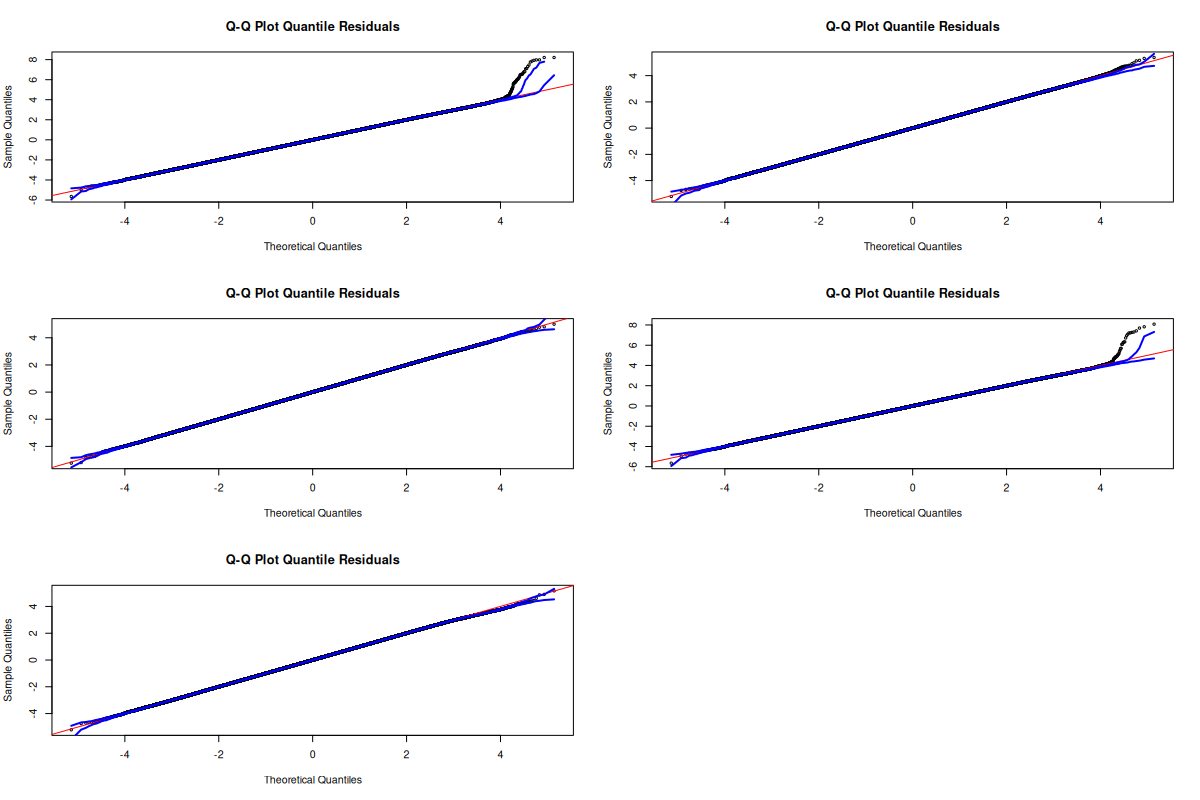}
    \caption{QQ-residuals for the Bernoulli GLSM in the Cora network problem considering five different interactions 1) Euclidean similarity; (2) inner product similarity; (3) node random effects; (4) node random effects + Euclidean similarity; (5) node random effects + inner product similarity. The red lines show the theoretical line, while the blue lines show the monte carlo confidence bands.}
    \label{fig: cora_diagnostics_per_interaction}
\end{figure}

\subsection{Tree-Fungus Network diagnostics}
\label{app: application_diagnostics_vacher}

\begin{figure}[H]
    \centering
    \includegraphics[width=0.9\linewidth]{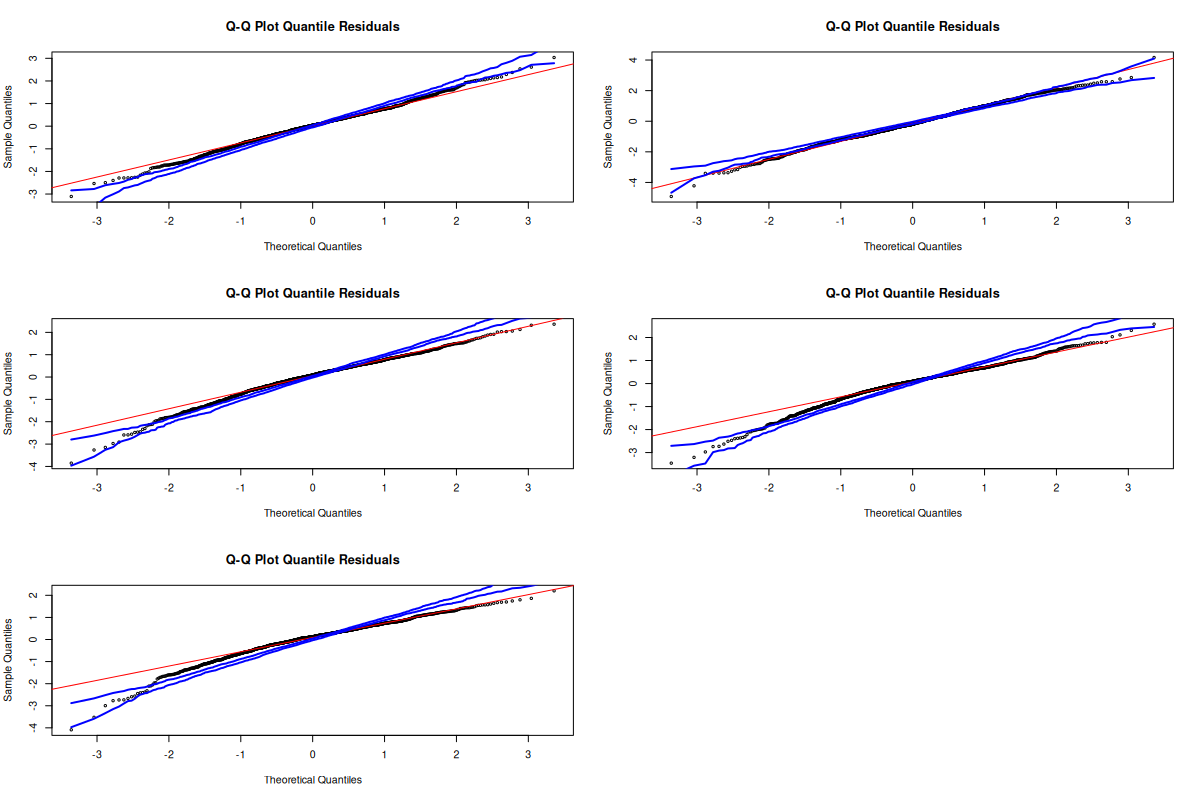}
    \caption{QQ-residuals for the Poisson GLSM in the tree-fungus network problem considering five different interactions 1) Euclidean similarity; (2) inner product similarity; (3) node random effects; (4) node random effects + Euclidean similarity; (5) node random effects + inner product similarity. The red lines show the theoretical line, while the blue lines show the monte carlo confidence bands.}
    \label{fig: vacher_diagnostics_per_interaction}
\end{figure}

\subsection{Trade gravity flows diagnostics}
\label{app: application_diagnostics_gravity}
\begin{figure}[H]
    \centering
    \includegraphics[width=0.9\linewidth]{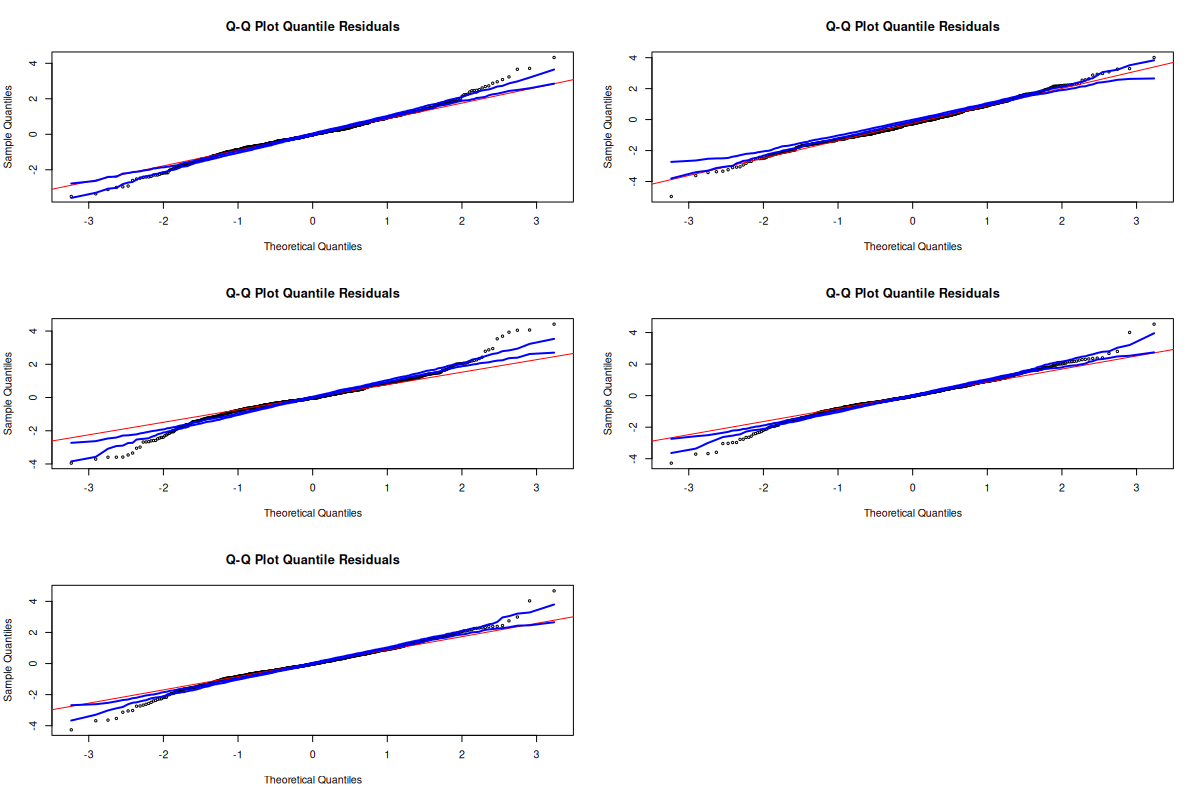}
    \caption{QQ-residuals for the Normal GLSM in the trade flow network problem considering five different interactions 1) Euclidean similarity; (2) inner product similarity; (3) node random effects; (4) node random effects + Euclidean similarity; (5) node random effects + inner product similarity. The red lines show the theoretical line, while the blue lines show the monte carlo confidence bands.}
    \label{fig: trade_flow_diagnostics_per_interaction}
\end{figure}
\clearpage



\bibliographystyle{spbasic}
\bibliography{hlike_GLSM.bib}